%% file: manuscript_manifold_lod.tex
\documentclass[
        parskip = half, % half/full, half/full line after paragraphs
        twoside,
        footinclude = false, % false: footnote associated with frame, true: ...with text
        ]{scrartcl}

\usepackage{ifthen} % needed for boolean variables

\newboolean{boldeqnitalic}
\setboolean{boldeqnitalic}{true}
\usepackage{defdb1} % user definitions of Chair of Continuum Mechanics

\usepackage{rublkm_paper} % paper style file
\usepackage{caption}
\usepackage{newfloat}
\usepackage{subcaption}
\usepackage{xcolor}
\usepackage{doi}
\usepackage{enumitem}

\usepackage{tikz}
\usepackage{mathtools}

\usepackage{algorithm}
\usepackage{algpseudocode}

\newcommand{\curvefig}[1]{\includegraphics{#1.pdf}}
\newcommand{\curvefigw}[2]{\includegraphics[width=#1]{#2.pdf}}
\newcommand{\sketchfig}[2]{\includegraphics[width=#1]{#2.pdf}}
\newcommand{\fieldfig}[2]{\includegraphics[#1]{#2.png}}

\newcommand{\Rd}{\mathbb{R}}
\newcommand{\Vh}{V_h}                          % fine space
\newcommand{\cof}{\operatorname{cof}}             % cofactor
\newcommand{\VH}{V_H}                          % coarse space
\newcommand{\Vf}{V_{\mathrm{f}}}               % fine-scale space (kernel)
\newcommand{\Vfi}{V_{\mathrm{f},i}^{\ell}}     % patch fine-scale space
\newcommand{\Mrec}{M}                          % reconstruction map
\newcommand{\Mrecl}{M^{\ell}}                  % localized reconstruction map
\newcommand{\manifold}{\mathcal{M}}            % reconstruction manifold (image of \Mrec)
\newcommand{\calT}{\mathcal{T}}                % tangent-plane map
\newcommand{\calI}{\mathcal{I}_H}              % Clement-type quasi-interpolation
\newcommand{\calP}{\mathcal{P}_H}              % generic project-back operator
\newcommand{\PiL}{\Pi_H}                       % L2 projection
\newcommand{\cTH}{\mathscr{T}_H}
\newcommand{\cTh}{\mathscr{T}_h}
\newcommand{\NH}{\mathscr{N}_H}
\newcommand{\patch}{\omega_i^{\ell}}
\newcommand{\vstar}{\omega_i^{0}}
\newcommand{\buf}{\bu_{\mathrm{f}}}             % fine-scale correction
\newcommand{\bufi}{\bu_{\mathrm{f},i}}          % patch correction
\newcommand{\buhs}{\bu_h^{*}}                  % fine-scale solution
\newcommand{\buHs}{\bu_H^{*}}                  % coarse solution
\newcommand{\diff}{\,\mathrm{d}}
\newcommand{\tol}{\mathrm{tol}}
\newcommand{\Nc}{N_{c}}
\newcommand{\fext}{f_{\mathrm{ext}}}
\newcommand{\ovpic}[1]{\raisebox{\dimexpr-\height+1.8ex\relax}{\sketchfig{30mm}{#1}}}
\newcommand{\ovstep}[1]{\colorbox{black!75}{\color{white}\bfseries\,#1\,}}
\newcommand{\ovband}[2]{\multicolumn{3}{@{}l@{}}{\makebox[\linewidth][l]{\small\textbf{#1}\hfill #2}}}
\newlength{\rowhA}   % row heights of the field composites

\usepackage{mathrsfs}

\begin{document}

% --------------------
% Title page (needs to be excluded before submission of manuscript)
%\include{sec_00_title}
% --------------------

\clearpage
\setcounter{page}{1}
\input{sec_00_abstract}
\input{sec_01}
\input{sec_02}
\input{sec_03}
\input{sec_04}
\input{sec_05}
\input{sec_06}
\input{sec_07}

\section*{Acknowledgment}

Financial funding from the Deutsche Forschungsgemeinschaft (German Science Foundation, DFG), project ID 574914916, is highly appreciated. Furthermore, the free and open source software community, especially of the Julia programming language and Ferrite.jl, is greatly acknowledged.
Calculations (or parts of them) for this publication were performed on the HPC cluster Elysium of the Ruhr University Bochum, subsidized by the DFG (INST 213/1055-1).

\section*{Declaration of generative AI and AI-assisted technologies in the manuscript preparation process}

During the preparation of this work the authors used Claude (Anthropic) to assist with the extension of an existing code base, which was written by the authors without AI assistance, with the scripts that transfer the computed simulation results into the figures, with the preparation and styling of the TikZ and PGFPlots figures, with \LaTeX{} formatting, with the structure of the manuscript, and with the drafting and language editing of parts of the text.
All numerical results shown in the figures and quoted in the text stem from simulations which were carried out by the authors.
After using this tool, the authors reviewed and edited the content as needed and take full responsibility for the content of the published article.

\section*{CRediT authorship contribution statement}

\textbf{Maximilian K\"ohler:} Conceptualization, Methodology, Software, Validation, Formal analysis, Investigation, Data curation, Visualization, Writing -- original draft, Writing -- review \& editing.
\textbf{Patrick Henning:} Conceptualization, Methodology, Funding acquisition, Project administration, Supervision, Writing -- review \& editing.
\textbf{Daniel Balzani:} Conceptualization, Methodology, Funding acquisition, Project administration, Resources, Supervision, Writing -- review \& editing.

\input{sec_appendix}

\bibliographystyle{references_style}
\bibliography{references}

\end{document}

%% file: sec_00_abstract.tex
\begin{center}
{\LARGE Adaptive Manifold Localized Orthogonal Decomposition for Multiscale Problems in Finite-Strain Hyperelasticity without Scale Separation}

\vspace{5mm}

Maximilian Köhler$^{1\star}$, Patrick Henning$^{2}$, Daniel Balzani$^{1}$

\vspace{3mm}

{\small $^1$Chair of Continuum Mechanics, Ruhr-Universit\"at Bochum,\\
Universit\"atsstra{\ss}e~150, 44801~Bochum, Germany}\\[1mm]
{\small $^2$Chair of Numerical Mathematics, Ruhr-Universit\"at Bochum,\\
Universit\"atsstra{\ss}e~150, 44801~Bochum, Germany}\\[3mm]

\vspace{3mm}

{\small ${}^{\star}$E-mail address of corresponding author: maximilian.koehler@ruhr-uni-bochum.de}

\vspace{10mm}

\begin{minipage}{15.0cm}
\textbf{Abstract}\hspace{3mm}
We present a multiscale method for finite-strain hyperelasticity of heterogeneous materials which requires neither a separation of length scales nor periodicity of the microstructure.
The method is shown to be highly computationally efficient while maintaining a comparable level of accuracy as direct numerical simulations.
For our approach, we extend the tangent-space multiscale manifold method of \citet{LarPer:2026:tmm}, which we interpret as a nonlinear generalization of the Localized Orthogonal Decomposition (LOD), and
investigate it for
hyperelastic bodies.
The fine-scale displacement is
a nonlinear function of a coarse finite element state, which is computed from nonlinear problems on overlapping vertex patches.
Without localization, the method reproduces the fine-scale finite element solution and is objective.
In order to reduce the number of nonlinear patch problems, the reconstruction is replaced by its tangent plane at an anchor state, and an error indicator decides for each patch individually whether the anchor has to be renewed after a load step.
The patch anchors are rotated with the coarse deformation, which removes the objectivity defect of the tangent plane.
The coarse problem of both tangent-plane variants is solved by an exact Newton method instead of a Gauss--Newton method, since the curvature term of the manifold, which is expensive and therefore neglected in the full manifold method, vanishes for the tangent plane and is evaluated explicitly from the stored patch data for the rotated anchors.
Although the original formulation leads to a dense coarse system, we show that a Cl\'ement-type quasi-interpolation in place of the $L^2$ projection recovers a sparse coarse Gauss--Newton matrix at unchanged accuracy.
The method is studied for random and graded two-phase microstructures in two dimensions and for a three-dimensional Cook's membrane with spherical inclusions, where the adaptive variant reaches the accuracy of the full manifold method with only a fraction of the patch problems.
Since the patch problems are independent and keep their size when the body grows, the adaptive variant, distributed over several nodes, solves a moderately sized problem already faster than a direct numerical simulation.
\end{minipage}
\end{center}

\medskip{}
\textbf{Keywords:} Localized Orthogonal Decomposition, Numerical Homogenization, Finite-Strain Hyperelasticity, Multiscale Methods, Adaptivity, Heterogeneous Materials

%% file: sec_01.tex
\section{Introduction}
\label{sec:introduction}

Many engineering and biological materials are heterogeneous on a length scale which is small compared to the structure, but not small enough to be only considered in an a priori homogenized sense.
Examples are particle and fiber reinforced polymers, foams, cryogels, and additively manufactured lattices, all of which are routinely loaded at finite strains.
A direct numerical simulation (DNS), which resolves the microstructure with the finite element mesh of the macroscopic body, may be considered to compute a
reference solution, however, its cost grows with the ratio of the length scales of macro- and microscopic fluctuations of the solution fields.
This can be partly addressed through sophisticated and strongly parallelized solver technologies.
However, even with the application of domain decomposition approaches (cf. e.g., \cite{TosWid:2005:ddm,KlaLanRhe:2015:tes}) that allow to split the global problem into several local subproblems, one major issue remains, that is, that the subproblems are still coupled on the fine scale.
The established alternative to directly incorporate micromechanical effects is computational homogenization, in particular the FE$^2$ method, see e.g.,~\cite{MieSchSch:1999:cha,FisShe:1999:fdp,FeyCha:2000:fma,TerHorKyoKik:2000:sot,KouBreBaa:2001:aat,KouGeeBre:2002:mcm,GeeKouBre:2010:mch,BalSchBra:2010:fso,Sch:2014:nth,PhaKouGee:2013:tch,TamBal:2021:agi}.
There, a microscopic boundary value problem based on a suitably defined representative volume element (RVE) is numerically solved at each integration point using finite elements to compute
the homogenized stress and tangent.
Alternatively, the microscopic problem can be solved on a regular voxel grid by spectral solvers based on the fast Fourier transform (FFT), see the review in~\cite{Sch:2021:rnf}, which operate directly on voxel data without an interface-conforming mesh and are coupled to macroscopic finite elements in two-scale FE-FFT schemes, see the review in~\cite{GieKocWaiSveRee:2022:rft}.
Even if statistically similar RVEs~\cite{SasTanOmoBal:2018:cos,MisBal:2019:qum}, automatized discretization schemes~\cite{FanMisBal:2020:asv}, or efficient solvers~\cite{ShaEisDieRot:2015:nrs} are considered to reduce the computational effort, the burden remains large.
Furthermore, the microscopic boundary conditions may induce artificial boundary effects, which can be avoided by assuming periodic microstructures and applying periodic boundary conditions.
Nevertheless, the approach of computational homogenization rests on two major assumptions, i.e.~a clear separation of the length scales and the existence of a representative, usually periodic, volume element.
Both assumptions are violated in many relevant situations:
random microstructures with features approaching the size of the macroscopic fluctuations,
materials with macroscopically gradual changes in the microstructure,
and thin components with only a few features across the thickness do not possess a representative volume element in the classical sense.
In these cases the homogenized model carries a modeling error which does not vanish under mesh refinement, and the choice of the boundary conditions of the volume element influences the result.

Numerical multiscale methods based on incorporating fine-scale information into coarse-scale models provide alternatives to classical computational homogenization.
Prominent members of this family are the multiscale finite element method \cite{HouWu:1997:mfe,EfeHou:2009:mfe} and its generalisations \cite{EfeGalHou:2013:gmf,ChuEfeLeu:2018:cem}, the variational multiscale method \cite{HugFeiMazQui:1998:vmm}, the multiscale spectral generalized finite element method \cite{MaSchDod:2022:nda,Ma:2026:ufm}, the approximate component mode synthesis \cite{HetLeh:2010:acms,HetKla:2014:acms,HeiHetKlaRhe:2015:acms}, the heterogeneous multiscale method \cite{EEng:2003:hmm,AbdEEngVan:2012:hmm,EidFis:2018:hmf}, and the Localized Orthogonal Decomposition (LOD) \cite{MalPet:2014:lem,HenPet:2013:omf}.
The LOD decomposes the fine-scale space into a coarse space and the kernel of a quasi-interpolation operator, and it corrects the coarse basis functions by solutions of fine-scale problems on patches of coarse elements.
For linear elliptic problems, the correctors decay exponentially, such that patches of a few coarse element layers are sufficient, and the method converges for arbitrary rough coefficients without periodicity or scale separation, see e.g.~\cite{MalPet:2020:nhl,AltHenPet:2021:nhs} for an overview and \cite{EngHenMalPet:2019:eil} for implementation aspects.
For linear elasticity, the LOD was analyzed in \cite{HenPer:2016:mml,BelGarMunPet:2025:sod}, where also its robustness with respect to locking was shown.
Extensions to nonlinear problems are more challenging.
Semilinear problems can be treated with linear correctors \cite{HenMalPet:2014:lod}, while Verf\"urth \cite{Ver:2022:nhn} proposed a linearized LOD for strongly monotone quasilinear problems.
More recently, Khrais and Verf\"urth \cite{KhrVer:2026:llo} extended this approach to a class of nonmonotone quasilinear elliptic problems.
Although both works discuss an ideal nonlinear correction, their practical methods construct linear multiscale spaces from linearized fine-scale problems, resulting in an additional linearization error.
Related approaches to nonlinear localized model reduction include the method of Smetana and Taddei \cite{SmeTad:2023:lmr}, which combines locally trained reduced spaces through a partition of unity and employs adaptive enrichment.
Finite-strain hyperelasticity poses further difficulties due to its vector-valued, frame-indifferent constitutive structure, for which even polyconvexity of the stored energy does not imply monotonicity of the stress operator \cite{Bal:1976:cce}.
Moreover, fixed linear correctors do not in general satisfy nonlinear fine-scale equilibrium for arbitrary coarse states, leaving a consistency error associated with the linearization.

Finally, the tangent-space multiscale manifold method of \citet{LarPer:2026:tmm} introduces a different perspective on nonlinear problems.
Instead of a corrected linear space, the fine-scale solution is represented by a nonlinear reconstruction of a coarse state, and the set of all reconstructions forms a manifold which is parametrized by the coarse finite element space.
The reconstruction is computed from nonlinear problems on vertex patches, which are blended by a partition of unity, and the coarse equation is tested with the tangent of the reconstruction.
Without localization, the fine-scale solution lies on this manifold, hence the method has no consistency error.
The approach was proposed and studied for monotone nonlinear diffusion in \cite{LarPer:2026:tmm}, and energy and localization estimates for fluxes which derive from a convex potential were recently established in~\cite{LarPer:2026:eln}.
For solid mechanics, three questions remain open.
First, the formulation has not been investigated for vector-valued finite-strain hyperelasticity, where non-monotonicity, possible nonuniqueness of equilibria, and frame indifference introduce additional challenges. 
Second, the method solves all nonlinear patch problems in every iteration of the coarse solver, which is prohibitively expensive in an incremental loading process.
Third, the $L^2$ projection, which is applied to the blended patch solutions, couples all coarse degrees of freedom, and therefore the coarse system matrix is dense.

In this paper, we transfer this method to finite-strain hyperelasticity and address these three questions.
Since the method retains the fine-scale space, the localization, and, in a state-dependent sense, the orthogonality of the LOD, see Section~\ref{sec:ideal}, we refer to it as manifold LOD.
We first formulate the method for polyconvex energies without a monotonicity assumption and show that the ideal method reproduces the fine-scale finite element solution, it is objective, and it has a symmetric Gauss--Newton matrix which is the Schur complement of the fine-scale tangent.
In order to reduce the cost, the reconstruction is replaced by its tangent plane at an anchor state, such that the nonlinear patch problems are solved once per load step and the coarse problem is posed in a fixed affine space.
As will be shown, the tangent plane is not objective, and we restore objectivity for rigid patch motions by rotating the anchors with the coarse deformation.
Based on this, an error indicator which requires one residual evaluation and one back-substitution per patch decides for each patch individually whether its anchor is renewed.
This adaptive variant is the method which we propose for applications, while the tangent-plane variant is the intermediate step which corresponds to a zero tolerance.
Furthermore, we replace the $L^2$ projection by a Cl\'ement-type quasi-interpolation \cite{Cle:1975:afe}, which has the same kernel and therefore leaves all patch problems unchanged, but is local and leads to a sparse coarse Gauss--Newton matrix.
The method is applied to random and graded two-phase microstructures without periodicity and with feature sizes above, at, and below the coarse mesh size.

This contribution is structured as follows:
Section~\ref{sec:manifoldlod} introduces the fine-scale problem and the manifold LOD for hyperelasticity, including its localization and the coarse Gauss--Newton method.
Section~\ref{sec:adaptive} is devoted to the tangent-plane variant, the adaptive renewal of the patch anchors, and the co-rotation of the anchors.
The sparse coarse problem based on the Cl\'ement-type quasi-interpolation is discussed in Section~\ref{sec:clement}, and algorithmic aspects are summarized in Section~\ref{sec:implementation}.
Numerical examples in two and three dimensions are presented in Section~\ref{sec:examples}.
Finally, a conclusion and outlook are given in Section~\ref{sec:conclusion}.

%% file: sec_02.tex
\section{Manifold LOD for Finite-Strain Hyperelasticity}
\label{sec:manifoldlod}

The manifold LOD replaces the fine-scale problem by a problem in the unknowns of a coarse mesh, in which the fine scale is not homogenized but reconstructed from the coarse state.
Before the individual ingredients are derived, Figures~\ref{fig:overview} and~\ref{fig:overviewefficiency} summarize the complete workflow in a conceptual way and serve as a guide through this and the following sections.
Each row states one step, its governing equation, and where it is derived.
Steps~1 to~4 are the method itself and the subject of this section: the displacement is split into a coarse part and a fluctuation (Section~\ref{sec:spaces}), the fluctuation is defined as a nonlinear function of the coarse part by the fine-scale equilibrium (Section~\ref{sec:ideal}), this function is computed on patches (Section~\ref{sec:localization}), and the coarse part follows from the equilibrium in the remaining, coarse directions (Section~\ref{sec:coarse}).
Steps~5 to~7 do not change this structure.
They reduce the number of nonlinear patch problems and therefore, significantly improve efficiency of the proposed approach.
They are described in detail in
Section~\ref{sec:adaptive}
and are summarized here in Figure~\ref{fig:overviewefficiency}.

\begin{figure}[tp]
\centering
\footnotesize
\begin{tabular}{@{}p{30mm}@{\hspace{4mm}}p{89mm}@{\hspace{4mm}}p{28mm}@{}}
\toprule
\ovband{Method: a coarse problem which carries the fine scale}{Section~\ref{sec:manifoldlod}} \\
\midrule
\ovpic{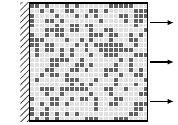} &
\textbf{Starting point: fine-scale problem.}
The fine mesh resolves the microstructure of the whole body, and the fine-scale solution $\buhs$ is in equilibrium in all directions, i.e. the residual vanishes,
\newline\hspace*{\fill}$R(\buhs;\delta\bu) = 0 \quad \forall\,\delta\bu\in V_{h,0}$.\hspace*{\fill}\newline
This is the reference (DNS), which is to be approximated by the proposed LOD, i.e. from a series of problems with far fewer unknowns. Since $R(\bu_h;\delta\bu)=0$ is nonlinear, an iterative scheme is required.&
\raggedright Section~\ref{sec:fineproblem}\newline Eq.~\eqref{eq:finescale} \tabularnewline\addlinespace[1.5mm]
\ovpic{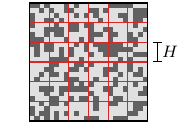} &
\ovstep{1} \textbf{Split the scales.}
A coarse mesh is laid over the body, which neither resolves the microstructure nor is aligned with it.
Every displacement is split into a coarse part, which carries the weighted averages, and a fluctuation around these averages,
\newline\hspace*{\fill}$\bu_h = \bu_H + \buf, \qquad V_{h,0} = V_{H,0}\oplus\Vf$.\hspace*{\fill} &
\raggedright Section~\ref{sec:spaces}\newline Eqs.~\eqref{eq:Vf}, \eqref{eq:decomposition} \tabularnewline\addlinespace[1.5mm]
\ovpic{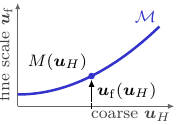} &
\ovstep{2} \textbf{Ideal reconstruction of fine scale.}
For any coarse state $\bu_H$, the fluctuation $\bu_f$ is the one which brings the fine scale into equilibrium while the coarse averages $\bu_H$ are kept fixed,
\newline\hspace*{\fill}$R(\bu_H + \buf(\bu_H);\delta\buf) = 0 \quad \forall\,\delta\buf\in\Vf$.\hspace*{\fill}\newline
The reconstructions $\Mrec(\bu_H) = \bu_H + \buf(\bu_H)$ of all coarse states form the manifold $\manifold$, which contains the fine-scale solution. This step is as expensive as the DNS and is thus an intermediate conceptual step, which provides the representation $\Mrec(\bu_H)$. &
\raggedright Section~\ref{sec:ideal}\newline Eqs.~\eqref{eq:idealcorrector}, \eqref{eq:idealmap}, \eqref{eq:exactness}\newline Figure~\ref{fig:bar} \tabularnewline\addlinespace[1.5mm]
\ovpic{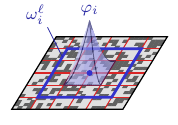} &
\ovstep{3} \textbf{Localize.}
Therefore equilibrium is solved with respect to $\bufi$ on a patch $\patch$ of the body around each coarse vertex,
\newline\hspace*{\fill}$R_i(\bu_H + \bufi(\bu_H);\delta\bufi) = 0 \quad \forall\,\delta\bufi\in\Vfi$,\hspace*{\fill}\newline
$\bu_H$ takes the current values in the iteration. The fine scale fluctuations $\bufi$, serving as patch corrections, are blended by the coarse hat functions,
\newline\hspace*{\fill}$\Mrecl(\bu_H) = \bu_H + (\mathrm{id}-\calP)\,I_h\big(\sum_i \varphi_i\,\bufi(\bu_H)\big)$.\hspace*{\fill}\newline
The patch size $\ell$ controls the error of the method. &
\raggedright Section~\ref{sec:localization}\newline Eqs.~\eqref{eq:patchproblem}, \eqref{eq:localisedmap}\newline Figures~\ref{fig:blend}, \ref{fig:reconstruction}\newline choice of $\calP$: Section~\ref{sec:clement} \tabularnewline\addlinespace[1.5mm]
\ovpic{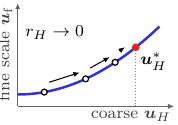} &
\ovstep{4} \textbf{Solve the coarse problem.}
The update of $\bu_H$ is determined such that the reconstruction is in equilibrium also in the coarse directions, i.e.,~along the manifold,
\newline\hspace*{\fill}$r_H(\bu_H;\delta\bu_H) = R\big(\Mrecl(\bu_H);D\Mrecl(\bu_H)[\delta\bu_H]\big) = 0$.\hspace*{\fill}\newline
Each iteration repeats step~3 and 4 to obtain the solution $\buHs$, where $\Mrecl(\buHs)$ approximates $\buhs$ including its oscillations. &
\raggedright Section~\ref{sec:coarse}\newline Eqs.~\eqref{eq:coarseproblem}, \eqref{eq:gaussnewton}, \eqref{eq:schur}\newline Figure~\ref{fig:fe2lod} \tabularnewline
\bottomrule
\end{tabular}
\caption{Workflow of the manifold LOD and guide through Section~\ref{sec:manifoldlod}.
Steps~1 to~4 define the method; the steps which reduce its cost follow in Figure~\ref{fig:overviewefficiency}.
The pictograms are schematic: the microstructure is shown in gray, the coarse mesh in red, and patches and patch solves in blue.
In the pictograms of steps~2 and~4, all coarse and all fine-scale degrees of freedom are represented by one coordinate each, such that the manifold is a curve, cf.~Figure~\ref{fig:bar}(b).}
\label{fig:overview}
\end{figure}

\begin{figure}[tp]
\centering
\footnotesize
\begin{tabular}{@{}p{30mm}@{\hspace{4mm}}p{89mm}@{\hspace{4mm}}p{28mm}@{}}
\toprule
\ovband{Efficiency: far fewer nonlinear patch problems}{Section~\ref{sec:adaptive}} \\
\midrule
\ovpic{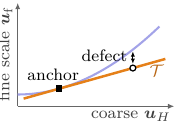} &
\ovstep{5} \textbf{Linearize at anchor $\bu_H^a$.}
The manifold is replaced by its tangent plane at a state for which the patches have been solved,
\newline\hspace*{\fill}$\calT(\bu_H) = \Mrecl(\bu_H^{a}) + D\Mrecl(\bu_H^{a})[\bu_H - \bu_H^{a}]$.\hspace*{\fill}\newline
Step~4 then needs no patch solve in step~3, only the stored $\bufi^{a}$ and $\bT_i$, and each patch is only solved, e.g., once per load step. &
\raggedright Section~\ref{sec:tangentplane}\newline Eqs.~\eqref{eq:taylor}, \eqref{eq:tangentplane}, \eqref{eq:curvaturedefect} \tabularnewline\addlinespace[1.5mm]
\ovpic{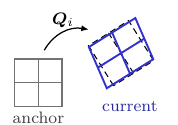} &
\ovstep{6} \textbf{Rotate the anchors.}
The tangent plane is not objective, i.e., a rigid rotation of a patch causes spurious strains due to its anchors.
The stored data are therefore rotated with the patch by a best-fit rotation $\bQ_i$,
\newline\hspace*{\fill}$\bufi^{\bQ}(\bu_H) = \bQ_i\bufi^{a} + \bQ_i\bT_i\bQ_i^{T}\,\Delta_i^{\bQ}$,\hspace*{\fill}\newline
and only the non-rigid part $\Delta_i^{\bQ}$ of the patch motion is linearized. &
\raggedright Section~\ref{sec:corotation}\newline Eqs.~\eqref{eq:corotated}, \eqref{eq:corotatedmap}, \eqref{eq:corotatedhessian}\newline Figures~\ref{fig:corotation}, \ref{fig:objectivity} \tabularnewline\addlinespace[1.5mm]
\ovpic{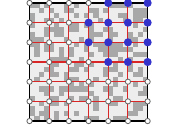} &
\ovstep{7} \textbf{Renew only when/where necessary.}
After each load step, an indicator $\eta_i$ estimates the defect of the tangent plane in each patch from one residual and one back-substitution.
A patch is solved again and its anchor is moved only if
\newline\hspace*{\fill}$\eta_i > \tol$.\hspace*{\fill} &
\raggedright Section~\ref{sec:indicator}\newline Eqs.~\eqref{eq:delta}, \eqref{eq:indicator}, \eqref{eq:criterion}\newline Figure~\ref{fig:indicator}\newline Algorithm~\ref{alg:adaptive} \tabularnewline
\midrule
\multicolumn{3}{@{}p{\dimexpr\linewidth\relax}@{}}{\textbf{Further ingredients.}
Sparse coarse matrix by a local back-projection
operator $\calP$: Section~\ref{sec:clement}.
Solution of the patch problems, storage, and coarse solver: Section~\ref{sec:implementation}.
Accuracy, cost, and limits in two and three dimensions: Section~\ref{sec:examples}.} \\
\bottomrule
\end{tabular}
\caption{Continuation of Figure~\ref{fig:overview}: efficiency of the manifold LOD and guide through Section~\ref{sec:adaptive} and the remaining sections.
Steps~5 to~7 reduce the cost of the method without changing the structure of the coarse problem in step~4.
The colours are those of Figure~\ref{fig:overview}, and the tangent plane is shown in orange.
In the pictogram of step~5, the manifold is again represented as a curve.}
\label{fig:overviewefficiency}
\end{figure}

\subsection{Fine-Scale Problem}
\label{sec:fineproblem}

Let $\B\subset\Rd^d$, $d\in\{2,3\}$, denote the reference configuration of the body with boundary $\partial\B = \partial\B_D\cup\partial\B_N$, where $\partial\B_D$ and $\partial\B_N$ denote the Dirichlet and Neumann boundaries, respectively. The deformation gradient of a displacement field $\bu$ is $\bF(\bu) = \bone + \Grad\bu$, and we write $\bF$ whenever the functional dependence on the displacement is clear from the context.
The heterogeneous material is described by a stored energy density $W(\bX,\bF)$, which depends on the position $\bX\in\B$ through the microstructure.
No assumption on the structure of this dependence is made, in particular $W(\cdot,\bF)$ is neither periodic nor does it vary on a scale which is separated from the size of the body.
The first Piola--Kirchhoff stress and the tangent moduli are
\eb
\bP(\bX,\bF) = \partial_{\bF} W(\bX,\bF)
\qquad\text{and}\qquad
\IA(\bX,\bF) = \partial^2_{\bF\bF} W(\bX,\bF) \, .
\ee
We assume that $W$ is objective, polyconvex in the sense of \cite{Bal:1976:cce}, and it grows unboundedly for $\det\bF\rightarrow 0^+$.
The total potential energy for a body force $\bbf$ and a traction $\bt$ on $\partial\B_N$, which is scaled by a load factor $t\in[0,1]$, reads
\eb
\label{eq:energy}
E(\bu) = \int_{\B} W(\bX,\bF(\bu)) \diff V - \int_{\B} \bbf\cdot\bu \diff V - \int_{\partial\B_N} t\,\bt\cdot\bu \diff A \, .
\ee
The body force and the traction do not depend on the deformation, i.e.,~they keep their direction, and the prescribed Dirichlet displacement $\bar{\bu}$ is scaled by the same load factor, such that $\bu = t\,\bar{\bu}$ on $\partial\B_D$. In contrast, the body force is not scaled, i.e.,~it acts in full from the first load step on.
The body is discretized by a mesh $\cTh$ of quadrilateral or hexahedral elements which resolves the microstructure.
Let $\Vh$ denote the associated space of continuous, piecewise multilinear vector fields and $V_{h,0}\subset\Vh$ the subspace of fields which vanish on $\partial\B_D$.
The fine-scale solution $\buhs\in\Vh$ at the load factor $t$, where the star marks a solution, satisfies the Dirichlet conditions
and the stationarity condition
\eb
\label{eq:finescale}
R(\buhs;\delta\bu) \defeq \int_{\B} \bP(\bX,\bF(\buhs)):\Grad\delta\bu \diff V - \fext(\delta\bu) = 0
\qquad\forall\,\delta\bu\in V_{h,0} \, ,
\ee
where $\fext(\delta\bu) = \int_{\B} \bbf\cdot\delta\bu \diff V + \int_{\partial\B_N} t\,\bt\cdot\delta\bu \diff A$ collects the two load terms of~\eqref{eq:energy}.
The residual is the directional derivative of the energy~\eqref{eq:energy} in the direction of the test function $\delta\bu$, $R(\bu;\delta\bu) = \frac{\mathrm{d}}{\mathrm{d}\varepsilon}E(\bu+\varepsilon\delta\bu)\big|_{\varepsilon=0}$, such that~\eqref{eq:finescale} states that the energy is stationary in all directions $\delta\bu\in V_{h,0}$.
The linearization of the residual at a state $\bu$ in the direction $\Delta\bu$ yields
the bilinear form
\eb
K(\bu;\delta\bu,\Delta\bu) = \int_{\B} \Grad\delta\bu : \IA(\bX,\bF(\bu)) : \Grad \Delta\bu \diff V \, .
\ee
Problem~\eqref{eq:finescale} is the DNS which serves as the reference in this work.
The aim of the multiscale method is to approximate $\buhs$, including its fine-scale oscillations, from a problem with far fewer unknowns.

\subsection{Coarse Space and Fine-Scale Space}
\label{sec:spaces}

Let $\cTH$ be a coarse mesh of size $H$ such that the fine mesh~$\cTh$ is obtained from $\cTH$ by uniform refinement.
The coarse mesh does not resolve the microstructure and is not aligned with it.
The coarse space $\VH\subset\Vh$ is spanned by the vector-valued nodal basis functions $\varphi_{p}\,\be_k$, where $\varphi_{p}$ is the multilinear hat function of the coarse vertex $\bz_p\in\NH$, cf.~Figure~\ref{fig:blend}(a) for a one-dimensional example, and $\be_k$ the $k$-th unit vector.
Here, $\bz_p$ denotes the reference position of the $p$-th coarse vertex and $\NH$ the set of all coarse vertices.
Throughout, the index $p$ refers to an arbitrary coarse vertex, whereas the index $i$ is used for the vertex in the center of a patch, cf.~Section~\ref{sec:localization}, and $k$ is reserved for the coordinate directions.
For ease of presentation, we assume that the prescribed displacements on $\partial\B_D$ can be represented exactly by a coarse finite element function, i.e.,~they are piecewise multilinear on the coarse boundary mesh, which holds for all examples in this work.
The coarse vertices which do not lie on $\partial\B_D$ are denoted by $\NH^0$ and their corresponding nodal basis functions span the subspace $V_{H,0}=\VH\cap V_{h,0}$.

The fine-scale space collects all fields which are not seen by the weighted averages over the coarse hat functions, i.e.
\eb
\label{eq:Vf}
\Vf \defeq \Big\{ \bv\in V_{h,0} \;:\; \int_{\B} \varphi_{p}\,\bv \diff V = \bzero \quad \forall\, \bz_p\in\NH^0 \Big\} \, .
\ee
The constraint of vanishing coarse averages will later be incorporated in terms of Lagrange multipliers. Equation~\eqref{eq:Vf}
is the kernel of the $L^2$ projection $\PiL: V_{h,0}\rightarrow V_{H,0}$, and it yields the direct decomposition
\eb
\label{eq:decomposition}
V_{h,0} = V_{H,0} \oplus \Vf \, .
\ee
Every field $\bu_h\in V_{h,0}$ thus splits uniquely into $\bu_h = \bu_H + \buf$ with $\bu_H\in V_{H,0}$ and $\buf\in\Vf$.
Testing this splitting with $\varphi_{p}$ and using~\eqref{eq:Vf} for $\buf$ shows that the coarse part has the same weighted averages as $\bu_h$,
\eb
\label{eq:averages}
\int_{\B}\varphi_{p}\,\bu_H \diff V = \int_{\B}\varphi_{p}\,\bu_h \diff V \qquad\forall\, \bz_p\in\NH^0 \, ,
\ee
i.e.,~$\bu_H = \PiL\bu_h$.
In terms of the coefficients of $\bu_H$, \eqref{eq:averages} is a linear system with the coarse mass matrix, which is revisited in Section~\ref{sec:clement}.
Note that the constraints in~\eqref{eq:Vf} act componentwise.
Rigid body motions and all other affine fields are contained in $\VH$, hence $\Vf$ contains no rigid body modes.

\subsection{Ideal Reconstruction}
\label{sec:ideal}

Before introducing the localized reconstruction in the next section, let us first consider an abstract reformulation of the full fine-scale problem.
In the linear LOD, the decomposition~\eqref{eq:decomposition} is used to correct each coarse basis function by an element of $\Vf$.
The fine-scale part of the solution is then a linear function of the coarse part, which is not true for a nonlinear material.
Following \cite{LarPer:2026:tmm}, we instead define the fine-scale part as a nonlinear function of the coarse state.
Throughout, $\bu$ denotes displacement fields with indices indicating the associated scale, e.g.,~$\bu_H$ for any coarse displacement which satisfies the Dirichlet conditions. Variations, i.e.,~the directions of the derivative of the energy and thus the test functions, are denoted by $\delta(\cdot)$, e.g.,~$\delta\bu_H$ and $\delta\buf$, and linearizations, i.e.,~the second directions or trial functions, by $\Delta(\cdot)$; solutions are marked by a star as in~\eqref{eq:finescale}.
For such a coarse displacement $\bu_H\in\VH$, the fine-scale correction $\buf(\bu_H)\in\Vf$ is the solution of
\eb
\label{eq:idealcorrector}
R(\bu_H + \buf(\bu_H);\delta\buf) = 0 \qquad \forall\,\delta\buf\in\Vf \, ,
\ee
and the ideal reconstruction is the map
\eb
\label{eq:idealmap}
\Mrec(\bu_H) = \bu_H + \buf(\bu_H) \, .
\ee
Note that this map is introduced here on purpose to actually allow for a separated treatment of the coarse and fine parts of the displacements.
Since the residual is the derivative of the energy~\eqref{eq:energy}, problem~\eqref{eq:idealcorrector} is the stationarity condition of the constrained minimization of $E(\bu_H + \buf)$ over all $\buf\in\Vf$.
In other words, the correction brings the fine scale into equilibrium while the coarse averages are kept fixed.
Note that~\eqref{eq:idealcorrector} is tested with the fine-scale functions $\delta\buf\in\Vf$ only, i.e.,~the energy is stationary in all fine-scale directions.
It therefore holds for every coarse displacement $\bu_H$, i.e.,~the fine scale is in equilibrium for arbitrary coarse averages, while the residual in the coarse directions does not vanish in general.
The coarse solution $\buHs$ itself is determined by the equilibrium in the coarse directions (coarse-scale equilibrium), which is imposed by the coarse problem in Section~\ref{sec:coarse}.

For a fixed coarse displacement $\bu_H$, problem~\eqref{eq:idealcorrector} is nonlinear in the correction and is solved by a Newton method.
With the iterate $\buf^{k}\in\Vf$, the increment $\Delta\buf\in\Vf$ solves the linearization of~\eqref{eq:idealcorrector} with respect to the correction,
\eb
\label{eq:idealnewton}
K\big(\bu_H + \buf^{k};\,\delta\buf,\,\Delta\buf\big) = -R\big(\bu_H + \buf^{k};\delta\buf\big) \qquad\forall\,\delta\buf\in\Vf \, ,
\ee
and the update is $\buf^{k+1} = \buf^{k} + \Delta\buf$.

In terms of computational homogenization, the correction $\buf(\bu_H)$ is the displacement fluctuation, which is superimposed on the coarse displacement and is normalized by vanishing weighted averages instead of periodicity or a vanishing mean.
The image of the reconstruction map $\Mrec$ is the reconstruction manifold
\eb
\label{eq:manifold}
\manifold = \big\{ \Mrec(\bu_H) \;:\; \bu_H\in\VH \text{ satisfies the Dirichlet data} \big\} \subset \Vh \, ,
\ee
which is parametrized by the coarse space.

\begin{figure}[tbp]
\centering
\curvefigw{\textwidth}{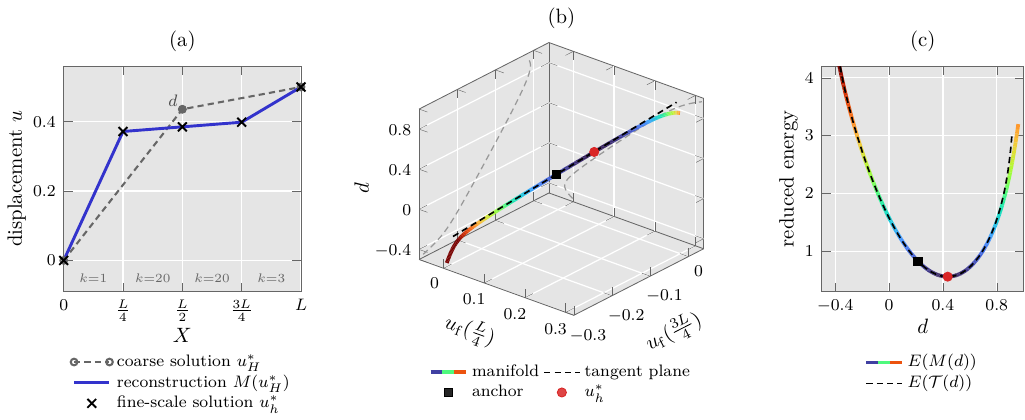}
\caption{One-dimensional bar with four fine and two coarse elements.
(a) Coarse solution $u_H^{*}$, its reconstruction $\Mrec(u_H^{*})$, and the fine-scale solution $u_h^{*}$.
Note that $d = u_H^{*}(L/2)$ differs from $u_h^{*}(L/2)$, since the coarse state is defined by the weighted averages~\eqref{eq:averages}.
(b) The reconstruction manifold as a curve in the space of the coarse coefficient $d$ and the two fine-scale coefficients, together with its tangent plane at an anchor state.
The dashed gray lines are the projections of the manifold onto the two vertical coordinate planes, i.e.,~each fine-scale coefficient over $d$, and show that it is curved in both fine-scale coefficients.
All three coordinates are displacement coefficients, i.e.,~the vertical axis is not the energy.
The energy is shown by the color instead, which is the reduced energy of (c), such that the fine-scale solution is the point of minimal energy on the manifold.
(c) Reduced energy along the manifold and along the tangent plane.
The minimum along the manifold is the fine-scale solution, and the minimum along the tangent plane deviates from it by $1.5\cdot 10^{-4}$ in $d$.
}
\label{fig:bar}
\end{figure}

The idea is illustrated in Figure~\ref{fig:bar} for a one-dimensional bar of length $L$ with four fine elements and two coarse elements.
The fine elements have the stiffnesses $k = 1$, 20, 20, and 3, and the energy density is $W_k(\lambda) = k\,[(\lambda^2-1)/2 - \ln\lambda]$ with the stretch $\lambda = 1 + u'$.
The bar is fixed at the left end, and the displacement $0.5\,L$ is prescribed at the right end.
The coarse space then has the single free coefficient $d$ at the middle vertex, and the fine-scale space~\eqref{eq:Vf} is two-dimensional.
For each value of $d$, the two fine-scale coefficients follow from the fine-scale equilibrium~\eqref{eq:idealcorrector}, such that the reconstruction is a curve in a three-dimensional space, see Figure~\ref{fig:bar}(b).
Every point of this curve is in fine-scale equilibrium, but only one of them is also in coarse-scale equilibrium.
For a linear material this curve is a straight line, whose direction is the corrected basis function of the linear LOD.
For the nonlinear material it is curved.
The coarse problem determines $d$ from the coarse-scale equilibrium, i.e.,~it selects the point of minimal energy on the curve, see Figure~\ref{fig:bar}(c), and this point is the fine-scale solution.
Note that the reconstruction differs from the coarse state also at the coarse vertex, since the fine-scale space is defined by weighted averages and not by nodal values.

The analysis in \cite{LarPer:2026:tmm} relies on strong monotonicity, which does not hold in hyperelasticity.
Consequently, problem~\eqref{eq:idealcorrector} may have several solutions, e.g.,~buckling of slender soft ligaments.
As in any incremental finite-strain computation, the solution is selected by starting the iteration from the previous state.
Where the tangent $K(\Mrec(\bu_H);\cdot,\cdot)$ is positive definite on $\Vf$, the implicit function theorem provides a locally unique and differentiable correction.
This is verified in every computation, since the patch problems are solved by a sparse Cholesky decomposition, see Section~\ref{sec:patchsolve}.

With this definition at hand, three properties follow which are crucial for the application to solid mechanics and which are thus discussed in detail in the following paragraphs:
(i) the method is exact without localization, i.e.,~the fine-scale solution itself lies on the manifold,
(ii) the reconstruction is objective, and
(iii) its derivative, which provides the test and trial functions of the coarse problem, is obtained from the corrector problem of the linear LOD for the tangent moduli at the reconstructed state.

\textit{(i) Exactness without localization.}
Property~(i) is the motivation for a nonlinear reconstruction, since it implies that the approximation error of the method is caused by the localization in Section~\ref{sec:localization} only, and not by the representation of the fine scale.
In order to show~(i), let $\buHs\in\VH$ denote the coarse function which satisfies the Dirichlet conditions and has the same weighted averages as the fine-scale solution, i.e.,~$\int_{\B}\varphi_{p}\,\buHs \diff V = \int_{\B}\varphi_{p}\,\buhs \diff V$ for all $\bz_p\in\NH^0$.
This function exists, since the Dirichlet conditions can be represented in $\VH$ by the assumption of Section~\ref{sec:spaces}, and its remaining coefficients follow from the weighted averages as in~\eqref{eq:averages}.
The difference $\buhs - \buHs$ vanishes on $\partial\B_D$, since both fields satisfy the same Dirichlet conditions, and its weighted averages vanish by the definition of $\buHs$.
Hence, $\buhs - \buHs\in\Vf$, i.e.,~$\buHs$ and $\buhs - \buHs$ are the coarse and the fine-scale part of $\buhs$ in the sense of~\eqref{eq:decomposition}.
Moreover, $\buhs$ satisfies~\eqref{eq:finescale} for all test functions in $V_{h,0}$, and in particular for all $\delta\buf\in\Vf\subset V_{h,0}$.
Therefore, $\buf^{*} = \buhs - \buHs$ is a solution of~\eqref{eq:idealcorrector} for the coarse state $\buHs$, and since the correction is locally unique, it is the correction $\buf(\buHs)$ on the branch which is selected along the load path.
This yields
\eb
\label{eq:exactness}
\buhs = \buHs + \buf^{*} = \Mrec(\buHs) \qquad\text{with}\qquad \buf^{*} = \buf(\buHs) \, .
\ee
In Section~\ref{sec:coarse} we show that the coarse problem recovers this coarse state.
In contrast, methods with linear correctors represent the fine-scale part as a linear function of the coarse part, such that the fine-scale equilibrium~\eqref{eq:idealcorrector} is only satisfied up to a consistency error, which is of second order in the strain and is not reduced by the coarse mesh size.

\textit{(ii) Objectivity of the reconstruction map.}
Let $\bQ$ be a rotation matrix and $\bu_H\in\VH$ a coarse displacement.
If the deformed configuration $\bX + \bu_H$ is rotated by $\bQ$, the coarse displacement becomes
\eb
\bu_H^{\bQ} = \bQ\,(\bX + \bu_H) - \bX = \bQ\bu_H + (\bQ-\bone)\bX \, ,
\ee
which is an element of $\VH$, since affine fields are contained in $\VH$, and the rotated deformation gradient becomes $\bQ\bF$.
Since the constraints in~\eqref{eq:Vf} are linear and $\bQ$ is constant, the rotated correction $\bQ\buf(\bu_H)$ is an element of $\Vf$.
With $\bP(\bQ\bF) = \bQ\bP(\bF)$, which follows from the objectivity of $W$, it solves~\eqref{eq:idealcorrector} for $\bu_H^{\bQ}$ with rotated loads and Dirichlet data, i.e.,~$\buf(\bu_H^{\bQ}) = \bQ\buf(\bu_H)$ by the local uniqueness of the correction, and hence
\eb
\label{eq:objectivity}
\Mrec(\bu_H^{\bQ}) = \bu_H^{\bQ} + \buf(\bu_H^{\bQ}) = \bQ\bu_H + (\bQ-\bone)\bX + \bQ\buf(\bu_H) = \bQ\,\Mrec(\bu_H) + (\bQ-\bone)\bX \, .
\ee

\textit{(iii) Derivative.}
As will be shown in Section~\ref{sec:coarse}, the coarse problem seeks the stationary point of the energy on the manifold, i.e.,~of $E(\Mrec(\bu_H))$ with respect to $\bu_H$, cf.~Figure~\ref{fig:bar}(c).
By the chain rule, the variation of this energy is $R(\Mrec(\bu_H);D\Mrec(\bu_H)[\delta\bu_H])$, where $D\Mrec(\bu_H)[\delta\bu_H]$ denotes the Fr\'echet derivative of the map~$\Mrec$ at~$\bu_H$ in the direction of~$\delta\bu_H$.
{Thereby, the derivative of the reconstruction map provides the test functions of the coarse problem.
It thus takes the role of the corrected basis functions of the linear LOD, which are recovered for a linear material.
This derivative, whose range is the tangent space $T_{\Mrec(\bu_H)}\manifold = \left\{ D\Mrec (\bu_H)[\delta\bu_H]  \,:\,\delta\bu_H \in V_{H,0} \right\}$ of the manifold $\manifold$, reads $D\Mrec(\bu_H)[\delta\bu_H] = \delta\bu_H + D\buf(\bu_H)[\delta\bu_H]$.
The derivative of the correction requires a second linearization of~\eqref{eq:idealcorrector}, which is not to be confused with the Newton linearization~\eqref{eq:idealnewton}.
Once the correction is computed, \eqref{eq:idealcorrector} holds for every $\bu_H$, and its derivative with respect to the coarse displacement in the direction $\Delta\bu_H$ yields
\eb
\label{eq:idealtangent}
K\big(\Mrec(\bu_H);\,\delta\buf,\,\Delta\bu_H + D\buf(\bu_H)[\Delta\bu_H]\big) = 0 \qquad\forall\,\delta\buf\in\Vf \, ,
\ee
i.e.,~explicitly
\ebn
\int_{\B} \Grad\delta\buf : \IA\big(\bX,\bF(\Mrec(\bu_H))\big) : \Grad\big(\Delta\bu_H + D\buf(\bu_H)[\Delta\bu_H]\big) \diff V = 0 \qquad\forall\,\delta\buf\in\Vf \, ,
\een
which is the corrector problem of the linear LOD for the tangent moduli at the reconstructed state.
With the unknown on the left-hand side, \eqref{eq:idealtangent} reads
\ebn
K\big(\Mrec(\bu_H);\,\delta\buf,\,D\buf(\bu_H)[\Delta\bu_H]\big) = -K\big(\Mrec(\bu_H);\,\delta\buf,\,\Delta\bu_H\big) \qquad\forall\,\delta\buf\in\Vf \, ,
\een
i.e.,~the operator of the converged Newton iteration~\eqref{eq:idealnewton} with the coarse direction instead of the residual on the right-hand side.

Together with~\eqref{eq:idealcorrector}, property~(iii) also shows in which sense the method is an orthogonal decomposition.
By~\eqref{eq:idealcorrector}, the residual on the manifold $\manifold$ is orthogonal to $\Vf$.
Furthermore, by~\eqref{eq:idealtangent}, every tangent vector $D\Mrec(\bu_H)[\delta\bu_H]$ is orthogonal to $\Vf$ with respect to the fine-scale tangent $K(\Mrec(\bu_H);\cdot,\cdot)$, i.e.,~the linearized elasticity at the reconstructed state.
If $K$ is positive definite on $\Vf$, as assumed above for the differentiability of the correction, the $K$-orthogonal complement of $\Vf$ in $V_{h,0}$ intersects $\Vf$ only in zero and has the dimension of $V_{H,0}$.
Since $D\Mrec(\bu_H)$ is injective (its coarse part is $\delta\bu_H$, and therefore its image has the dimension of $V_{H,0}$), the tangent space of $\manifold$ at $\Mrec(\bu_H)$ coincides with this complement,
\eb
\label{eq:tangentspace}
T_{\Mrec(\bu_H)}\manifold = D\Mrec(\bu_H)[V_{H,0}] = \big\{ \Delta\bu\in V_{h,0} \;:\; K\big(\Mrec(\bu_H);\delta\buf,\Delta\bu\big) = 0 \quad \forall\,\delta\buf\in\Vf \big\} \, .
\ee
Hence, the decomposition~\eqref{eq:decomposition} is complemented by the state-dependent orthogonal decomposition
\eb
\label{eq:statedecomposition}
V_{h,0} = T_{\Mrec(\bu_H)}\manifold \oplus \Vf \, ,
\ee
which reduces to the one of the linear LOD for a linear material.
In contrast to the linear LOD, there is no fixed multiscale space which is orthogonal to $\Vf$, and $\manifold$ is the graph of a nonlinear map from the coarse space into $\Vf$.

In summary, the decomposition~\eqref{eq:decomposition} of Section~\ref{sec:spaces} splits every field into a coarse and a fine-scale part by the weighted averages, independently of the material.
The reconstruction~\eqref{eq:idealmap} adds which fine-scale part belongs to a given coarse displacement, namely the one in fine-scale equilibrium~\eqref{eq:idealcorrector}, and the manifold $\manifold$ collects all fields of this kind, among them the fine-scale solution by~\eqref{eq:exactness}.
At each point of $\manifold$, the directions in $V_{h,0}$ are in turn split by~\eqref{eq:statedecomposition} into the tangent space of $\manifold$ and $\Vf$, which, in contrast to~\eqref{eq:decomposition}, is orthogonal with respect to the energy at the current state.

\subsection{Localized Reconstruction}
\label{sec:localization}

\begin{figure}[tbp]
\centering
\curvefigw{\textwidth}{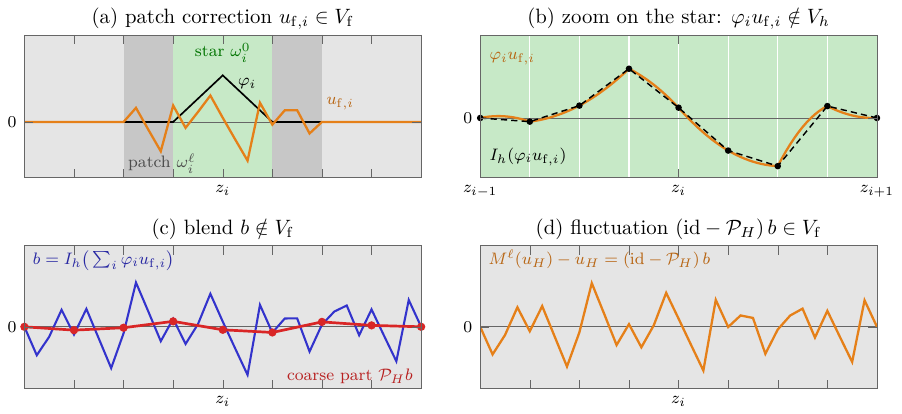}
\caption{Localized reconstruction~\eqref{eq:localisedmap} for a one-dimensional bar with eight coarse and 32 fine elements, a two-phase stiffness, and $\ell=1$.
The ticks mark the coarse vertices.
(a) Patch $\patch$ (dark gray), star $\vstar$ (green), and hat function $\varphi_i$ (not to scale) of the coarse vertex $z_i$, and its patch correction $u_{\mathrm{f},i}\in\Vf$.
(b) Zoom on the star, i.e.,~on two coarse elements, where the white lines mark the fine vertices: the product $\varphi_i u_{\mathrm{f},i}$ is quadratic within each fine element, hence not in $\Vh$, and is replaced by its nodal interpolant (dashed).
(c) The interpolated blend $b$ of all patches is in $\Vh$ but not in $\Vf$, since its weighted averages do not vanish, i.e.,~it has a coarse part $\calP b$, here with $\calP=\PiL$.
(d) Without this part, the blend is again in $\Vf$ and is the fluctuation $\Mrecl(u_H)-u_H$ which the localized reconstruction adds to the coarse state.}
\label{fig:blend}
\end{figure}

The ideal correction~\eqref{eq:idealcorrector} is a global fine-scale problem and thus as expensive as the DNS.
The more efficient alternative in terms of the manifold LOD replaces it by independent fine-scale problems on vertex patches of the coarse mech.
For each coarse vertex $\bz_i\in\NH$, let $\vstar$ denote its vertex star, i.e.,~the support of the hat function~$\varphi_i$, and $\patch$ the patch which is obtained by adding $\ell$ layers of coarse elements to the star.
Both are shown in Figure~\ref{fig:blend}(a) for a one-dimensional bar, together with the hat function $\varphi_i$ and the solution of the patch problem which is introduced next.
The patch fine-scale space $\Vfi$ consists of all fields in $\Vf$ which are supported in $\patch$, i.e.,~which vanish outside of the patch and hence at its artificial boundary.
The patch correction $\bufi(\bu_H)\in\Vfi$, i.e.,~the patch counterpart of $\buf(\bu_H)$, solves
\eb
\label{eq:patchproblem}
\int_{\patch} \bP\big(\bX,\bF(\bu_H+\bufi)\big):\Grad\delta\bufi \diff V = \fext^{\patch}(\delta\bufi) \qquad\forall\,\delta\bufi\in\Vfi \, ,
\ee
with respect to the fine-scale displacement fluctuations per patch, where $\fext^{\patch}$ denotes the loads restricted to the patch.
Body forces and tractions on $\partial\B_N$ therefore enter the patch problems, and the correction vanishes only on the artificial part of the patch boundary and on $\partial\B_D$.
Each patch problem thereby represents a constrained minimization of the patch energy.
Let $R_i$ and $K_i$ denote the residual and its linearization with the integrals and loads restricted to $\patch$, such that~\eqref{eq:patchproblem} reads $R_i(\bu_H+\bufi;\delta\bufi) = 0$.
As in~\eqref{eq:idealnewton}, the patch problem is solved by a Newton method, where the increment $\Delta\bufi\in\Vfi$ of the iterate $\bufi^{k}$ solves
\eb
\label{eq:patchnewton}
K_i\big(\bu_H + \bufi^{k};\,\delta\bufi,\,\Delta\bufi\big) = -R_i\big(\bu_H + \bufi^{k};\delta\bufi\big) \qquad\forall\,\delta\bufi\in\Vfi \, .
\ee
The patch corrections are blended by the partition of unity of the coarse hat functions, and the result is projected back onto the fine-scale space,
\eb
\label{eq:localisedmap}
\Mrecl(\bu_H) = \bu_H + (\mathrm{id} - \calP)\, I_h\Big( \sum_{\bz_i\in\NH} \varphi_i\,\bufi(\bu_H) \Big) \, ,
\ee
where $I_h$ is the nodal interpolation onto $\Vh$ and $\calP$ is the back-projection
operator.
The blend uses only the restriction of $\bufi$ to the star $\vstar$, which lies $\ell$ coarse layers away from the artificial patch boundary.
The interpolation is required since the products $\varphi_i\,\bufi$ are not elements of $\Vh$.
Since the product with $\varphi_i$ does not preserve the constraints in~\eqref{eq:Vf}, the interpolated blend $\bb = I_h(\sum_i\varphi_i\,\bufi)$ is an element of $V_{h,0}$ but not of $\Vf$.
By~\eqref{eq:decomposition} and~\eqref{eq:averages} it has the coarse part $\PiL\bb\neq\bzero$, such that $\bu_H + \bb$ has the coarse part $\bu_H + \PiL\bb$ instead of $\bu_H$.
In \cite{LarPer:2026:tmm} this coarse part is subtracted, i.e.,~$\calP = \PiL$, which leaves the fine-scale part $(\mathrm{id}-\PiL)\,\bb\in\Vf$ of the blend and requires the solution of a system with the coarse mass matrix.
We come back to the choice of $\calP$ in Section~\ref{sec:clement}.

Figure~\ref{fig:blend} illustrates the blend and the role of the two operators for a one-dimensional bar.
The hat function $\varphi_i$ vanishes outside of the star and thus cuts out the part of the patch correction on the star, see Figure~\ref{fig:blend}(a).
This multiplication has two side effects, each of which is repaired by one of the operators.
First, the product of the two piecewise multilinear functions $\varphi_i$ and $\bufi$ is of higher polynomial degree within each fine element, i.e.,~piecewise quadratic for the bar in Figure~\ref{fig:blend}(b), and thus not an element of $\Vh$.
The nodal interpolation $I_h$ replaces it by the fine finite element function with the same nodal values.
Second, the weighted averages of the patch correction vanish, but those of the product do not, since the weight $\varphi_i$ changes the balance between the positive and the negative parts of the oscillation.
The blend of all patches therefore has a coarse part, see Figure~\ref{fig:blend}(c), i.e.,~it would change the coarse state which it is supposed to correct.
Without this part, see Figure~\ref{fig:blend}(d), the blend is the localized counterpart of the correction $\buf(\bu_H)$ in the ideal reconstruction~\eqref{eq:idealmap} and thus,
the reconstruction is again the sum of the coarse state and a fluctuation in $\Vf$, such that the coarse part of $\Mrecl(\bu_H)$ is $\bu_H$ itself.

The derivative of the localized reconstruction is obtained by the same blending from the patch tangents $D\bufi(\bu_H)$.
Since the blending, the interpolation, and the back-projection are linear, it reads
\eb
\label{eq:localisedtangent}
D\Mrecl(\bu_H)[\delta\bu_H] = \delta\bu_H + (\mathrm{id} - \calP)\, I_h\Big( \sum_{\bz_i\in\NH} \varphi_i\,D\bufi(\bu_H)[\delta\bu_H] \Big) \, .
\ee
As in~\eqref{eq:idealtangent}, the patch tangents follow from the derivative of the solved patch problem~\eqref{eq:patchproblem} with respect to the coarse displacement,
\eb
\label{eq:patchtangent}
K_i\big(\bu_H + \bufi;\,\delta\bufi,\,D\bufi(\bu_H)[\Delta\bu_H]\big) = -K_i\big(\bu_H + \bufi;\,\delta\bufi,\,\Delta\bu_H\big) \qquad\forall\,\delta\bufi\in\Vfi \, ,
\ee
where the directions $\Delta\bu_H$ are the coarse basis functions of the patch.
This is the operator of the last patch Newton iteration~\eqref{eq:patchnewton} with different right-hand sides, such that all of them share its factorization.

\begin{figure}[tbp]
\centering
\begin{subfigure}[b]{0.46\textwidth}\centering
\fieldfig{width=\textwidth}{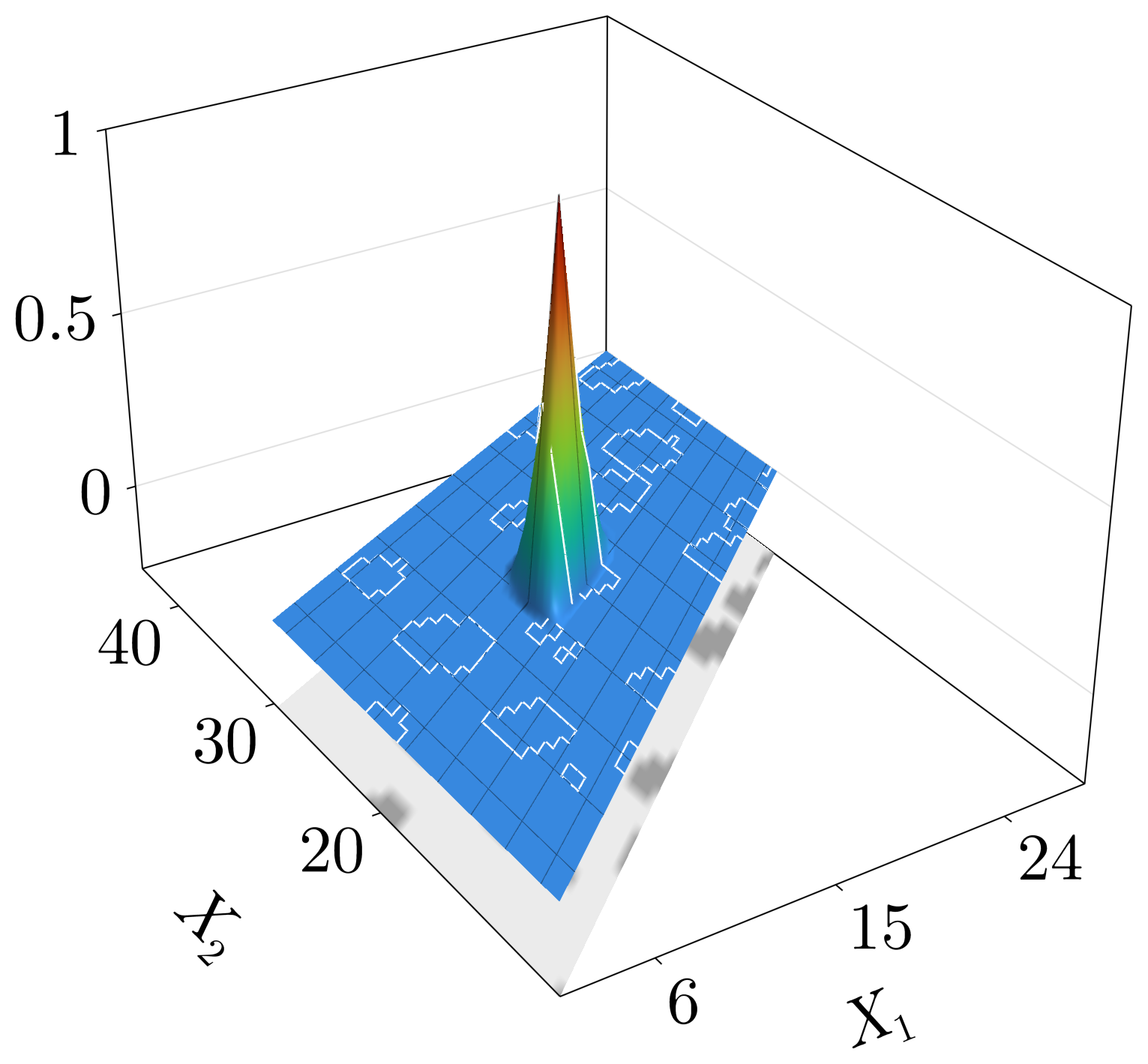}
\caption{coarse ansatz function $\varphi_{p}\,\be_2$}\end{subfigure}\hfill
\begin{subfigure}[b]{0.46\textwidth}\centering
\fieldfig{width=\textwidth}{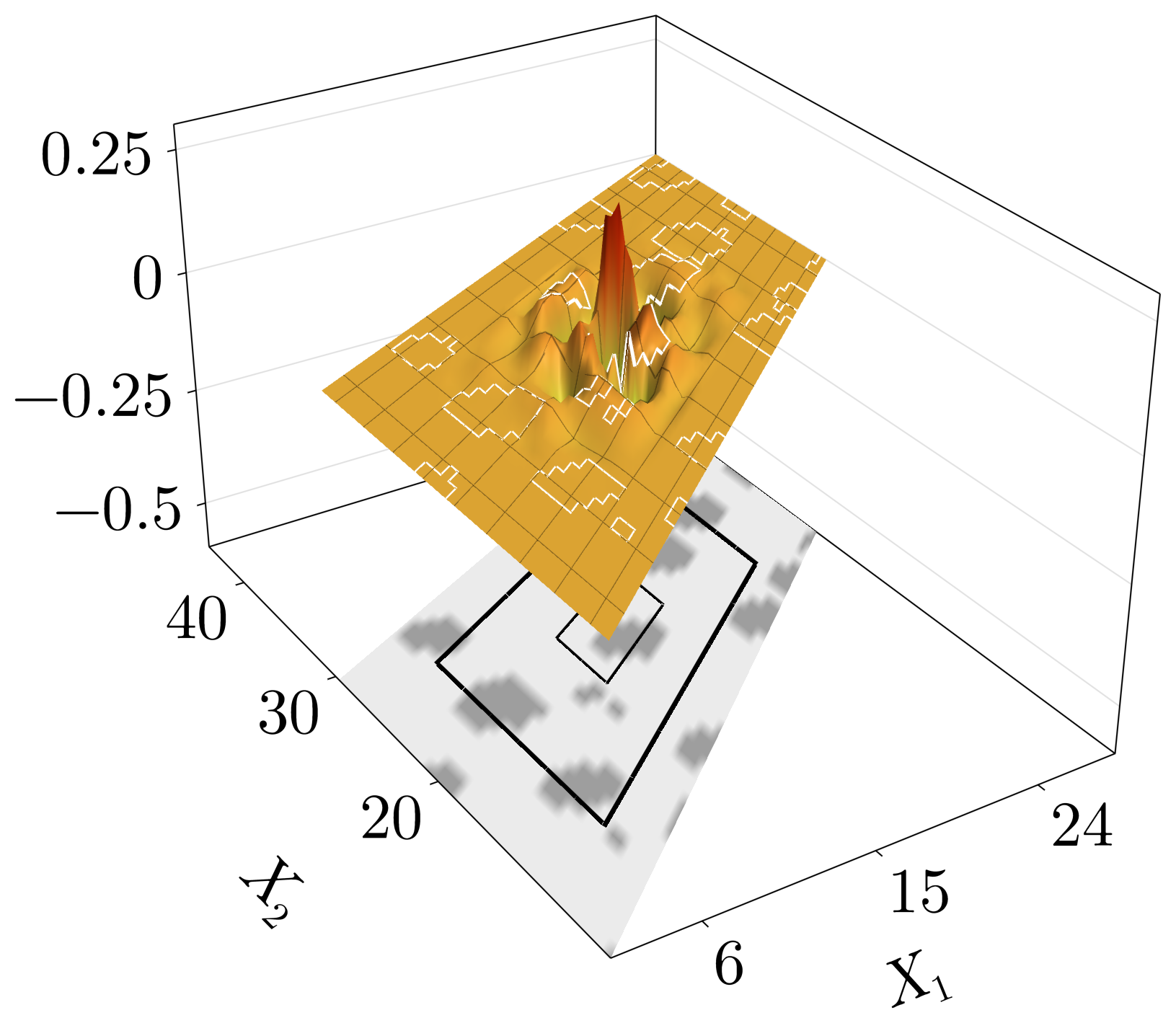}
\caption{patch tangent $D\bufi[\varphi_{p}\,\be_2]$ on $\patch$, $i=p$}\end{subfigure}

\begin{subfigure}[b]{0.46\textwidth}\centering
\fieldfig{width=\textwidth}{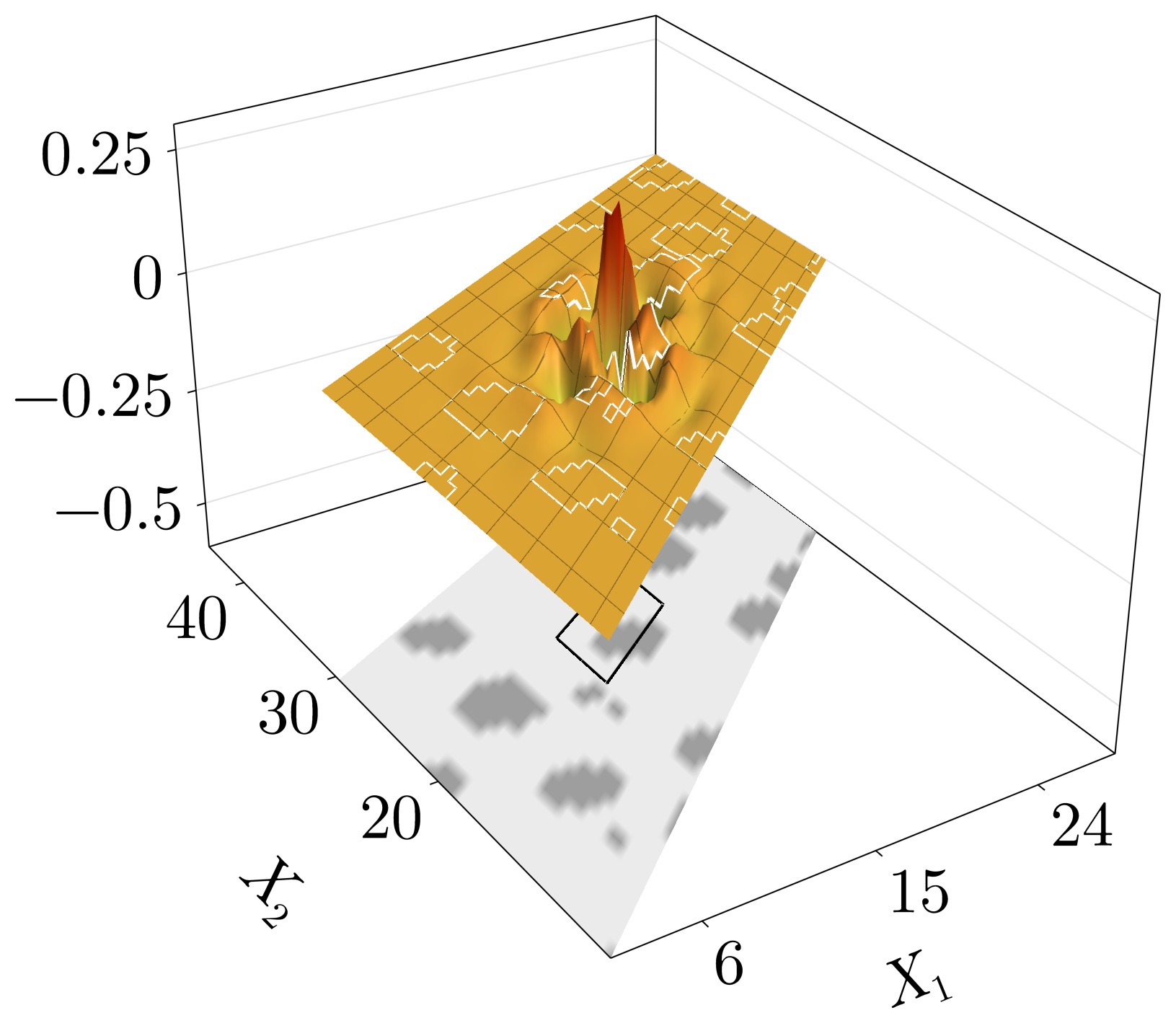}
\caption{blended patch tangents, projected back}\end{subfigure}\hfill
\begin{subfigure}[b]{0.46\textwidth}\centering
\fieldfig{width=\textwidth}{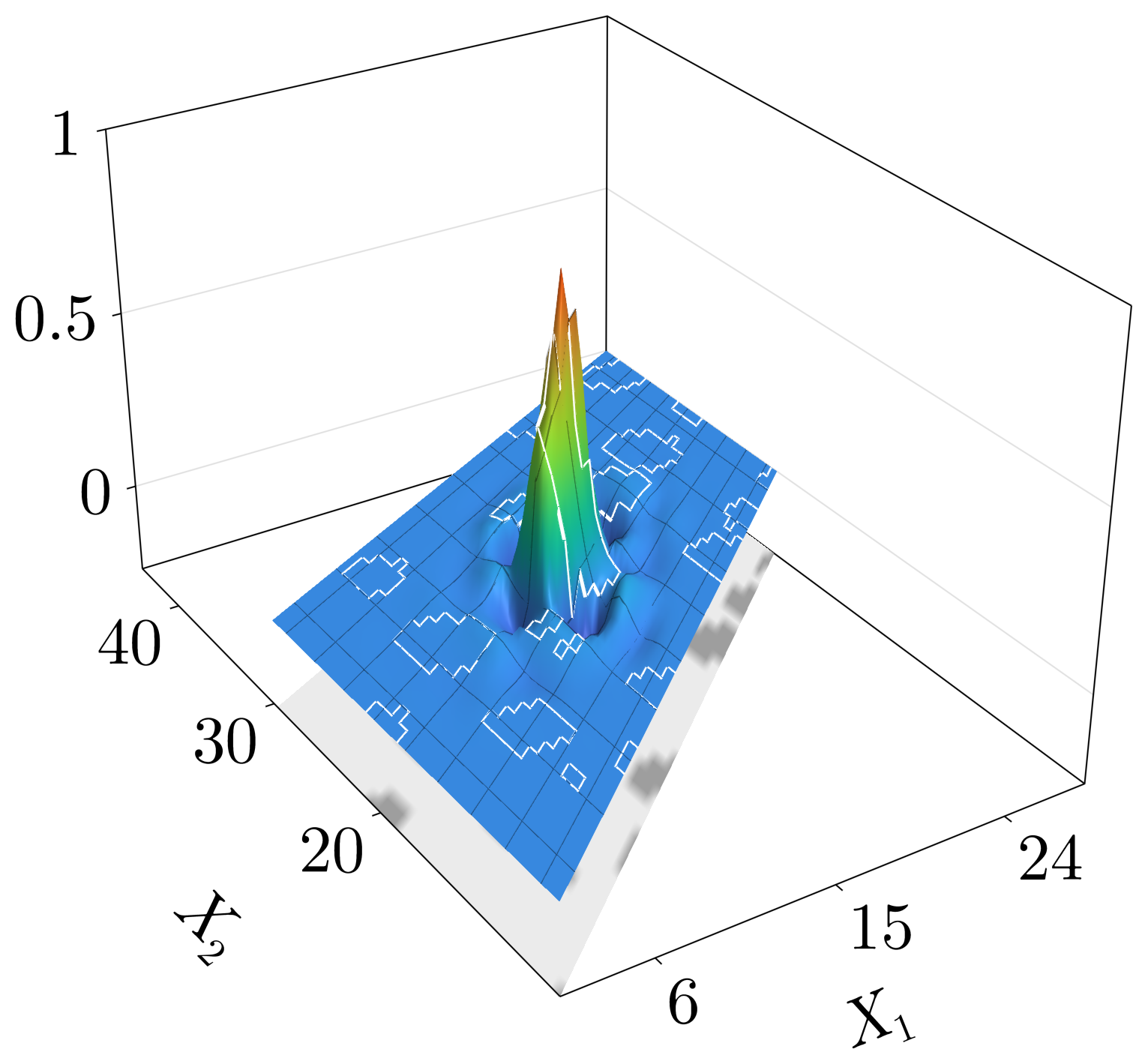}
\caption{multiscale ansatz function $D\Mrecl(\buHs)[\varphi_{p}\,\be_2]$}\end{subfigure}
\caption{Steps of the localized reconstruction for one coarse ansatz function of the Cook's membrane of Section~\ref{sec:cook} at the final load, with $\ell=2$.
Shown is the component in the direction $\be_2$ over an excerpt of the mid-plane $X_3=4$, with the function value on the vertical axis.
The floor shows the stiff inclusions in gray, the vertex star (thin), and the patch $\patch$ (thick, in (b)), and the white lines on the surfaces are the phase boundaries.
The grid lines on the surfaces are the coarse mesh.
The patch tangent in (b) vanishes at the patch boundary and reaches values up to $-0.52$ close to the center, i.e.,~the fine-scale part is of the same order as the coarse function itself.
The sum of (a) and (c) is the test and trial function of the coarse problem in (d), which has a peak value of $0.78$ and follows the inclusions.}
\label{fig:reconstruction}
\end{figure}

Figure~\ref{fig:reconstruction} illustrates these steps for one coarse ansatz function of the three-dimensional example in Section~\ref{sec:cook}.
The coarse hat function is the right-hand side of the linearized patch problems, each patch answers with a fine-scale response which decays toward the patch boundary, and the partition of unity and the back-projection turn the responses of all patches which contain the coarse vertex into the fine-scale part of the multiscale ansatz function.
The same steps applied to the nonlinear patch corrections yield the reconstruction~\eqref{eq:localisedmap} itself.
In contrast to the corrected basis functions of the linear LOD, the function in Figure~\ref{fig:reconstruction}(d) depends on the current coarse state.

The localization affects the three properties of Section~\ref{sec:ideal} differently.
The objectivity~\eqref{eq:objectivity} carries over to $\Mrecl$, since the blending, the interpolation, and the back-projection act componentwise, and the derivative is given by~\eqref{eq:localisedtangent} and~\eqref{eq:patchtangent}.
The exactness~\eqref{eq:exactness} is lost, and the difference between $\Mrecl$ and $\Mrec$ is the localization error.
Its exponential decay with $\ell$ is known for the tangent problems with a positive definite tangent, while for the nonlinear correction it was recently shown for convex potentials with uniformly positive and bounded Hessians in~\cite{LarPer:2026:eln}, which does not cover hyperelasticity, where it is so far only observed numerically, see \cite{LarPer:2026:tmm} and Section~\ref{sec:examples}.
Homogeneous states are however reproduced exactly for every $\ell$, i.e.,~the method passes the patch test of finite element technology: for a homogeneous material, an affine coarse state, and vanishing body forces, the stress in~\eqref{eq:patchproblem} is constant, hence all patch corrections vanish and $\Mrecl(\bu_H) = \bu_H$.

\subsection{Coarse Problem and Gauss--Newton Method}
\label{sec:coarse}

The coarse problem restricts the fine-scale problem~\eqref{eq:finescale} to the reconstructed states $\Mrecl(\bu_H)$ and uses the corresponding tangent directions~\eqref{eq:localisedtangent} as (multiscale) test functions. This is equivalent to requiring that $\bu_H$ is a stationary point of the reduced energy $E(\Mrecl(\bu_H))$. The first variation of the reduced energy defines the coarse residual 
\eb
\label{eq:coarseresidual}
r_H(\bu_H;\delta\bu_H) \defeq \frac{\mathrm{d}}{\mathrm{d}\varepsilon}E\big(\Mrecl(\bu_H+\varepsilon\,\delta\bu_H)\big)\Big|_{\varepsilon=0} = R\big(\Mrecl(\bu_H);\, D\Mrecl(\bu_H)[\delta\bu_H]\big) \, ,
\ee
i.e.,~the fine-scale residual evaluated at the reconstructed state in the corresponding tangent direction.
Hence, the coarse solution $\buHs$ (as a stationary point of $E(\Mrecl(\bu_H))$) satisfies the Dirichlet data and
\eb
\label{eq:coarseproblem}
r_H(\buHs;\delta\bu_H) = 0 \qquad \forall\,\delta\bu_H\in V_{H,0} \,.
\ee
The approximation of the fine-scale solution is $\Mrecl(\buHs)$. 
The coarse residual vector $\bbr_H$ is obtained by evaluating $r_H(\bu_H;\varphi_{p}\,\be_k)$ for each basis function $\varphi_{p}\,\be_k$ of $V_{H,0}$.

For the ideal reconstruction $\Mrec$, the coarse and fine-scale problems are equivalent: $\buHs$ solves~\eqref{eq:coarseproblem} if and only if $\Mrec(\buHs)$ solves~\eqref{eq:finescale}.
To show this, let $\buhs$ be the fine-scale solution and $\buHs$ its coarse part.
By~\eqref{eq:exactness}, we have $\buhs = \Mrec(\buHs)$.
Since the residual of $\buhs$ vanishes for all test functions in $V_{h,0}$, it also vanishes for the tangent directions $D\Mrec(\buHs)[\delta\bu_H]$.
Thus, $\buHs$ solves the coarse problem~\eqref{eq:coarseproblem}.
Conversely, suppose that $\buHs$ solves~\eqref{eq:coarseproblem}.
Then the residual at $\Mrec(\buHs)$ vanishes for all tangent directions and, by~\eqref{eq:idealcorrector}, also for all functions in $\Vf$.
Since every function in $V_{h,0}$ can be written as the sum of a tangent direction and a function in $\Vf$ by~\eqref{eq:statedecomposition}, and the residual is linear in the test function, it vanishes for all test functions in $V_{h,0}$.
Therefore, $\Mrec(\buHs)$ solves the fine-scale problem~\eqref{eq:finescale}.

We solve~\eqref{eq:coarseproblem} by a Gauss--Newton method with the matrices in
\eb
\label{eq:gaussnewton}
J_H(\bu_H)[\delta\bu_H,\Delta\bu_H] = K\big(\Mrecl(\bu_H);\, D\Mrecl(\bu_H)[\delta\bu_H],\, D\Mrecl(\bu_H)[\Delta\bu_H]\big) \, ,
\ee
which neglects the term $R(\Mrecl;D^2\Mrecl[\delta\bu_H,\Delta\bu_H])$ which appears in the exact second derivative of the reduced energy.
For the ideal reconstruction this term is exactly zero.

The second derivative of $\Mrec$ lies in $\Vf$, since $\Mrec(\bu_H)=\bu_H+\bu_f(\bu_H)$, where the coarse part $\bu_H$ has zero second derivative and $\bu_f(\bu_H)$ takes values in $\Vf$. By~\eqref{eq:idealcorrector}, the residual vanishes for all test functions in $\Vf$, and therefore also when tested against the second derivative of $\Mrec$. Hence, the omitted term is zero, and the Gauss--Newton method coincides with the exact Newton method for the ideal reconstruction.

Furthermore, the matrix~\eqref{eq:gaussnewton} of the ideal reconstruction has a closed form.
Let $K_{HH}$, $K_{H\mathrm{f}}$, $K_{\mathrm{f}H}$, and $K_{\mathrm{ff}}$ denote the blocks of the fine-scale tangent $K(\Mrec(\bu_H);\cdot,\cdot)$ with respect to the decomposition~\eqref{eq:decomposition}, where, in the order of the arguments of $K$, the first index refers to the test function and the second one to the trial function, each either in $V_{H,0}$ or in $\Vf$.
With these blocks, it reads
\eb
\label{eq:schur}
J_H = K_{HH} - K_{H\mathrm{f}}\,K_{\mathrm{ff}}^{-1}\,K_{\mathrm{f}H} \, ,
\ee
see Appendix~\ref{app:schur} for the derivation.
This is the Schur complement of the fine-scale tangent with respect to the fine-scale space.
This is the counterpart of the consistent macroscopic tangent of the FE$^2$ method, which is obtained by condensation of the fluctuations at the converged microscopic state, see e.g.~\cite{MieSchSch:1999:cha}, with $D\buf$ in the role of the sensitivity of the fluctuation.
The structure of the two methods is compared in Figure~\ref{fig:fe2lod}.

\begin{figure}[tbp]
\centering
\sketchfig{0.8\textwidth}{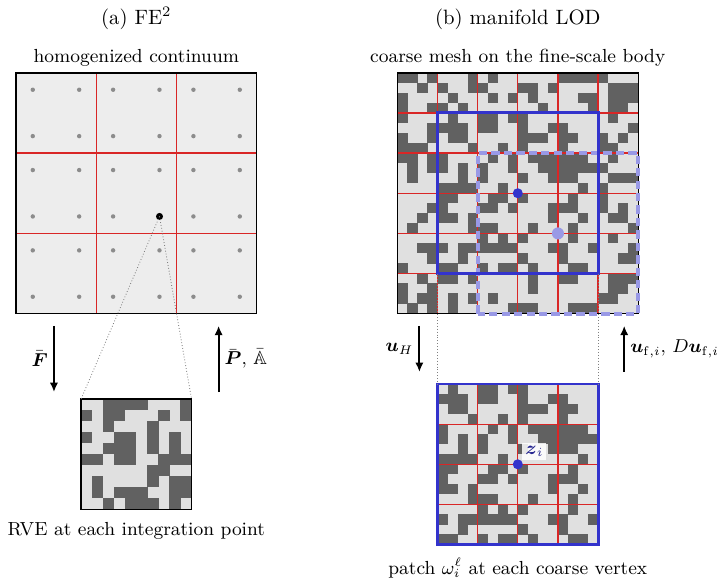}
\caption{Structure of the FE$^2$ method and of the manifold LOD.
(a) In the FE$^2$ method, the macroscopic problem is posed on a homogenized continuum.
A representative volume element (RVE) is attached to each macroscopic integration point, receives the macroscopic deformation gradient $\bar{\bF}$, and returns the homogenized stress $\bar{\bP}$ and the consistent macroscopic tangent $\bar{\IA}$.
(b) In the manifold LOD, the coarse mesh is laid over the fine-scale body itself.
The fine-scale problems are posed on overlapping patches (marked by light blue dashed lines) of this body, one for each coarse vertex, receive the coarse displacement $\bu_H$ on the patch, and return the patch correction $\bufi$ and the patch tangent $D\bufi$, i.e.,~the fluctuation and its sensitivity.
The coarse residual and the coarse matrix are then assembled from the fine-scale residual and tangent at the reconstructed state, see~\eqref{eq:coarseresidual} and~\eqref{eq:gaussnewton}, and no homogenized constitutive response appears.}
\label{fig:fe2lod}
\end{figure}

One Gauss--Newton iteration of this full manifold method requires the solution of all nonlinear patch problems and of all patch tangent problems.
In an incremental computation with $n$ load steps and $k$ iterations per step, each patch is thus solved $n\,k$ times.
This motivates the reduction proposed in the following section.

%% file: sec_03.tex
\section{Tangent-Plane Reconstruction and Adaptive Anchors}
\label{sec:adaptive}

We reduce the number of nonlinear patch problems in two steps.
First, the manifold of the localized reconstruction is replaced by its tangent plane at a previously computed state, see Figure~\ref{fig:bar}(b) for the bar of Section~\ref{sec:ideal}.
Close to this state, the reduced energy along the tangent plane agrees with the one along the manifold, whereas the two deviate with increasing distance, see Figure~\ref{fig:bar}(c).
The tangent plane is therefore renewed once per load step.
In addition, we show that this tangent plane of the manifold is not objective and how this is repaired by a rotation of the stored patch data.
Based on this, we introduce an error indicator which renews the tangent plane only in those patches where and when it is necessary.

\subsection{Tangent-Plane Reconstruction}
\label{sec:tangentplane}

Let $\bu_H^{a}$ be a coarse state for which all patch problems~\eqref{eq:patchproblem} have been solved, which we refer to as the anchor.
The tangent-plane reconstruction is the first-order Taylor expansion of the localized reconstruction at the anchor,
\eb
\label{eq:taylor}
\Mrecl(\bu_H) \approx \calT(\bu_H) \defeq \Mrecl(\bu_H^{a}) + D\Mrecl(\bu_H^{a})[\bu_H - \bu_H^{a}] \, .
\ee
Its image is the tangent plane of the manifold at the anchor, i.e.,~the affine space through the point $\Mrecl(\bu_H^{a})$ of the manifold which is spanned by the tangent directions~\eqref{eq:localisedtangent}.
Throughout, the term tangent plane refers to this affine space, and neither to the fine-scale tangent $K$ nor to the patch tangents.
In order to express~\eqref{eq:taylor} by patch quantities, we abbreviate $\Delta = \bu_H - \bu_H^{a}$, the correction at the anchor by $\bufi^{a} = \bufi(\bu_H^{a})$, and the patch tangent at the anchor by $\bT_i = D\bufi(\bu_H^{a})$.
The first term of~\eqref{eq:taylor} is the localized reconstruction~\eqref{eq:localisedmap} at the anchor, and the second term is its derivative~\eqref{eq:localisedtangent} in the direction $\Delta$,
\ebn
\begin{aligned}
\Mrecl(\bu_H^{a}) &= \bu_H^{a} + (\mathrm{id} - \calP)\, I_h\Big( \sum_{\bz_i\in\NH} \varphi_i\,\bufi^{a} \Big) \, , \\
D\Mrecl(\bu_H^{a})[\Delta] &= \Delta + (\mathrm{id} - \calP)\, I_h\Big( \sum_{\bz_i\in\NH} \varphi_i\,\bT_i\,\Delta \Big) \, .
\end{aligned}
\een
In their sum, the coarse parts add up to $\bu_H^{a} + \Delta = \bu_H$.
The fine-scale parts can be collected in a single blend, since the blending, the interpolation $I_h$, and the back-projection $\mathrm{id}-\calP$ are linear, which yields
\eb
\label{eq:tangentplane}
\calT(\bu_H) = \bu_H + (\mathrm{id} - \calP)\, I_h\Big( \sum_{\bz_i\in\NH} \varphi_i\,\big[ \bufi^{a} + \bT_i\,
\Delta(\bu_H)
\big] \Big) \, .
\ee
Hence, only the patch corrections are expanded, i.e.,~$\bufi(\bu_H)$ in~\eqref{eq:localisedmap} is replaced by $\bufi^{a} + \bT_i\,
\Delta
$.
The correction $\bufi^{a}$ and the patch tangent $\bT_i$ at the anchor, which follow from~\eqref{eq:patchnewton} and~\eqref{eq:patchtangent}, are thus the only data which are stored for each patch.
The map $\calT$ is affine in $\bu_H$, coincides with $\Mrecl$ at the anchor, and deviates from it by the curvature of the manifold,
\eb
\label{eq:curvaturedefect}
\Mrecl(\bu_H) - \calT(\bu_H) = \tfrac{1}{2}\, D^2\Mrecl(\bu_H^{a})[\Delta,\Delta] + \mathcal{O}(\norm{\Delta}^3) \, .
\ee
For the bar in Figure~\ref{fig:bar}, the tangent plane at an anchor is the straight line which touches the manifold, and the minimum of the energy along this line is close to the minimum along the manifold as long as the anchor is not too far away.
The coarse problem~\eqref{eq:coarseproblem} is now posed with $\calT$ in place of $\Mrecl$.
Since $\calT$ is affine, the matrix~\eqref{eq:gaussnewton} is the exact second derivative of the reduced energy $E(\calT(\bu_H))$, and the coarse iteration is an exact Newton method in a fixed affine space. 
During each load step, the anchor and its patch data remain fixed, while the coarse displacement $\bu_H$ is updated by the Newton iterations and the reconstruction $\calT(\bu_H)$ is evaluated accordingly. 
No patch problem is solved during the coarse iteration, and a trial state of its line search, see Section~\ref{sec:coarsesolver}, requires only one evaluation of the affine map~\eqref{eq:tangentplane}.
Each iteration requires only the assembly of the fine-scale residual and tangent at $\calT(\bu_H)$ and their contraction with the stored derivative $D\calT$.

In the incremental setting, the anchor is the converged coarse state of the previous load step.
After convergence of a load step, all patches are solved at the new coarse state, and the anchor is moved.
The initial iterate of the patch Newton method~\eqref{eq:patchnewton} is the correction which the tangent plane predicts at the new coarse state, $\bufi^{a} + \bT_i\,\Delta$, in the following referred to as the extrapolation of the patch correction.
It is already available from the coarse iteration, deviates from the solution of the patch problem only in second order in the increment $\Delta$ of the load step, cf.~\eqref{eq:curvaturedefect}, and keeps the iteration on the solution branch of the load path.
Each patch is thus solved once per load step instead of once per coarse iteration.

\subsection{Co-Rotated Anchors}
\label{sec:corotation}

\begin{figure}[tbp]
\centering
\curvefig{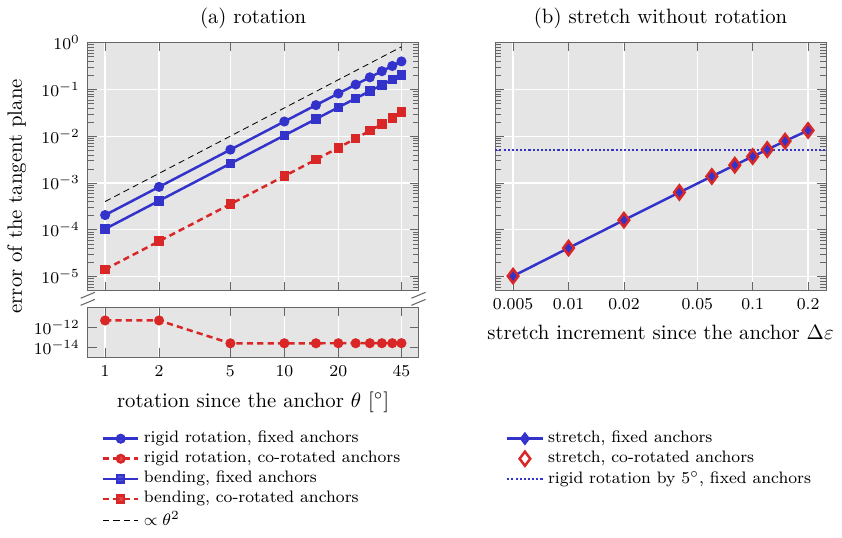}
\caption{Objectivity of the tangent-plane reconstruction for the unit square of Section~\ref{sec:square} with $\Nc=16$ and $\ell=2$, where all patches are anchored at half of the final load.
The error is the root mean square of the gradient of the difference between the tangent-plane reconstruction and the localized reconstruction $\Mrecl$ at a prescribed coarse state.
The colors distinguish fixed (blue) and co-rotated anchors (red), and the marks distinguish the rigid rotation (circles), bending (squares), and stretch (diamonds).
(a) The anchored coarse state is rotated rigidly or bent to a circular arc, where $\theta$ is the rotation and the largest rotation of a cross section, respectively.
With fixed anchors the error grows with $\theta^2$, while the co-rotated anchors are at the level of round-off,
see below the axis break, and reduce the error for bending by a factor of six to seven.
(b) The anchored coarse state is stretched without rotation, in which case both variants coincide.
The dotted line marks the error of a rigid rotation by five degrees with fixed anchors from (a), which is reached at a stretch increment of 12\,\%.}
\label{fig:objectivity}
\end{figure}

The localized reconstruction $\Mrecl$ is objective, see~\eqref{eq:objectivity}, however, its tangent plane is not.
Let the coarse state of a patch be rotated rigidly by $\bQ$ relative to its anchor, i.e.,~the coarse state is $\bu_H^{\bQ} = \bQ\,(\bX+\bu_H^{a}) - \bX$ as in Section~\ref{sec:ideal}.
By the objectivity~\eqref{eq:objectivity}, the patch correction rotates with the patch and
the exact correction of the rotated state is
\eb
\label{eq:rotationexact}
\bufi(\bu_H^{\bQ}) = \bQ\,\bufi(\bu_H^{a}) = \bQ\,\bufi^{a} \, .
\ee
The tangent plane instead evaluates the expansion in~\eqref{eq:tangentplane} at $\bu_H = \bu_H^{\bQ}$, which yields
\eb
\label{eq:rotationdefect}
\begin{aligned}
\bufi^{a} + \bT_i\,(\bu_H^{\bQ} - \bu_H^{a})
&= \bufi^{a} + \bT_i\,\big(\bQ\,(\bX+\bu_H^{a}) - \bX - \bu_H^{a}\big) \\
&= \bufi^{a} + \bT_i\,(\bQ-\bone)(\bX+\bu_H^{a}) \, .
\end{aligned}
\ee
Here, the rotation acts on the coarse increment in the argument of the patch tangent, and not on the correction $\bufi^{a}$ as in~\eqref{eq:rotationexact}.
The two do not coincide, since a rotation is not a linear function of the coarse state: the patch tangent $\bT_i$ is the derivative of the correction at the anchor and therefore reproduces only an infinitesimal rotation of the correction.
For a finite rotation, the remaining part of the coarse increment $\bu_H^{\bQ} - \bu_H^{a}$ is treated as a deformation of the patch, although the motion is rigid.
The result is a spurious fine-scale strain, which grows with the rotation angle $\theta$ that is accumulated since the anchor.
Figure~\ref{fig:objectivity}(a) confirms this behavior for a heterogeneous body whose coarse state is rotated rigidly relative to the anchor.
The comparison with Figure~\ref{fig:objectivity}(b) shows that a rotation of five degrees produces the same tangent-plane error as a stretch increment of twelve percent.
This is not acceptable for structural problems with bending, where large rotations occur at small strains, which is why expensive patch updates would be required just for this reason.

\begin{figure}[tbp]
\centering
\sketchfig{0.8\textwidth}{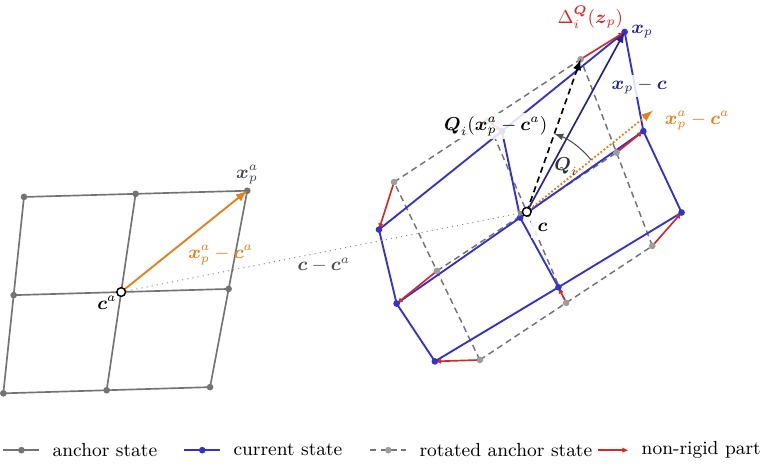}
\caption{Co-rotated anchor of one patch, shown for the coarse vertices of a patch of $2\times 2$ coarse elements.
The anchor state with the positions $\bx_{p}^{a}$ and the centroid $\bc^{a}$ (left) and the current state with the positions $\bx_{p}$ and the centroid $\bc$ (right, blue) differ by a translation, a rotation, and a deformation.
The rotated anchor state (dashed) has the positions $\bc + \bQ_i\,(\bx_{p}^{a}-\bc^{a})$, where $\bQ_i$ is the best fit of the centered anchor positions to the centered current positions.
For one vertex, the centered anchor position $\bx_{p}^{a}-\bc^{a}$ is shown in orange, on the left at the anchor centroid and on the right, dotted, attached to the current centroid, from where $\bQ_i$ rotates it into the dashed vector.
    The remaining differences to the current positions (red) are the non-rigid part $\Delta_i^{\bQ}$ of the patch motion~\eqref{eq:corotatedincrement}, to which the rotated patch tangent is applied.}
\label{fig:corotation}
\end{figure}

We remove the defect by rotating the anchor with the patch, i.e.,~the expansion is carried out at an anchor state which has undergone the rigid part of the patch motion.
Since a rotation acts on positions and not on displacements, cf.,~the rotated coarse state $\bu_H^{\bQ}$ above, the motion of the patch $\patch$ is described by the deformed positions of its coarse vertices $\bz_p$ for the current coarse displacement $\bu_H$ and for the one of the anchor state,
\eb
\label{eq:positions}
\bx_{p} = \bz_p + \bu_H(\bz_p)
\qquad\text{and}\qquad
\bx_{p}^{a} = \bz_p + \bu_H^{a}(\bz_p) \, .
\ee
Their mean values over the coarse vertices of the patch are the centroids $\bc$ and $\bc^{a}$, which take up the rigid translation of the patch, see Figure~\ref{fig:corotation}.
The difference $\bx_{p} - \bx_{p}^{a}$ is the coarse increment $\bu_H - \bu_H^{a}$ at the vertex $\bz_p$, i.e.,~the argument of the patch tangent in~\eqref{eq:tangentplane} for the current coarse displacement.

If the patch moves rigidly from the anchor state to the current state, there is a rotation $\bQ$ with $\bx_{p} - \bc = \bQ\,(\bx_{p}^{a}-\bc^{a})$ for all coarse vertices of the patch.
In general, no rotation satisfies this relation, and we define $\bQ_i$ as the rotation which satisfies it best in the least-squares sense, see~\eqref{eq:bestfit}, which is computed by the algorithm of \citet{Kab:1976:sbr}.
The remainder
\eb
\label{eq:corotatedincrement}
\Delta_i^{\bQ}(\bz_p) = (\bx_{p} - \bc) - \bQ_i\,(\bx_{p}^{a}-\bc^{a})
\ee
is the non-rigid part of the patch motion, i.e.~,the red arrows in Figure~\ref{fig:corotation}.
It is the coarse increment from the rotated anchor state, in which the coarse vertices have the positions $\bc + \bQ_i\,(\bx_{p}^{a}-\bc^{a})$, to the current coarse state, and it vanishes for a rigid motion.

The patch problem at the rotated anchor state does not need
to be solved.
By the objectivity~\eqref{eq:rotationexact}, its correction is $\bQ_i\bufi^{a}$, and the derivative of~\eqref{eq:rotationexact} with respect to the coarse state shows that its patch tangent is $\bQ_i\bT_i\bQ_i^{T}$.
The expansion in~\eqref{eq:tangentplane} at the rotated anchor state with the increment~\eqref{eq:corotatedincrement} is the co-rotated patch correction
\eb
\label{eq:corotated}
\bufi^{\bQ}(\bu_H) = \bQ_i\bufi^{a} + \bQ_i\bT_i\bQ_i^{T}\,\Delta_i^{\bQ}
= \bQ_i\,\Big[ \bufi^{a} + \bT_i\,\big( \bQ_i^{T}(\bx-\bc) - (\bx^{a}-\bc^{a}) \big) \Big] \, ,
\ee
where $\bx-\bc$ and $\bx^{a}-\bc^{a}$ collect the centered positions of all coarse vertices of the patch and the rotations act on each nodal vector.
In the second form, the current positions are rotated back to the anchor, the stored anchor data are applied, and the result is rotated forward.
The co-rotated patch correction is exact for a rigid motion of the patch, for which $\Delta_i^{\bQ}$ vanishes.
For $\bQ_i=\bone$, the increment~\eqref{eq:corotatedincrement} with the positions~\eqref{eq:positions} reads $\Delta_i^{\bQ}(\bz_p) = (\bx_{p} - \bx_{p}^{a}) - (\bc - \bc^{a}) = (\bu_H - \bu_H^{a})(\bz_p) - (\bc - \bc^{a})$, and~\eqref{eq:corotated} becomes
\eb
\label{eq:corotatedidentity}
\bufi^{\bQ}(\bu_H)\big|_{\bQ_i=\bone} = \bufi^{a} + \bT_i\,(\bu_H - \bu_H^{a}) - \bT_i\,(\bc - \bc^{a}) \, ,
\ee
where $\bc - \bc^{a}$ denotes the translation of the centroid at all coarse vertices of the patch.
The first two terms are the expansion in~\eqref{eq:tangentplane}, such that only the translation is left.
Since the energy depends on the displacement only through its gradient, a translation of the coarse state does not change the patch problem~\eqref{eq:patchproblem}, i.e.,~$\bufi(\bu_H + \ba) = \bufi(\bu_H)$ for every constant vector $\ba$ and every coarse displacement $\bu_H$.
Hence, the derivative of the patch correction annihilates translations at every coarse state, in particular at the anchor, i.e.,~$\bT_i\,(\bc-\bc^{a}) = \mathbf{0}$, and the co-rotated patch correction reduces to the expansion in~\eqref{eq:tangentplane}.
In the implementation, the stored anchor is rotated in place according to the first form, i.e.,~$\bufi^{a}\leftarrow\bQ_i\bufi^{a}$ and $\bT_i\leftarrow\bQ_i\bT_i\bQ_i^{T}$ together with the anchor positions, such that the blending in~\eqref{eq:tangentplane} remains unchanged and no additional memory is required.
The co-rotated tangent-plane reconstruction is~\eqref{eq:tangentplane} with the co-rotated patch corrections,
\eb
\label{eq:corotatedmap}
\calT^{\bQ}(\bu_H) \defeq \bu_H + (\mathrm{id} - \calP)\, I_h\Big( \sum_{\bz_i\in\NH} \varphi_i\,\bufi^{\bQ}(\bu_H) \Big) \, ,
\ee
and the coarse problem~\eqref{eq:coarseproblem} is posed with $\calT^{\bQ}$ in place of $\calT$.

Since the rotations $\bQ_i$ depend on the coarse state, the map $\calT^{\bQ}$ is not affine in $\bu_H$.
Its derivative therefore contains the derivative of the rotations, and the coarse residual~\eqref{eq:coarseresidual} is the variation of the reduced energy $E(\calT^{\bQ}(\bu_H))$ only if these terms are taken into account.
A variation $\delta\bu_H$ of the coarse state changes the best-fit rotation by $\delta\bQ_i = \delta\BOmega_i\,\bQ_i$ with a skew-symmetric matrix $\delta\BOmega_i$.
This matrix is a linear function of the displacement variations at the coarse vertices of the patch and follows from the linear system~\eqref{eq:rotationvariation} with $d\,(d-1)/2$ unknowns, which is derived in Appendix~\ref{app:corotation}.
With this variation, the derivative of the co-rotated patch correction~\eqref{eq:corotated} reads
\eb
\label{eq:corotatedtangent}
D\bufi^{\bQ}(\bu_H)[\delta\bu_H] = \bQ_i\bT_i\bQ_i^{T}\,\delta\bu_H + \delta\BOmega_i\,\bufi^{\bQ}(\bu_H) - \bQ_i\bT_i\bQ_i^{T}\,\delta\BOmega_i\,(\bx-\bc) \, ,
\ee
where $\delta\BOmega_i$ follows from~\eqref{eq:rotationvariation} and acts on each nodal vector, as $\bQ_i$ in~\eqref{eq:corotated}.
The first term of~\eqref{eq:corotatedtangent} is the rotated patch tangent, i.e.,~the derivative for a fixed rotation.
The second term stems from the leading rotation in~\eqref{eq:corotated}, and the third one from the rotation in the argument of $\bT_i$.
For a rigid motion of a patch without loads, these two terms cancel by the objectivity of the patch correction, and otherwise they grow with the non-rigid part of the patch motion since the anchor.
As in~\eqref{eq:localisedtangent}, the derivative of the reconstruction is obtained by blending,
\eb
\label{eq:corotatedderivative}
D\calT^{\bQ}(\bu_H)[\delta\bu_H] = \delta\bu_H + (\mathrm{id} - \calP)\, I_h\Big( \sum_{\bz_i\in\NH} \varphi_i\,D\bufi^{\bQ}(\bu_H)[\delta\bu_H] \Big) \, .
\ee
By~\eqref{eq:rotationvariation}, the two rotation terms modify the rotated patch tangent by a matrix of rank $d\,(d-1)/2$ at most, such that the sparsity pattern of the derivative is unchanged.
With~\eqref{eq:corotatedderivative} as test functions, the coarse residual $r_H(\bu_H;\delta\bu_H) = R(\calT^{\bQ}(\bu_H);D\calT^{\bQ}(\bu_H)[\delta\bu_H])$ is the variation of the reduced energy $E(\calT^{\bQ}(\bu_H))$, as in~\eqref{eq:coarseresidual}.

The same holds for the coarse matrix, which we define as the second derivative of this reduced energy,
\eb
\label{eq:corotatedhessian}
J_H^{\bQ}(\bu_H)[\delta\bu_H,\bv_H] = K\big(\calT^{\bQ};\, D\calT^{\bQ}[\delta\bu_H],\, D\calT^{\bQ}[\bv_H]\big) + R\big(\calT^{\bQ};\, D^2\calT^{\bQ}[\delta\bu_H,\bv_H]\big) \, ,
\ee
where the argument $\bu_H$ of $\calT^{\bQ}$ and its derivatives is omitted.
The first term is the Gauss--Newton matrix~\eqref{eq:gaussnewton} with the derivative~\eqref{eq:corotatedderivative}.
The second term is the one which is neglected in~\eqref{eq:gaussnewton} for the full manifold method, where it requires the second derivative of the nonlinear patch corrections.
Here, it is available in closed form, since $\calT^{\bQ}$ is affine up to the rotations.
It is the blend of the second derivatives of the co-rotated patch corrections~\eqref{eq:corotated}, which are given in~\eqref{eq:corotatedsecond} in Appendix~\ref{app:corotation}.
Each patch thus contributes a symmetric matrix which couples only its own coarse degrees of freedom, and which is computed from the stored anchor and the fine-scale residual on the vertex star.
These degrees of freedom are already coupled in the first term, hence the sparsity pattern of the coarse matrix is unchanged as well.
With~\eqref{eq:corotatedhessian}, the coarse iteration with co-rotated anchors is again an exact Newton method for the reduced energy, as the one of Section~\ref{sec:tangentplane}, and no patch problem is solved during the iteration.
The matrix $J_H^{\bQ}$ is symmetric.

Two consequences have to be kept in mind.
First, the co-rotated reconstruction and its derivatives depend on the current rotations, therefore the anchors are rotated and~\eqref{eq:rotationvariation} is solved for each patch in each coarse iteration.
Second, the co-rotated anchor data are obtained from the objectivity~\eqref{eq:rotationexact}, which relates the patch problem at the anchor to the one at the rotated state only if the loads are rotated together with the patch, see Section~\ref{sec:ideal}.
The co-rotated tangent plane therefore assumes that the loads of a patch follow its rotation.
In other words, the rotated anchor data are the solution of the patch problem with rotated loads, since the body force and the traction are part of the problem from which the anchor data were obtained.
This is not the case for the body force $\bbf$ in $\B$ and the traction $\bt$ on $\partial\B_N$, which keep their direction, and rotating them in the patch problems would change the loading case of the boundary value problem.
Patches without loads, i.e.,~in the absence of a body force all patches which do not touch $\partial\B_N$, are not affected.
The defect concerns the accuracy of the reconstruction only, i.e.,~the coarse residual and the coarse matrix remain the exact derivatives of the reduced energy, and it is removed when the patch is renewed, since the patch problem~\eqref{eq:patchproblem} is always solved with the actual loads.
In the numerical examples the defect is far smaller than the tangent-plane error of a fixed anchor, see Section~\ref{sec:cook}, where all patches are co-rotated.

Figure~\ref{fig:objectivity} compares the co-rotated anchors with fixed anchors for the unit square of Section~\ref{sec:square}.
All patches are anchored at half of the final load, and the anchored coarse state is then deformed in a prescribed way, without solving the coarse problem.
The error is the difference between the tangent-plane reconstruction and the localized reconstruction $\Mrecl$ at the deformed coarse state, i.e.,~the defect of the tangent plane alone.
For a rigid rotation, see Figure~\ref{fig:objectivity}(a), the error of fixed anchors grows with $\theta^2$ from $2\cdot 10^{-4}$ at one degree to $0.4$ at 45 degrees, whereas the error of the co-rotated anchors is below $10^{-11}$ for all angles, which confirms that~\eqref{eq:corotated} is exact for a rigid motion.
For the bending to a circular arc, the cross sections rotate by different angles, and every patch undergoes a rotation together with a deformation.
The co-rotation removes the rotation of each patch, but the non-rigid part $\Delta_i^{\bQ}$ remains, and its curvature defect~\eqref{eq:curvaturedefect} still grows with $\theta^2$.
Hence, the co-rotated anchors reduce the error by a factor of six to seven, i.e.,~from $0.20$ to $0.033$ at 45 degrees, but do not remove it.
For a stretch without rotation, see Figure~\ref{fig:objectivity}(b), the best-fit rotations are the identity, and both variants coincide by~\eqref{eq:corotatedidentity}.
This error is the curvature defect of the deformation alone and grows with the square of the stretch increment.
The dotted line marks the error of a rigid rotation by five degrees with fixed anchors from (a), which is as large as the error of a pure stretch by 12\,\%, whereas the same rotation causes no error with co-rotated anchors see Figure~\ref{fig:objectivity}(b)).
This already shows the great potential of co-rotating the anchors to avoid unnecessary patch updates.

\subsection{Error Indicator and Patchwise Re-Anchoring}
\label{sec:indicator}

The tangent-plane variant renews every patch after every load step.
This work is wasted in patches where the coarse state barely changed or where the response is nearly linear.
The adaptive variant proposed here keeps an individual anchor state $\bu_H^{a,i}$ for each patch and renews it only if an indicator of the curvature defect~\eqref{eq:curvaturedefect} exceeds a tolerance.
With individual anchors, the reconstruction~\eqref{eq:tangentplane} with $\bu_H^{a,i}$ in place of $\bu_H^{a}$ remains affine in $\bu_H$, and its co-rotated counterpart~\eqref{eq:corotatedmap} remains affine up to the patch rotations, hence the coarse problem and its solver are unchanged.

\begin{figure}[tbp]
\centering
\curvefig{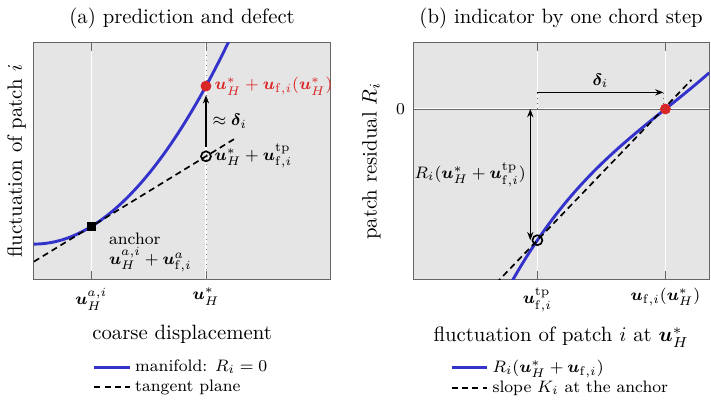}
\caption{Schematic of the defect computation~\eqref{eq:delta} for one patch, where the coarse displacement and the fluctuation are represented by one coordinate each.
(a) The manifold of the patch consists of the states in fine-scale equilibrium, i.e.,~$R_i=0$.
After a load step converged at $\buHs$, the tangent plane at the anchor predicts $\buHs + \bufi^{\mathrm{tp}}$, which deviates from the manifold by the curvature defect.
(b) Along the fluctuation at fixed $\buHs$, the patch residual vanishes at the patch correction $\bufi(\buHs)$.
The indicator evaluates the residual at the prediction, which is the right-hand side of~\eqref{eq:delta}, and divides it by the stiffness $K_i$ at the anchor, which is the slope of the dashed line.
The resulting correction $\Bdelta_i$ is one chord Newton step and estimates the defect in (a).}
\label{fig:indicator}
\end{figure}

To construct an indicator, the exact defect $\bufi(\buHs) - \bufi^{\mathrm{tp}}$ is not suitable because it would actually require to solve the original full manifold problem.
Therefore, the defect is here approximated by the correction $\Bdelta_i$, which will be constructed now.
To this end, remember that -- after a load step converged at the coarse state $\buHs$ -- each patch evaluates its own extrapolation $\bufi^{\mathrm{tp}} \defeq \bufi^{\bQ}(\buHs)$ of the fluctuation according to~\eqref{eq:corotated}, i.e.,~its contribution to the tangent plane~\eqref{eq:corotatedmap} without the coarse part and before the blending, and the residual of its patch problem~\eqref{eq:patchproblem} at the predicted state $\buHs + \bufi^{\mathrm{tp}}$.
The patch correction $\bufi(\buHs)$ at the converged coarse state solves the patch problem, and a first-order expansion of its residual about the prediction yields
\ebn
\begin{aligned}
0 = R_i\big(\buHs + \bufi(\buHs);\,\delta\bufi\big) &= R_i\big(\buHs + \bufi^{\mathrm{tp}};\,\delta\bufi\big) + K_i\big(\buHs + \bufi^{\mathrm{tp}};\,\delta\bufi,\,\bufi(\buHs) - \bufi^{\mathrm{tp}}\big) \\
&\quad + \mathcal{O}\big(\norm{\bufi(\buHs) - \bufi^{\mathrm{tp}}}^2\big)
\end{aligned}
\een
for all $\delta\bufi\in\Vfi$.
To arrive at a suitable approximation~$\Bdelta_i$, we omit the higher-order terms and replace the linearization at the prediction by the one at the anchor state, whose factorization is available from the last renewal, and therefore solve
\eb
\label{eq:delta}
K_i\big(\bu_H^{a,i}+\bufi^{a};\,\delta\bufi,\,\Bdelta_i\big) = -R_i\big(\buHs + \bufi^{\mathrm{tp}};\,\delta\bufi\big) \qquad\forall\,\delta\bufi\in\Vfi \,
\ee
with respect to~$\Bdelta_i$.
Hence, the residual is evaluated at the state which the adaptive method uses after the load step, since it measures the distance of this state from fine-scale equilibrium and vanishes at the anchor, whereas the linearization only converts this residual into a displacement, see Figure~\ref{fig:indicator}.
With the increment $\Delta$ since the anchor, the exact defect is of the order $\norm{\Delta}^2$ by~\eqref{eq:curvaturedefect} and the two linearizations differ by the order $\norm{\Delta}$, such that their replacement changes $\Bdelta_i$ only by the order $\norm{\Delta}^3$.
The correction $\Bdelta_i$ is thus one step of a chord Newton method from the prediction toward the patch correction at $\buHs$, which requires a single back-substitution.

The indicator is the root mean square of its gradient on the vertex star,
\eb
\label{eq:indicator}
\eta_i = \frac{\norm{\Grad\Bdelta_i}_{L^2(\vstar)}}{\abs{\vstar}^{1/2}} \, .
\ee
Three design decisions are behind this definition.
The indicator is evaluated per patch and before the blending.
At the blended state, the residual would not vanish in a patch even directly after a renewal and thus, the indicator would contain the localization error and possess an artificial bound from below which is not zero.
This bound would depend on $\ell$, while, in contrast, the proposed indicator~$\eta_i$ is zero at the anchor and grows with the square of the increment.
The norm is taken on the star, since only this part of the patch correction enters the blend~\eqref{eq:localisedmap}.
Finally, the normalization by the volume instead of the norm of the current state is necessary for objectivity.

In the proposed algorithm, a patch is therefore renewed if
\eb
\label{eq:criterion}
\eta_i > \tol
\ee
and if self-intersected elements appear in the extrapolation of a patch.
The renewal starts from $\bufi^{\mathrm{tp}}$, which is second-order accurate.
If the Newton iteration of a renewal fails, which was observed in test calculations for old anchors at high contrast, the patch is solved by a continuation in the coarse state from its anchor.
For $\tol = 0$ the adaptive variant coincides with the tangent-plane variant, and for $\tol\rightarrow\infty$ the tangent plane of the unloaded state is used for the whole computation.
The indicator requires one residual assembly and one back-substitution per patch.
The factorization of the anchor tangent is either stored or recomputed, see Section~\ref{sec:implementation}.
The complete procedure for one load step is summarized in Algorithm~\ref{alg:adaptive}.

\begin{algorithm}[tbp]
\caption{Adaptive manifold LOD, load step $t_n \rightarrow t_{n+1}$}
\label{alg:adaptive}
\begin{algorithmic}[1]
\Require coarse state $\bu_H^{n}$, patch anchors $(\bu_H^{a,i},\bufi^{a},\bT_i)$ for all $\bz_i\in\NH$, tolerance $\tol$
\State predictor: linearize at $\bu_H^{n}$ with the Dirichlet increment on the right-hand side, see Section~\ref{sec:coarsesolver}
\Repeat \Comment{coarse Newton iteration, no patch solves}
  \State rotate the anchors of all patches to the current coarse state, see~\eqref{eq:corotated}
  \State evaluate $\calT^{\bQ}(\bu_H)$ and $D\calT^{\bQ}(\bu_H)$ by blending and back-projection,
  see~\eqref{eq:corotatedmap} and~\eqref{eq:corotatedderivative}
  \State assemble the fine-scale residual and tangent at $\calT^{\bQ}(\bu_H)$, and $\bbr_H$ and $J_H^{\bQ}$ from~\eqref{eq:corotatedhessian}
  \State solve $J_H^{\bQ}\,\Delta\bu_H = -\bbr_H$ and update $\bu_H$ with line search
\Until{$\norm{\bbr_H}$ is below the Newton tolerance}
\ForAll{patches $\patch$ in parallel}
  \State compute $\Bdelta_i$ from~\eqref{eq:delta} and $\eta_i$ from~\eqref{eq:indicator}
  \If{$\eta_i > \tol$}
    \State solve the patch problem~\eqref{eq:patchproblem} at $\bu_H$ by~\eqref{eq:patchnewton}, starting from $\bufi^{\mathrm{tp}}$
    \State compute the patch tangent $\bT_i$ by~\eqref{eq:patchtangent} and set the anchor of the patch to $\bu_H$
  \EndIf
\EndFor
\State \Return $\bu_H^{n+1} = \bu_H$ and the fine-scale approximation $\calT^{\bQ}(\bu_H)$
\end{algorithmic}
\end{algorithm}

%% file: sec_04.tex
\section{Sparse Coarse Problem by Cl\'ement-Type Quasi-Interpolation}
\label{sec:clement}

Let us now address the back-projection
operator $\calP$ in~\eqref{eq:localisedmap} and~\eqref{eq:tangentplane}. Although the individual patch corrections belong to the fine-scale space, their partition-of-unity blend generally does not. The back-projection
operator removes the resulting coarse-scale contribution, but the $L^2$-projection used in \citet{LarPer:2026:tmm} introduces global coupling into the coarse problem.

In matrix notation, let $\bC$ denote the constraint matrix with one row for each coarse vertex $\bz_p\in\NH^0$ and each direction $k=1,\dots,d$, i.e.,~for each scalar constraint in~\eqref{eq:Vf}, and one column for each fine-scale basis function $\bN_j = \psi_{q}\,\be_l$, where $\psi_{q}$ is the hat function of the fine node $\bX_{q}$ and $j$ enumerates the pairs $(q,l)$, with the entries
\eb
\label{eq:constraintmatrix}
C_{(p,k)\,j} = \int_{\B}\varphi_{p}\,\be_k\cdot\bN_j \diff V \, .
\ee
The integral is evaluated element by element on the fine mesh $\cTh$ with a Gauss rule of two points per direction (for the given multilinear basis), where the coarse hat function $\varphi_{p}$ is evaluated at the fine-scale quadrature points.
Furthermore, let $\BPi$ denote the representation of the coarse basis functions $\varphi_{p}\,\be_k$ of $V_{H,0}$ in the fine-scale basis, i.e.,~$\varphi_{p}\,\be_k = \sum_j \Pi_{j\,(p,k)}\,\bN_j$.
Since $\cTh$ is a refinement of $\cTH$, the coarse basis functions are contained in $\Vh$, and their coefficients are their nodal values,
\eb
\label{eq:prolongation}
\Pi_{j\,(p,k)} = \begin{cases} \varphi_{p}(\bX_{q}) & \text{for } l = k \, , \\ 0 & \text{for } l \neq k \, , \end{cases} \qquad j = (q,l) \, ,
\ee
i.e.,~the column of $\varphi_{p}\,\be_k$ contains the values of the coarse hat function at the fine nodes in the rows of the direction $k$, and these values lie between zero and one.
The fine-scale space~\eqref{eq:Vf} is the kernel of $\bC$.
In terms of the coefficient vectors, the weighted averages~\eqref{eq:averages} read $\bM_H\,\bu_H = \bC\,\bu_h$ with the coarse mass matrix $\bM_H = \bC\,\BPi$, which thus requires no integration on the coarse mesh, see Appendix~\ref{app:massmatrix}.
The $L^2$ projection, which is used in \cite{LarPer:2026:tmm}, reads
\eb
\label{eq:l2projection}
\PiL = \BPi\,\bM_H^{-1}\,\bC \, .
\ee
The inverse of the coarse mass matrix is dense.
The derivative of the reconstruction with respect to one coarse degree of freedom is therefore supported in the whole domain, and the Gauss--Newton matrix~\eqref{eq:gaussnewton} is dense.
Its entries decay exponentially with the distance of the coarse vertices, however, the memory and the factorization time grow with the square and the cube of the number of coarse degrees of freedom.
This removes one of the central advantages of the LOD, namely a sparse coarse problem.

A natural question is whether a local operator can replace~\eqref{eq:l2projection} without changing the method.
Every linear operator with the kernel $\Vf$ and the range $V_{H,0}$ is of the form $\BPi\,\bG^{-1}\bC$ with an invertible matrix $\bG$, and it is a projection only for $\bG = \bM_H$.
A local projection with this kernel and this range therefore does not exist.
We give up the projection property and choose the lumped mass matrix, i.e.,~the diagonal matrix $\bD$ of the row sums of the coarse mass matrix of all vertices in $\NH$, which by the partition of unity $\sum_{\bz_{p'}\in\NH}\varphi_{p'} = 1$ are $\int_{\B}\varphi_{p}\diff V$,
\eb
\label{eq:clement}
\calI = \BPi\,\bD^{-1}\,\bC \, , \qquad D_{(p,k)\,(p',k')} = \delta_{pp'}\,\delta_{kk'}\int_{\B} \varphi_{p} \diff V \, .
\ee
Applied to a field, this is the weighted nodal average
\eb
(\calI\bu)(\bz_p) = \frac{\int_{\B}\varphi_{p}\,\bu \diff V}{\int_{\B}\varphi_{p} \diff V} \, ,
\ee
i.e.,~a quasi-interpolation of Cl\'ement-type
as proposed in \cite{CarVer:1999:erd}, 
restricted to the coarse vertices in $\NH^0$.
In other words, $\calI$ is the $L^2$ projection with a lumped mass matrix.

The decisive property of~\eqref{eq:clement} is that its kernel is exactly $\Vf$.
The fine-scale space, the patch spaces, the patch problems~\eqref{eq:patchproblem}, the patch tangents, and the indicator~\eqref{eq:indicator} are therefore unchanged.
The price is that $\calI$ is not a projection.
The blend $\bb$ of Section~\ref{sec:localization} is projected back to $(\mathrm{id}-\calI)\bb$, which is not an element of $\Vf$ in general, and the two reconstructions differ by
\eb
\label{eq:clementdifference}
(\PiL - \calI)\,\bb = \BPi\,\big(\bM_H^{-1} - \bD^{-1}\big)\,\bC\,\bb \, .
\ee
The ideal correction has vanishing coarse averages, hence $\bC\bb$ contains only the localization defects of the patch corrections.
The difference~\eqref{eq:clementdifference} is thus of the size of the localization error and vanishes for patches which cover the whole domain.
In particular, the ideal method and its properties in Section~\ref{sec:ideal} are identical for both operators.
For the localized method, the coarse degrees of freedom lose the interpretation as the $L^2$ projection of the reconstructed state and are merely parameters of the reconstruction.

With~\eqref{eq:clement}, the back-projection
acts locally and can be applied within each patch to $\varphi_i\bufi$ and to the patch tangent.
The derivative of the reconstruction with respect to a coarse degree of freedom is supported in a neighborhood of a few coarse layers, and two coarse vertices are coupled in $J_H$ only if these neighborhoods overlap.
In the interior of a structured coarse mesh we observed in test calculations a coupling over $2\ell+5$ coarse layers, i.e.,~$2\,(4\ell+11)^2$ non-zero entries per row in two dimensions.
The number of non-zero entries per row is thus independent of the coarse mesh size, and the fill of $J_H$ decays with $H^{d}$.
The stencil is wider than that of a linear LOD with a Petrov--Galerkin coarse system, which is the price of the symmetric Galerkin formulation.
The effect on accuracy, memory, and computing time is quantified in Section~\ref{sec:sparsity}.

%% file: sec_05.tex
\section{Algorithmic Aspects}
\label{sec:implementation}

We summarize those aspects of the implementation which determine the computing time and the memory of the method.
The cost of a load step consists of three parts: (i) the renewal of the anchors, i.e., the updated corrections of the selected patches, (ii) the evaluation of the indicator, and (iii) the coarse Newton iteration.

\subsection{Patch Problems}
\label{sec:patchsolve}

Each patch problem~\eqref{eq:patchproblem} is a nonlinear saddle point problem, since the constraints of $\Vfi$ are enforced by Lagrange multipliers.
In each patch Newton iteration, the patch tangent is assembled and its block of unconstrained degrees of freedom is factorized by a sparse Cholesky decomposition.
The multipliers are then obtained from the Schur complement with respect to the constraints, which is a dense matrix of the size of the number of coarse vertices in the patch times $d$.
After convergence, the same factorization is applied to one right-hand side per coarse degree of freedom of the patch in order to obtain the patch tangent $\bT_i$.
The number of these right-hand sides, $d\,(2\ell+3)^d$ for an interior patch, is the main difference to the linear LOD, where the correctors are computed per element.
With a renewal that starts from the tangent-plane extrapolation, two to three patch Newton iterations per patch are required on average in the three-dimensional examples of Section~\ref{sec:cook}.

The patch problems of a sweep are independent.
They are distributed over the threads of a shared-memory node in the order of their size, and in addition over the processes of a distributed-memory system, where each process solves its patches with its own threads and returns the anchors to the process which assembles the coarse problem.
The result does not depend on the number of processes up to round-off, see Section~\ref{sec:scaling}.

\subsection{Storage and Indicator}
\label{sec:storage}

The storage of the anchors decides whether the method is feasible in three dimensions. 
In three dimensions, the storage of patch anchors involves a trade-off between memory consumption and the computational cost of the error indicator. Storing the patch factorizations would accelerate the indicator evaluation, but their memory requirements become prohibitive due to the extensive overlap of the patches. 
An interior patch consists of the vertex star of $2^d$ coarse elements and $\ell$ layers on each side, i.e.,~of $(2\ell+2)^d$ coarse elements, which are $6^3=216$ coarse elements for $\ell=2$ in three dimensions.
Since every coarse element is contained in this many patches, a persistent factorization per patch would exceed the memory of the DNS by far.
For the coarse mesh of $8\times 8\times 2$ elements of Section~\ref{sec:cook}, the stored factorizations increase the persistent memory from 0.6 to 11.9\,GB, whereas the DNS with a sparse Cholesky factorization requires 1.5\,GB.
We therefore do not store factorizations.
From the patch tangent $\bT_i$ only the rows of the vertex star are required for the blend~\eqref{eq:tangentplane}, and only these rows are stored.
The indicator~\eqref{eq:delta} then recomputes the factorization of the anchor tangent, which is the main part of its cost, see Section~\ref{sec:cook}.
With this storage, the persistent memory of the anchors for the coarse mesh of $16\times 16\times 4$ elements of Section~\ref{sec:cook} is only 9.0\,GB, which is below 11.9\,GB needed for the coarser problem.

\subsection{Coarse Solver}
\label{sec:coarsesolver}

Two details of the coarse iteration decide about the robustness at high stiffness contrast.
The new Dirichlet data of a load step change only the coarse boundary values, and their extrapolation by $D\calT$ into the fine scale may invert fine elements next to the boundary.
To avoid this problem, the first Newton iteration of each load step uses the tangent stiffness at the previous converged state, with the prescribed Dirichlet displacement increment incorporated into the right-hand side.
Furthermore, each Newton update is controlled by a backtracking line search which rejects states with $\det\bF\leq 0$ at any fine-scale integration point.
The merit function of the line search is the reduced energy, whose variation is the coarse residual for fixed and for co-rotated anchors, see Section~\ref{sec:corotation}.

The coarse matrix~\eqref{eq:corotatedhessian} consists of two terms.
The first one is the triple product of the derivative~\eqref{eq:corotatedderivative} of the reconstruction, which contains the rotation terms of~\eqref{eq:corotatedtangent}, with the fine-scale tangent.
With the Cl\'ement-type operator of Section~\ref{sec:clement}, the derivative is sparse, the product is formed column by column on the known sparsity pattern, and no dense object of the size of the coarse space appears.
The second term couples only the coarse degrees of freedom of each patch and is added patch by patch on the same pattern.
In three dimensions and for moderate coarse meshes, the pattern still covers a large part of the matrix, e.g.,~65\,\% for the coarse mesh of $16\times 16\times 4$ elements of Section~\ref{sec:cook}, and the assembly of $J_H$ in every coarse iteration becomes a relevant part of the step.
In this case we solve the coarse system by an inexact Newton--Krylov method.
The linear system of each coarse iteration is solved by a preconditioned conjugate gradient method, which applies $D\calT$, the fine-scale tangent, and the transpose of $D\calT$ without forming the product, and adds the patch contributions of the second term of~\eqref{eq:corotatedhessian}.
Its relative tolerance is $\max(10^{-6},\min(10^{-2},\norm{\bbr_H}))$, i.e.,~it is tightened as the coarse residual decreases.
The preconditioner is a factorization of the coarse matrix, which is renewed only if the coarse residual decreases by less than a factor of two in two consecutive iterations.
Where this solver is used in Sections~\ref{sec:cook} and~\ref{sec:scaling}, the coarse matrix is therefore assembled only once per load step.

The implementation is written in the Julia programming language and builds on the finite element toolbox Ferrite.jl \cite{CarEkrCon:2021:f}.

%% file: sec_06.tex
\section{Numerical Examples}
\label{sec:examples}

We study the method in two examples, each of which addresses different questions.
The unit square with a pixel microstructure in Section~\ref{sec:square} is used to study the localization error, the influence of the feature size and of non-periodic microstructures, the adaptive renewal of the anchors, and the sparsity of the coarse problem.
The three-dimensional Cook's membrane in Section~\ref{sec:cook} is a structural problem with bending and large rotations.
Finally, Section~\ref{sec:scaling} is reserved for the comparison of computing time and memory with the DNS on larger problems.

The following conventions hold for all examples.
The reference is the DNS on the same fine mesh, such that the reported errors contain the error of the proposed multiscale method only and not the discretization error of the fine mesh.
Unless stated otherwise, the error is the relative error in the $H^1$ seminorm, $\norm{\Grad(\bu-\buhs)}_{L^2(\B)}/\norm{\Grad\buhs}_{L^2(\B)}$, of the reconstructed fine-scale field $\bu$ with respect to the fine-scale solution $\buhs$ at the final load.
The work of a method is measured by the number of nonlinear patch problems which are solved along the load path.
We compare three variants.
The full manifold method renews all patches in every coarse iteration, the tangent-plane variant renews all patches once per load step, and the adaptive variant renews the patches selected by~\eqref{eq:criterion}.
The tangent-plane and the adaptive variant use co-rotated anchors and the indicator~\eqref{eq:indicator}, and all variants use the Cl\'ement-type operator~\eqref{eq:clement} unless the $L^2$ projection is explicitly compared.
As a baseline without any fine-scale information in the ansatz space, we report a standard finite element solution on the coarse mesh, where the heterogeneous energy is integrated on the fine mesh.
The coarse Newton tolerance is $10^{-8}$.

\subsection{Unit Square with Random Microstructure}
\label{sec:square}

\begin{figure}[tbp]
\centering
\sketchfig{0.6\textwidth}{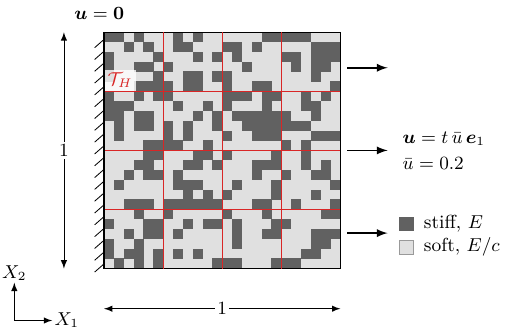}
\caption{Schematic illustration of investigated unit square with a random two-phase pixel microstructure, and a coarse regular mesh $\cTH$ which is not aligned with the phases. The left edge is held, the right edge is displaced in the direction $\be_1$, and the remaining edges are free.}
\label{fig:e1bvp}
\end{figure}

The investigated domain is the unit square under plane strain, see Figure~\ref{fig:e1bvp}.
The microstructure is constructed from a grid of $64\times 64$ pixels, each of which is randomly and independently from the other pixels assigned to be either stiff with a probability of 35\,\% or soft with a probability of 65\,\%.
This results in a random microstructure with percolating soft phase.
We refer to this microstructure as the homogeneous random field, since the probability does not depend on the position.
It is thus statistically homogeneous, i.e.,~its statistical properties, such as the expected volume fraction of the stiff phase, are the same in every region of the domain, although every realization is irregular and not periodic.
In addition to the statistically homogeneous microstructure, also a graded random field is investigated, where the volume fraction varies in space.
To this end, the probability of a pixel to contain the stiff phase is linearly increased from 20~\% at the left to 60~\% at the right edge.\\
The mechanical response in both phases is described by the polyconvex compressible Neo-Hookean energy
\eb
\label{eq:neohooke}
W(\bF) = \frac{\mu}{2}\,\big(\tr[\bF^{T}\bF] - d\big) - \mu\,\ln J + \frac{\lambda}{4}\,\big(J^2 - 1 - 2\ln J\big) \, , \qquad J = \det\bF \, ,
\ee
with the Lam\'e parameters $\mu$ and $\lambda$ computed from Young's modulus $E$ and Poisson's ratio $\nu=0.3$.
The stiff phase has $E=1$ and the soft phase $E=1/c$ with the contrast $c\in\{10,100\}$.
The body is held at the left edge, i.e.,~$\bu(X_1=0.0)=\bzero$, and the displacement $\bu(X_1=1.0) = t\,\bar{u}\,\be_1$ with $\bar{u}=0.2$ is prescribed at the right edge in ten load steps.
The two remaining edges are free of tractions, and no body force is applied.
The coarse mesh consists of $\Nc\times\Nc$ elements, and the fine mesh of $128\times 128$ elements unless stated otherwise.
It should be noted that the pixel corners are stress singularities, hence the DNS on this mesh has a discretization error of several percent with respect to a refined mesh.
This error is not part of the comparison.

\subsubsection{Localization Error}
\label{sec:localisationerror}

\begin{figure}[tbp]
\centering
\curvefig{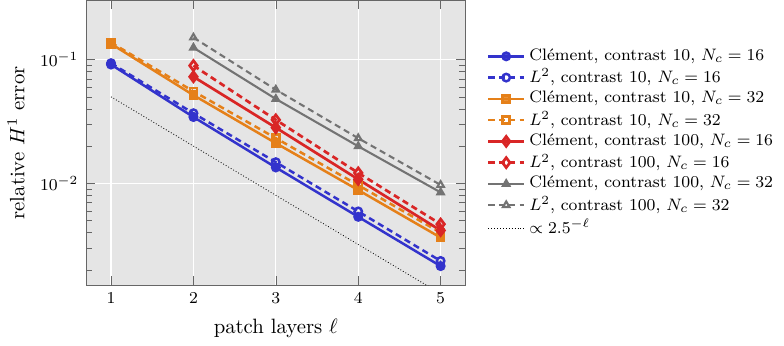}
\caption{Unit square: relative $H^1$ error of the adaptive variant versus the number of patch layers~$\ell$ for two coarse meshes, two contrasts, and both back-projection operators.
The error decays by a factor of about $2.5$ per layer, and the Cl\'ement-type operator is more accurate than the $L^2$ projection in all cases.}
\label{fig:e1lconv}
\end{figure}

Figure~\ref{fig:e1lconv} shows the error versus the number of patch layers.
An exponential decay by a factor of about $2.5$ per layer can be observed for both contrasts and both coarse meshes.
For the contrast 100 and $\Nc=32$, the error decreases from 12.5\,\% at $\ell=2$ to 0.84\,\% at $\ell=5$.
With the $L^2$ projection, the error in the $H^1$ seminorm is larger by 2 to 11\,\% for the contrast 10 and by 13 to 23\,\% for the contrast 100, and the error in the stress by 8 to 32\,\% and by 37 to 51\,\%, respectively.
This confirms that the two reconstructions differ by a term of the size of the localization error, see~\eqref{eq:clementdifference}, and that nothing is lost by the local operator.
For the contrast 100, the computations with a single patch layer did not converge in the iteration for either coarse mesh and either operator, hence $\ell\geq 2$ is required there.

\begin{figure}[tbp]
\centering
\curvefig{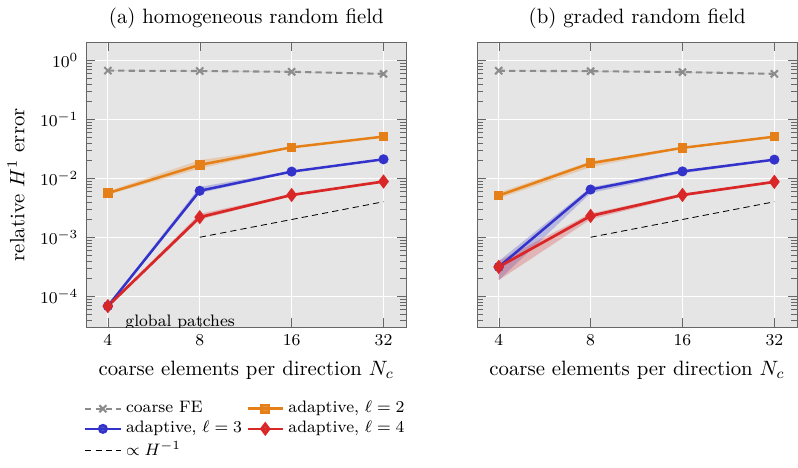}
\caption{Unit square, contrast 10: relative $H^1$ error versus the number of coarse elements per direction for fixed~$\ell$ and (a) the homogeneous random field, (b) the graded random field.
The curves are the mean of three realizations of the microstructure, and the bands extend from the smallest to the largest value.
The error of the adaptive variant is a localization error, which grows with~$H^{-1}$ at fixed~$\ell$ and nearly vanishes for patches which cover the whole domain.
The coarse finite element baseline does not converge in this range of $H$. 
}
\label{fig:e1hconv}
\end{figure}

The dependence on the coarse mesh size differs from the linear LOD.
In the linear method the right-hand side is not part of the corrector problems, which leads to an error of the order~$H$.
Here, the loads enter the patch problems~\eqref{eq:patchproblem}, and the ideal method is exact for every~$H$.
Figure~\ref{fig:e1hconv}(a) shows the consequence.
At fixed $\ell$, the error grows roughly proportionally to $H^{-1}$, e.g.,~$0.61$, $1.3$, and $2.1$\,\% for $\Nc = 8$, 16, and 32 at $\ell=3$.
For $\Nc=4$ and $\ell\geq 3$ all patches cover the whole domain, and the error drops to $7\cdot 10^{-5}$, i.e.,~only the errors of the tangent planes and of the solver tolerances remain.
A fixed accuracy under coarse mesh refinement requires $\ell\sim\log(1/H)$, which is the usual coupling of the LOD.

\subsubsection{Feature Size and Non-Periodic Microstructures}
\label{sec:resonance}

\begin{figure}[tbp]
\centering
\curvefig{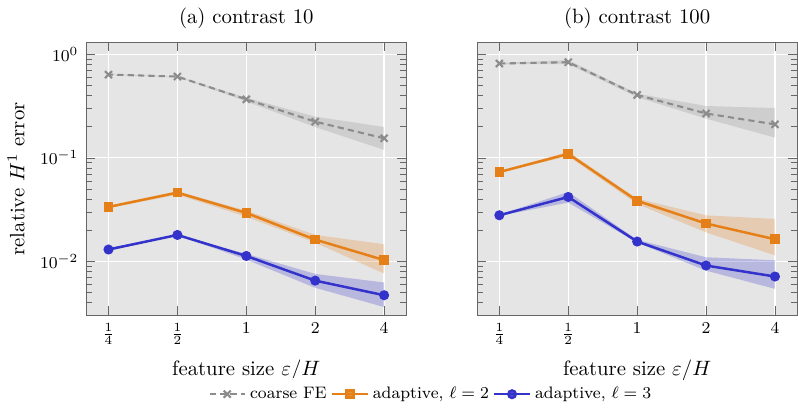}
\caption{Unit square: relative $H^1$ error versus the ratio of the pixel size $\varepsilon$ to the coarse mesh size~$H$ for $\Nc = 16$ and (a) the contrast 10, (b) the contrast 100.
The curves are the mean of three realizations of the microstructure, and the bands extend from the smallest to the largest value.
The error of the adaptive variant varies by a factor of four to seven over the whole range with a maximum at $\varepsilon/H = 1/2$, and no resonance error occurs.
The error of the coarse finite element baseline grows from about 20\,\% to above 60\,\% as the features become smaller than the coarse elements.}
\label{fig:e1resonance}
\end{figure}

Multiscale methods which rely on scale separation deteriorate when the feature size $\varepsilon$ approaches the coarse mesh size~$H$.
For the multiscale finite element method, this is known as the resonance error, which is of the order $\varepsilon/H$ and thus does not decrease for $\varepsilon\approx H$ \cite{HouWu:1997:mfe}.
In order to test this, we fix $\Nc=16$ and vary the pixel size from the fourfold
to a quarter of a coarse element.
Figure~\ref{fig:e1resonance} shows the error of the adaptive method with $\tol = 5\cdot 10^{-4}$.
For $\ell=3$ and the contrast 10, the mean errors are $0.47$, $0.65$, $1.1$, $1.8$, and $1.3$\,\% for $\varepsilon/H = 4$, 2, 1, $1/2$, and $1/4$.
A maximum at $\varepsilon/H = 1/2$ can be observed, which is more pronounced for the contrast 100, but the error remains of the same order as for the other feature sizes, i.e.,~no resonance error occurs.
One additional patch layer reduces the error by a factor of 2.0 to 2.8 for every feature size and both contrasts.
Of the 60 computations of this study, 58 converged.
For the contrast 100 and $\varepsilon/H=1/2$, the coarse iteration of one realization did not converge in every load step for both values of $\ell$, and this realization is not part of the mean.

The same holds for a microstructure which is not statistically homogeneous, i.e.,~whose volume fraction varies in space.
We repeated the study of the coarse mesh size for the graded field,
see Figure~\ref{fig:e1hconv}(b).
For $\Nc\geq 8$, the mean errors deviate by at most 7\,\% from those of the homogeneous random field.

\begin{figure}[tbp]
\centering
\begin{subfigure}[b]{0.27\textwidth}\centering
\fieldfig{width=\textwidth}{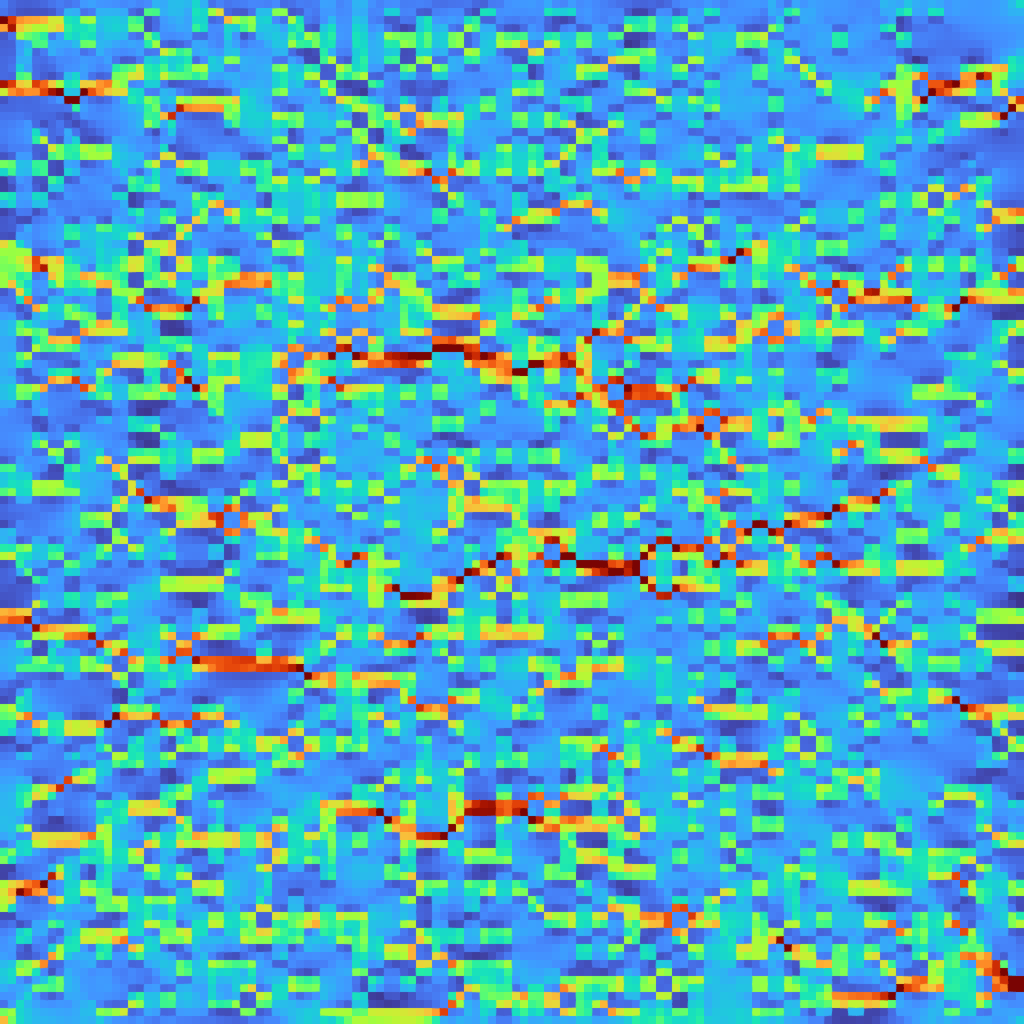}
\caption{$\sigma_{\mathrm{vM}}$, DNS}\end{subfigure}\hfill
\begin{subfigure}[b]{0.27\textwidth}\centering
\fieldfig{width=\textwidth}{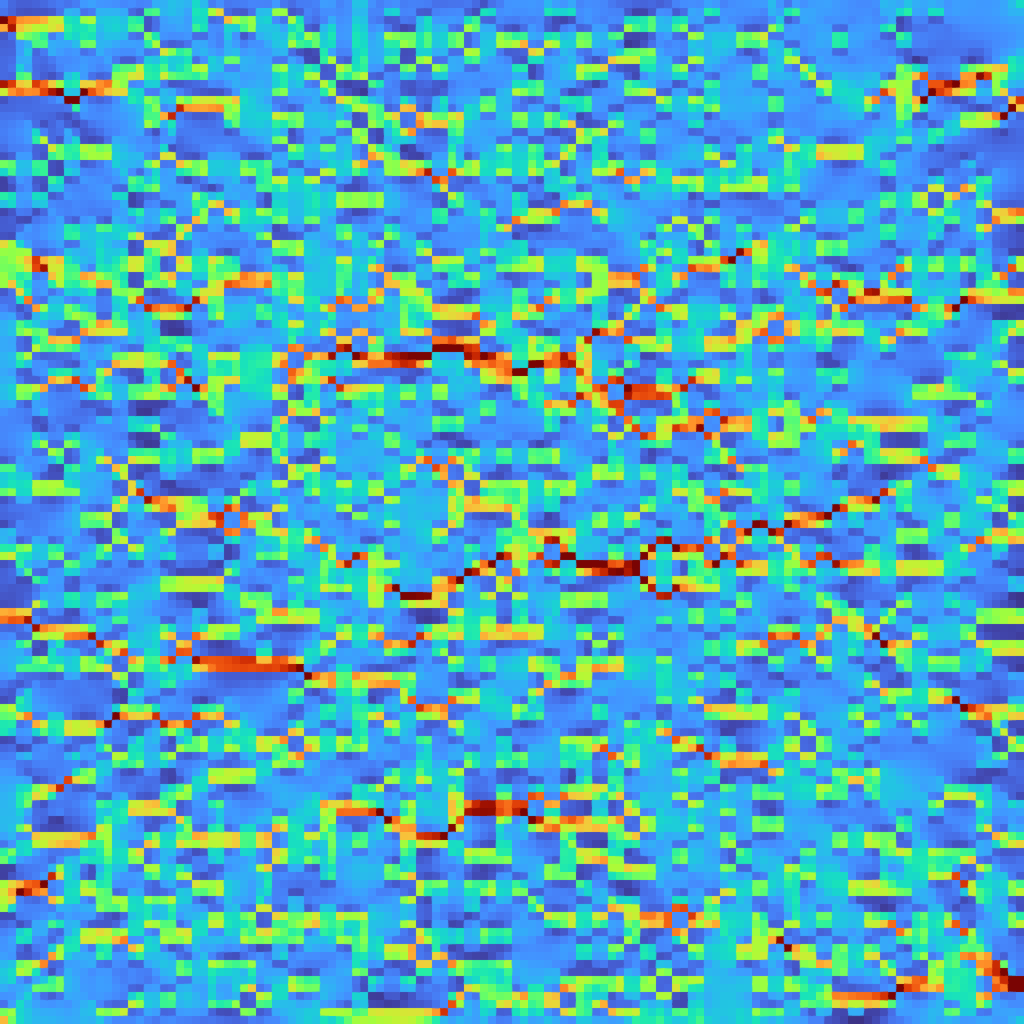}
\caption{$\sigma_{\mathrm{vM}}$, adaptive method}\end{subfigure}\hfill
\begin{subfigure}[b]{0.27\textwidth}\centering
\fieldfig{width=\textwidth}{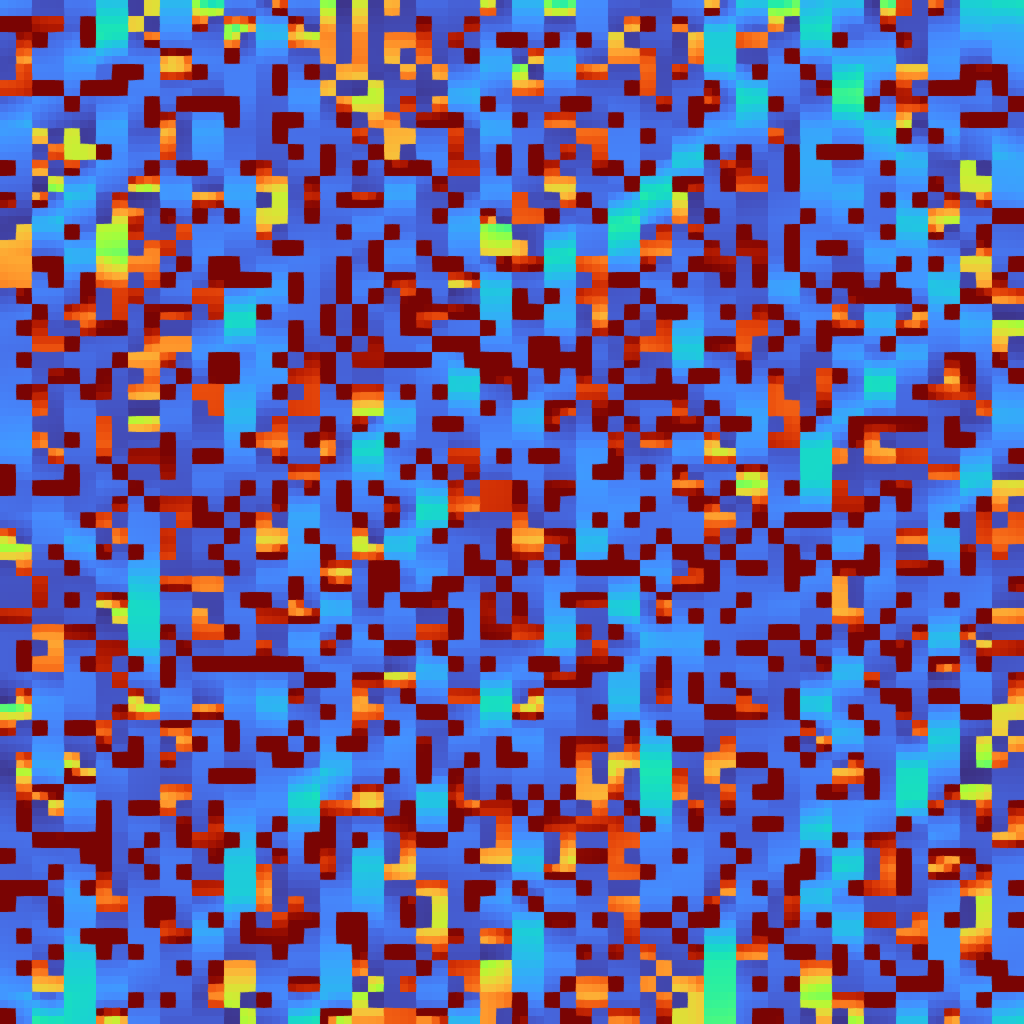}
\caption{$\sigma_{\mathrm{vM}}$, coarse FE}\end{subfigure}\hfill
\begin{subfigure}[b]{0.1\textwidth}\centering
\curvefig{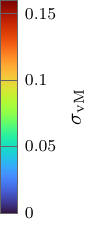}
\caption*{}\end{subfigure}

\begin{subfigure}[b]{0.35\textwidth}\centering
\curvefig{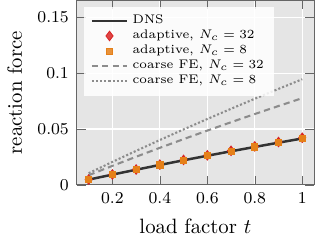}
\caption{reaction force}\end{subfigure}\hfill
\begin{subfigure}[b]{0.26\textwidth}\centering
\fieldfig{width=\textwidth}{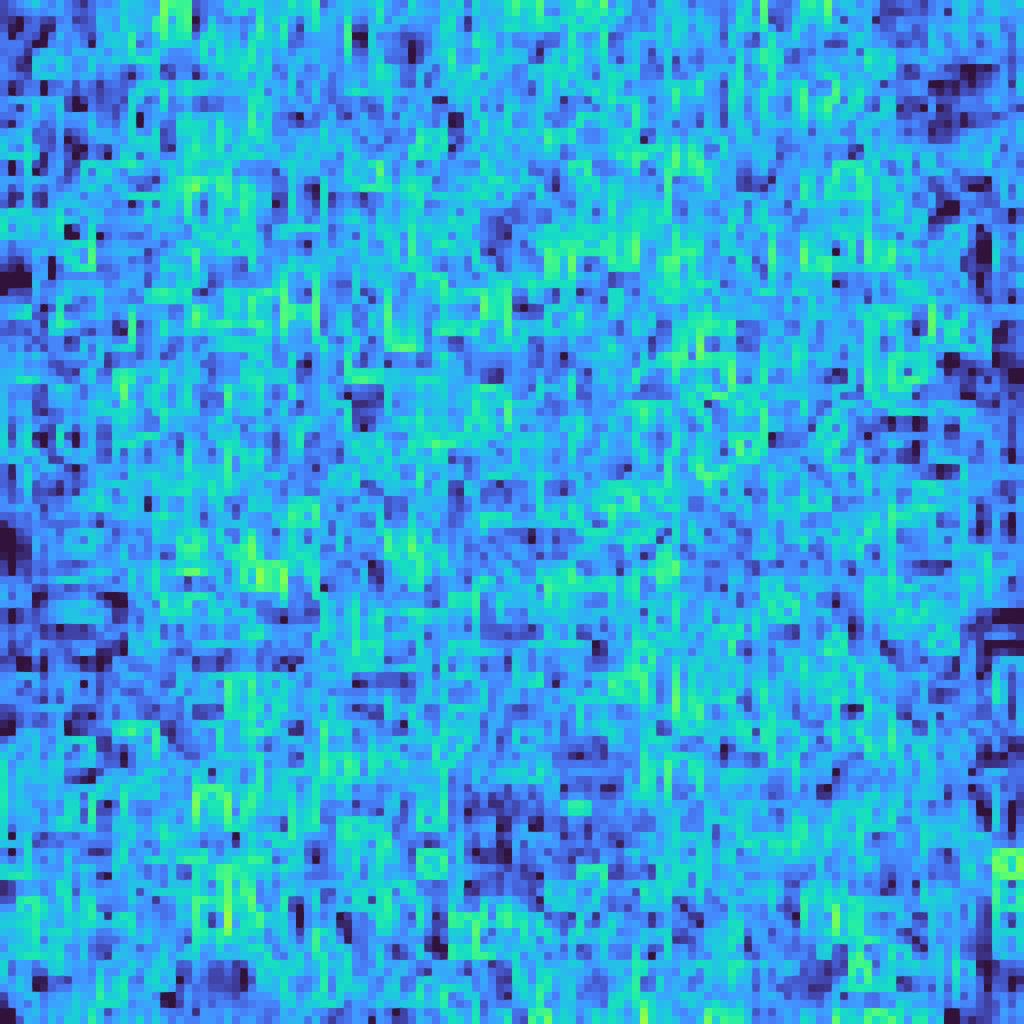}
\caption{error, adaptive method}\end{subfigure}\hfill
\begin{subfigure}[b]{0.26\textwidth}\centering
\fieldfig{width=\textwidth}{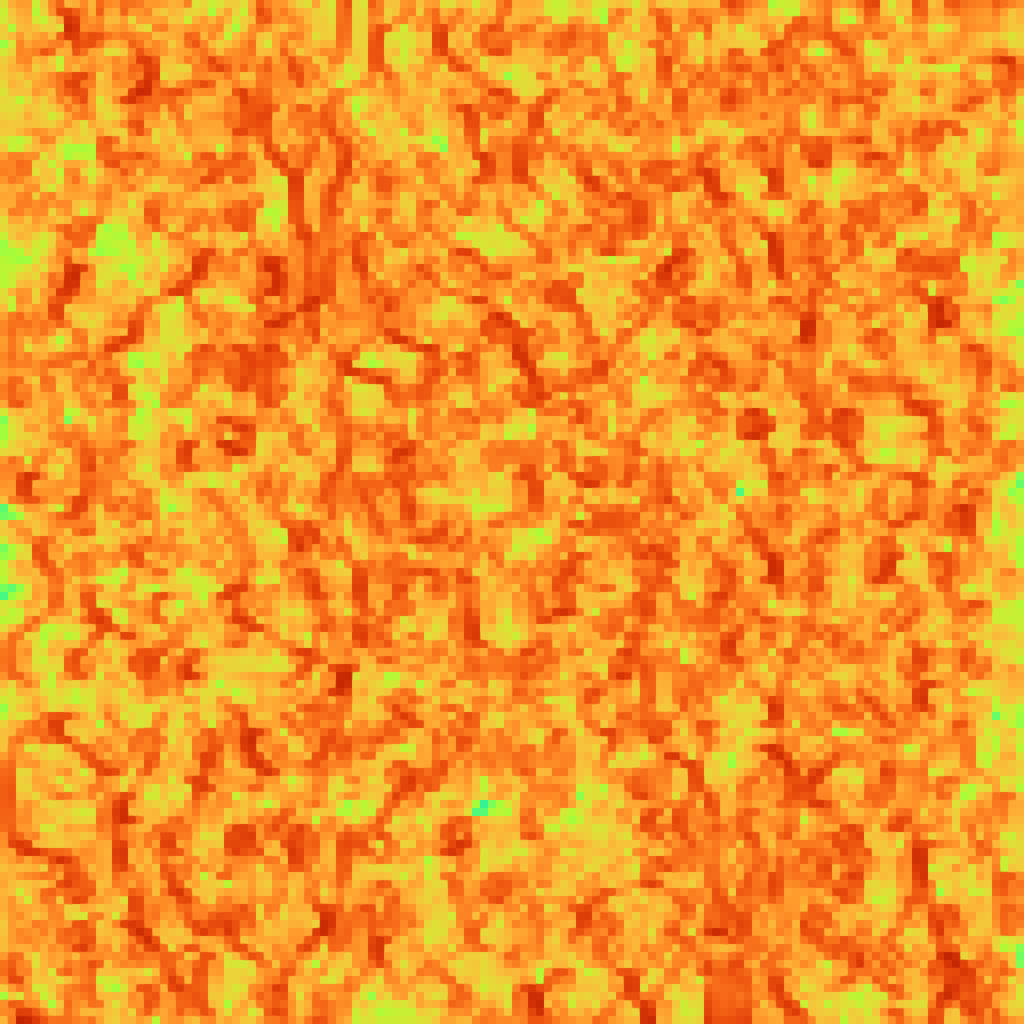}
\caption{error, coarse FE}\end{subfigure}\hfill
\begin{subfigure}[b]{0.11\textwidth}\centering
\curvefig{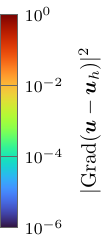}
\caption*{}\end{subfigure}
\caption{Unit square, contrast 10, final load, with $\Nc=32$ and $\ell=3$ for the adaptive method and $\Nc=32$ for the coarse finite element baseline in (b), (c), (e), and (f).
The adaptive method reproduces the von Mises stress concentrations in the soft ligaments, which are absent in the baseline, and the reaction force for both coarse meshes.
The error in (e) and (f) is the squared norm of the gradient of the displacement error per fine element, and FE abbreviates finite elements.}
\label{fig:e1fields}
\end{figure}

Figure~\ref{fig:e1fields} compares the fields.
The adaptive method reproduces the pattern of the von Mises stress of the DNS, including the stress concentrations between neighboring stiff pixels.
The von Mises stress per fine element differs from the DNS by 2.3\,\% in the relative $L^2$ norm for the contrast 10 and by 9.1\,\% for the contrast 100.
The reaction force at the final load deviates by $+1.5$\,\% for $\Nc=32$ and by $+0.15$\,\% for $\Nc=8$, while the coarse finite element baseline overestimates it by 87\,\% and 128\,\%.
Note that the baseline becomes worse under coarse mesh refinement in the reaction force as long as the microstructure is not resolved.

\subsubsection{Adaptive Renewal of the Anchors}
\label{sec:e1adaptive}

\begin{figure}[tbp]
\centering
\curvefigw{\textwidth}{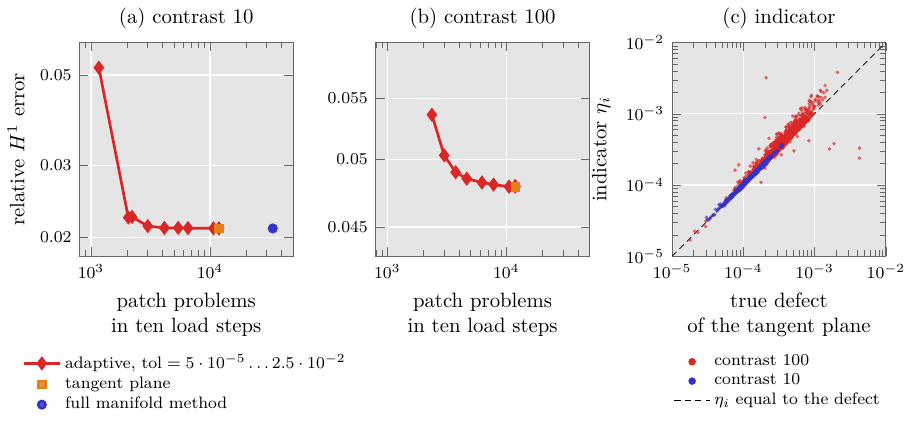}
\caption{Unit square, $\Nc=32$, $\ell=3$.
(a), (b) Relative $H^1$ error versus the number of patch problems in ten load steps for the full manifold method, the tangent-plane variant, and the adaptive variant with different tolerances.
All variants reach the same error, which is the localization error, and the adaptive variant with a tolerance between $5\cdot 10^{-4}$ and $2.5\cdot 10^{-3}$ reaches it with 25 to 65\,\% of the patch problems of the tangent-plane variant.
For the contrast 100, the coarse iteration of the full manifold method does not converge along the load path.
(c) Indicator~\eqref{eq:indicator} of each patch in each load step versus the true defect of its tangent plane, which is obtained by a renewal of the patch.}
\label{fig:e1adaptive}
\end{figure}

We compare the three variants for $\Nc = 32$ and $\ell = 3$, i.e.,~1089 patches.
Figure~\ref{fig:e1adaptive} shows the error versus the number of patch problems for a sweep over the tolerance.
The tangent-plane variant and the adaptive variant with a sufficiently small tolerance reach the same error, namely 2.11\,\% for the contrast 10 and 4.8\,\% for the contrast 100, and for the contrast 10 this is also the error of the full manifold method.
This error is the localization error, hence the curvature defect~\eqref{eq:curvaturedefect} of the tangent plane is not visible for ten load steps.
The tangent-plane variant requires 11\,979 patch problems, and the full manifold method 33\,759 for the contrast 10.
The adaptive variant with $\tol = 2.5\cdot 10^{-3}$ requires 3007 and 4655 patch problems for the two contrasts, with an increase of the error by 1.3 and 1.3\,\% relative to the tangent-plane variant.
With $\tol = 5\cdot 10^{-4}$ it requires 5415 and 7824 patch problems, and the error differs by less than 0.4\,\%.
For tolerances above $10^{-2}$ the error increases rapidly for the contrast 10.
We use $\tol = 5\cdot 10^{-4}$ in what follows.
The indicator is reliable, see Figure~\ref{fig:e1adaptive}(c).
The ratio of the indicator to the true defect of the tangent plane has a median of 1.01 for the contrast 10 and of 1.09 for the contrast 100, and 90\,\% of the values lie between 0.98 and 1.05 and between 0.97 and 1.46, respectively.

Besides the cost, the tangent-plane formulation improves the robustness.
For the contrast 100, the full manifold method fails for $\ell=2$ as well as for $\ell=3$.
For $\ell=2$, a patch problem reaches an inadmissible state with $\det\bF\leq 0$ during the coarse iteration of the fifth load step.
For $\ell=3$, the number of coarse iterations grows from 4 in the first to 20 in the sixth load step, and the coarse iteration does not converge within 30 iterations from the seventh load step on.
We attribute this to the term of the size of the localization error which is neglected in the Gauss--Newton matrix.
The tangent-plane and the adaptive variant converge in four iterations per load step in the same setting, since their coarse iteration is an exact Newton method.

\begin{figure}[tbp]
\centering
\makebox[0.19\textwidth]{\small $\varepsilon/H=4$}\hfill
\makebox[0.19\textwidth]{\small $\varepsilon/H=2$}\hfill
\makebox[0.19\textwidth]{\small $\varepsilon/H=1$}\hfill
\makebox[0.19\textwidth]{\small $\varepsilon/H=1/2$}\hfill
\makebox[0.19\textwidth]{\small $\varepsilon/H=1/4$}\\[1mm]
\fieldfig{width=0.19\textwidth}{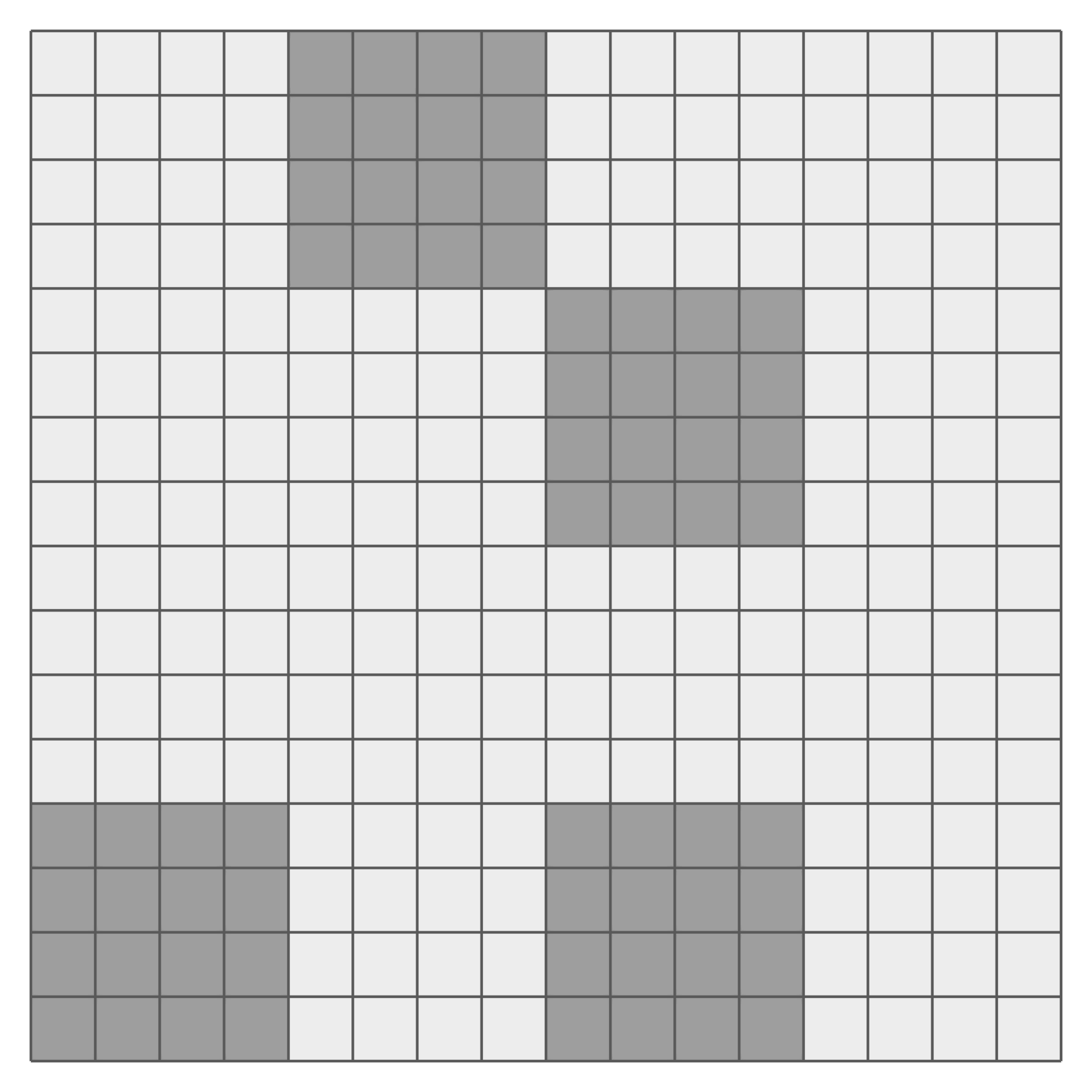}\hfill
\fieldfig{width=0.19\textwidth}{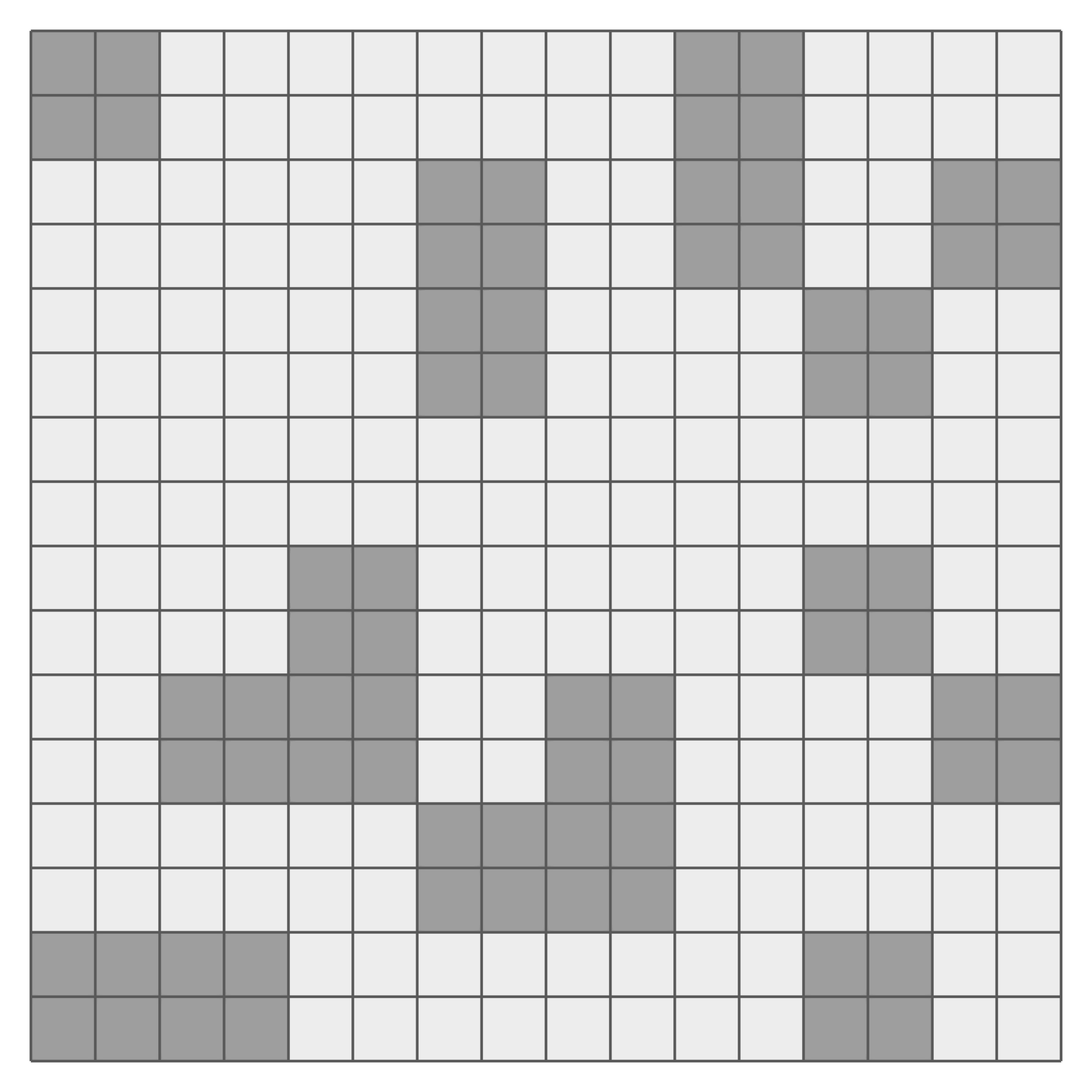}\hfill
\fieldfig{width=0.19\textwidth}{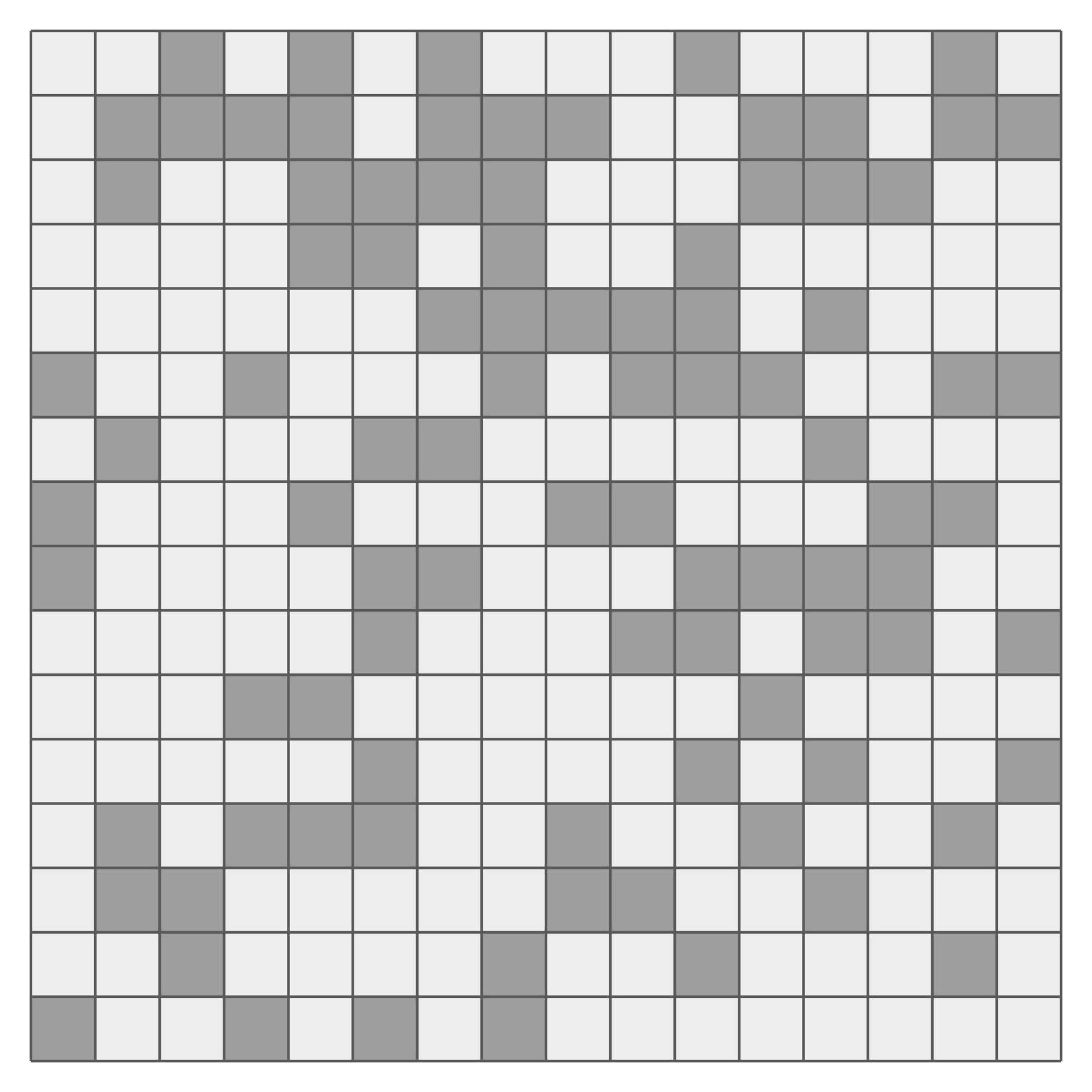}\hfill
\fieldfig{width=0.19\textwidth}{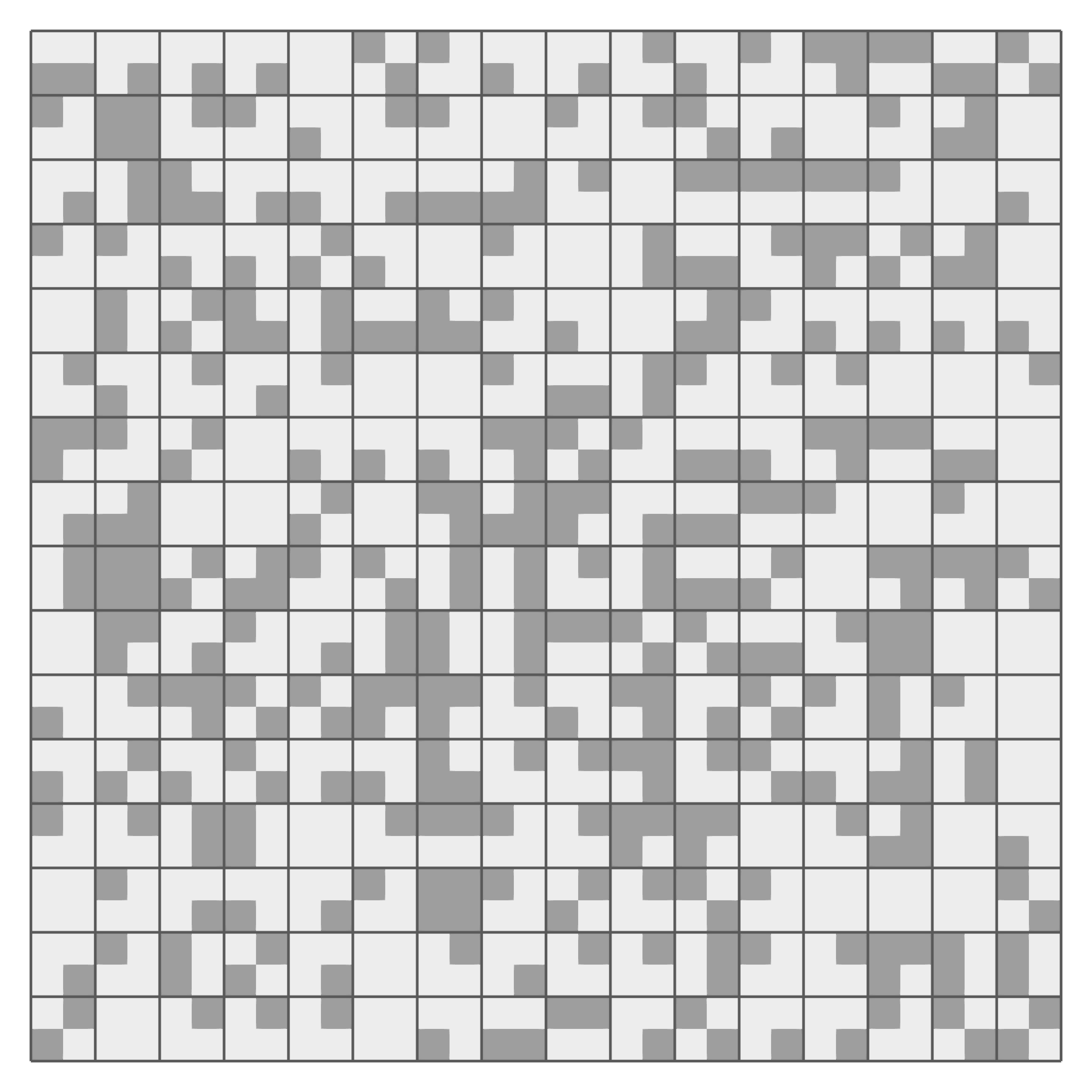}\hfill
\fieldfig{width=0.19\textwidth}{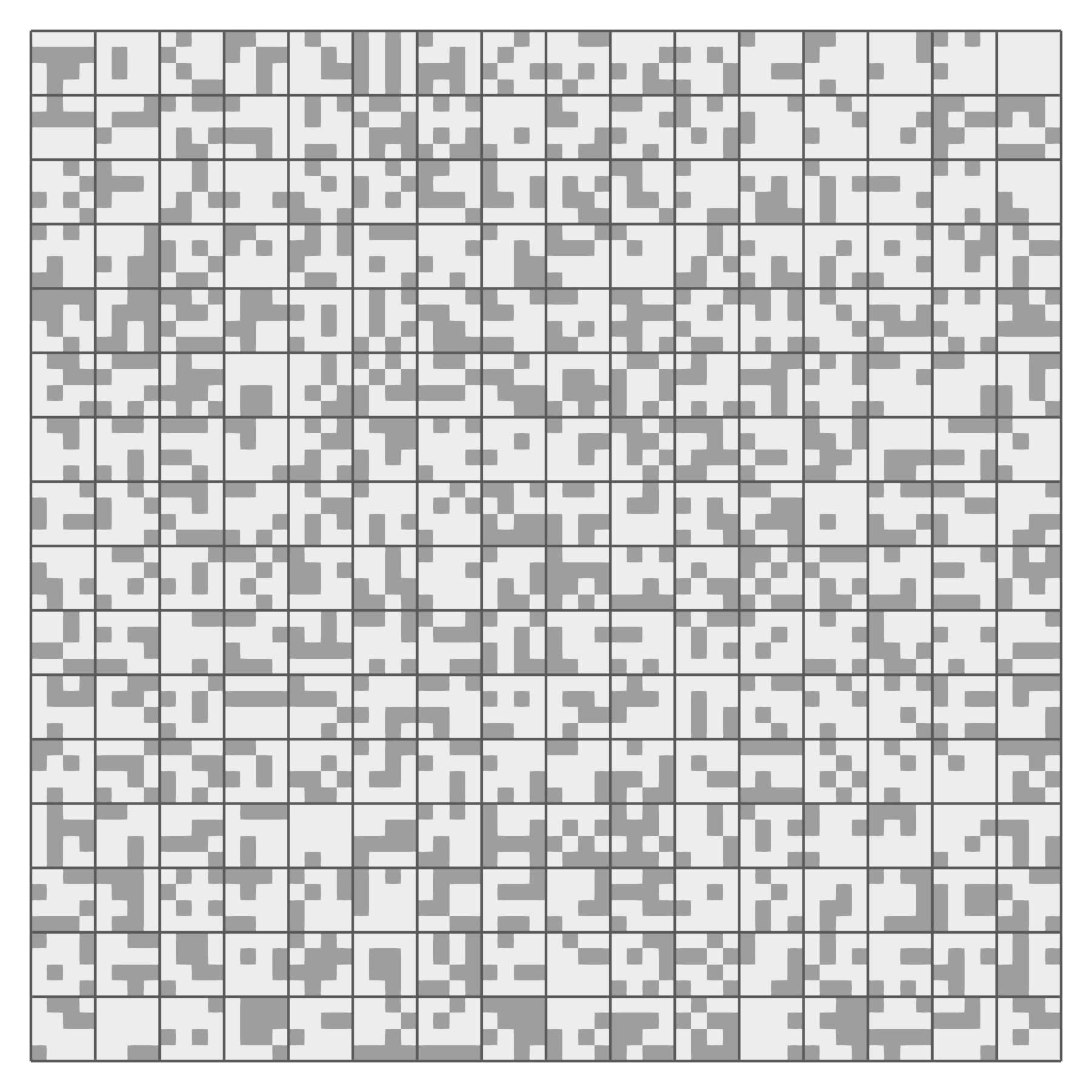}\\[1mm]
\fieldfig{width=0.19\textwidth}{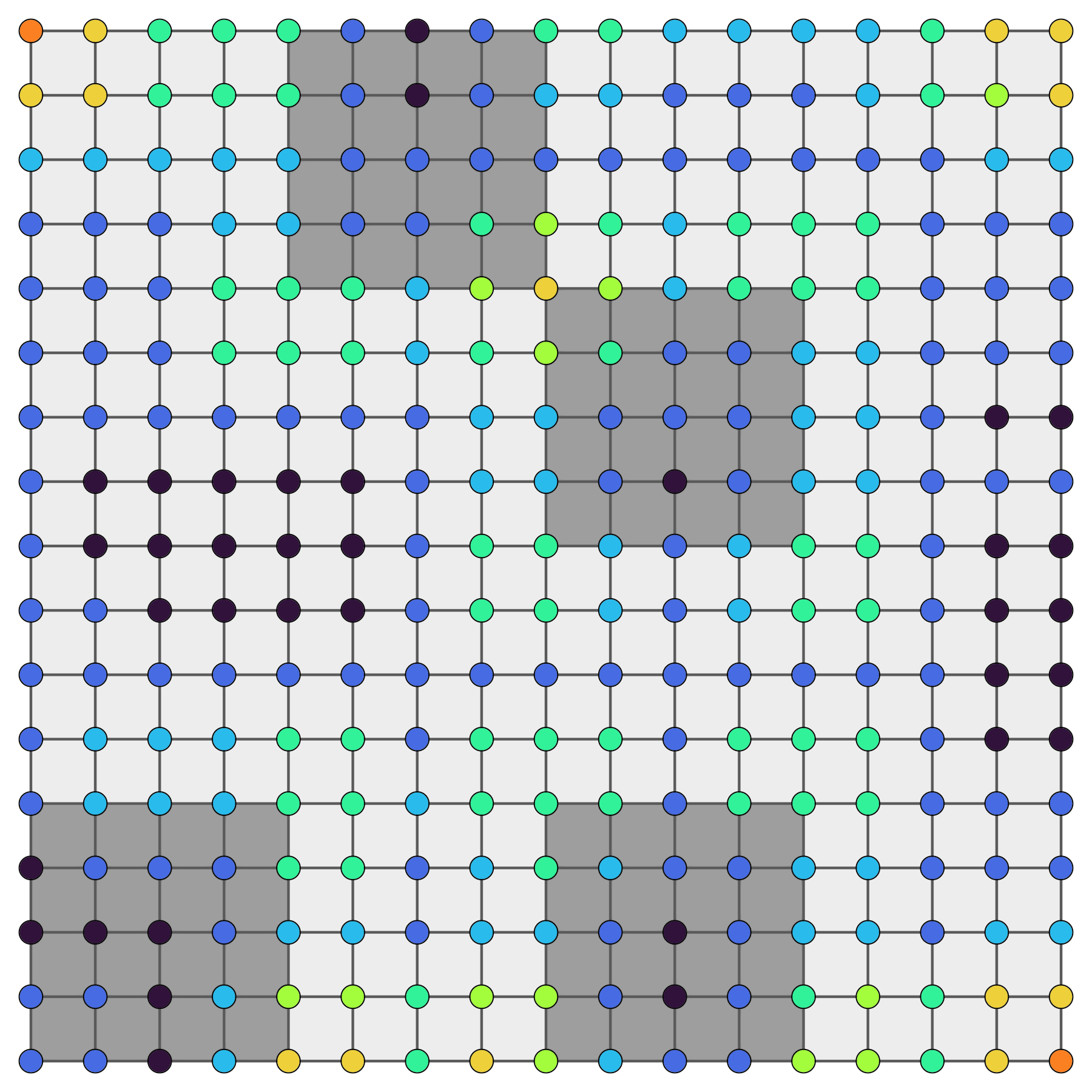}\hfill
\fieldfig{width=0.19\textwidth}{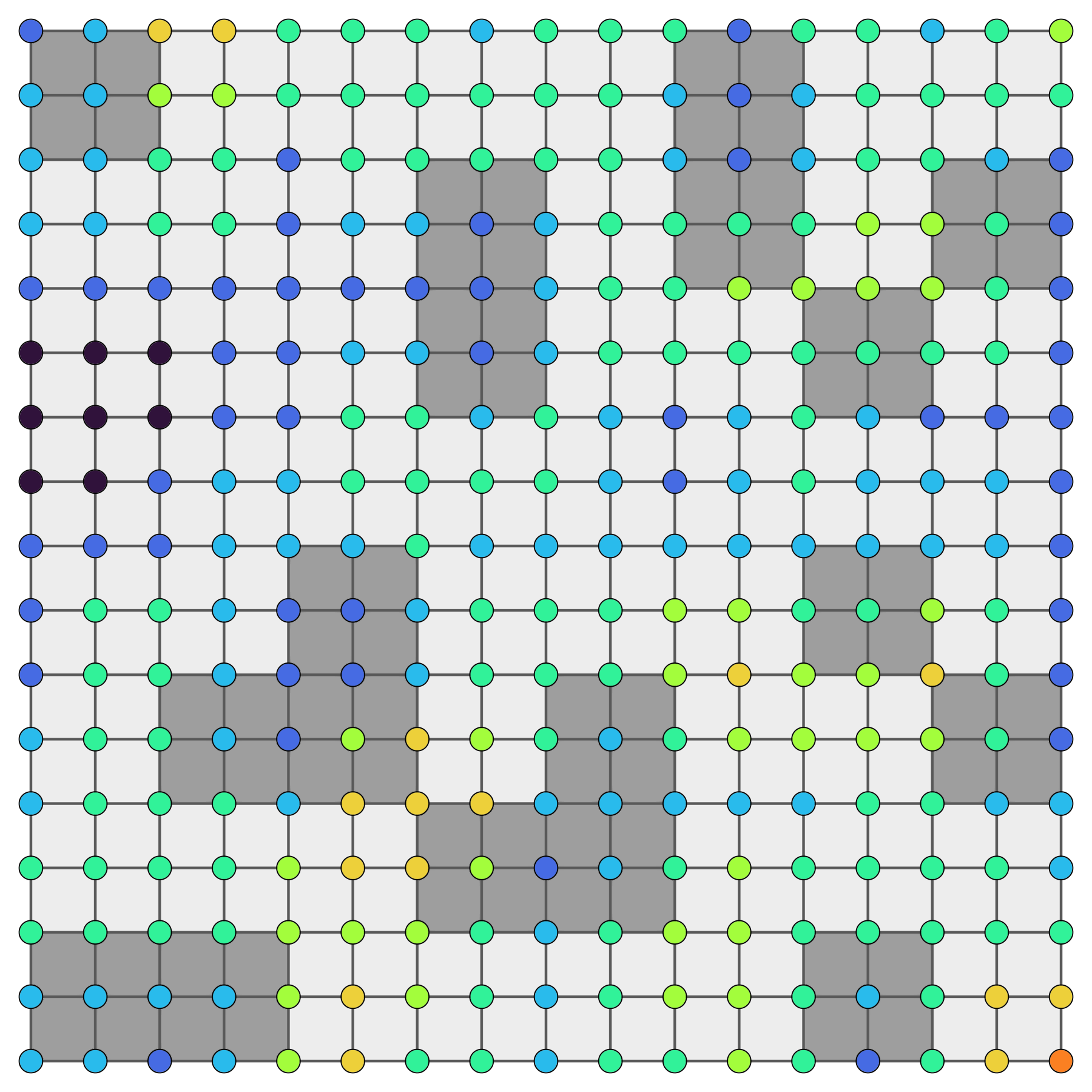}\hfill
\fieldfig{width=0.19\textwidth}{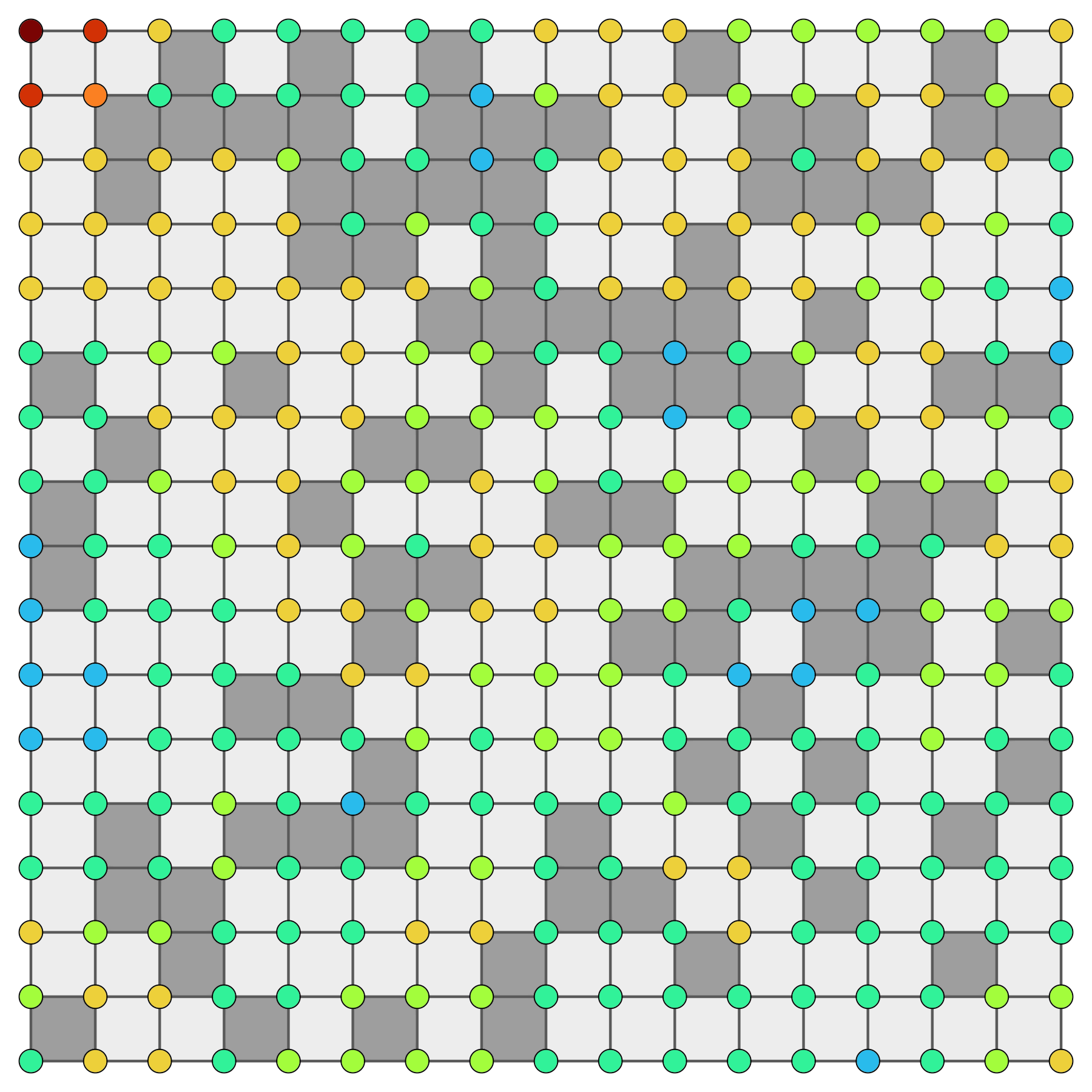}\hfill
\fieldfig{width=0.19\textwidth}{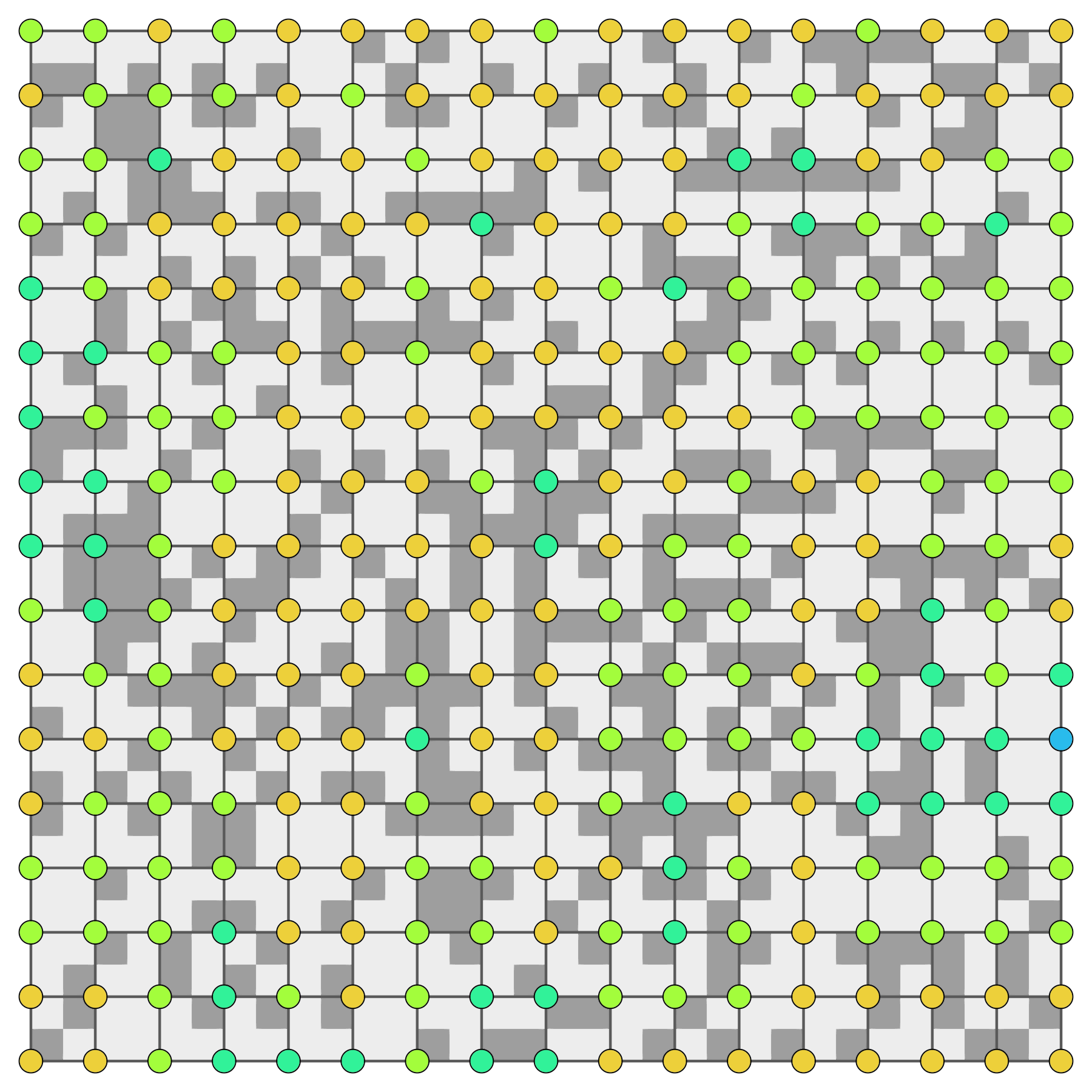}\hfill
\fieldfig{width=0.19\textwidth}{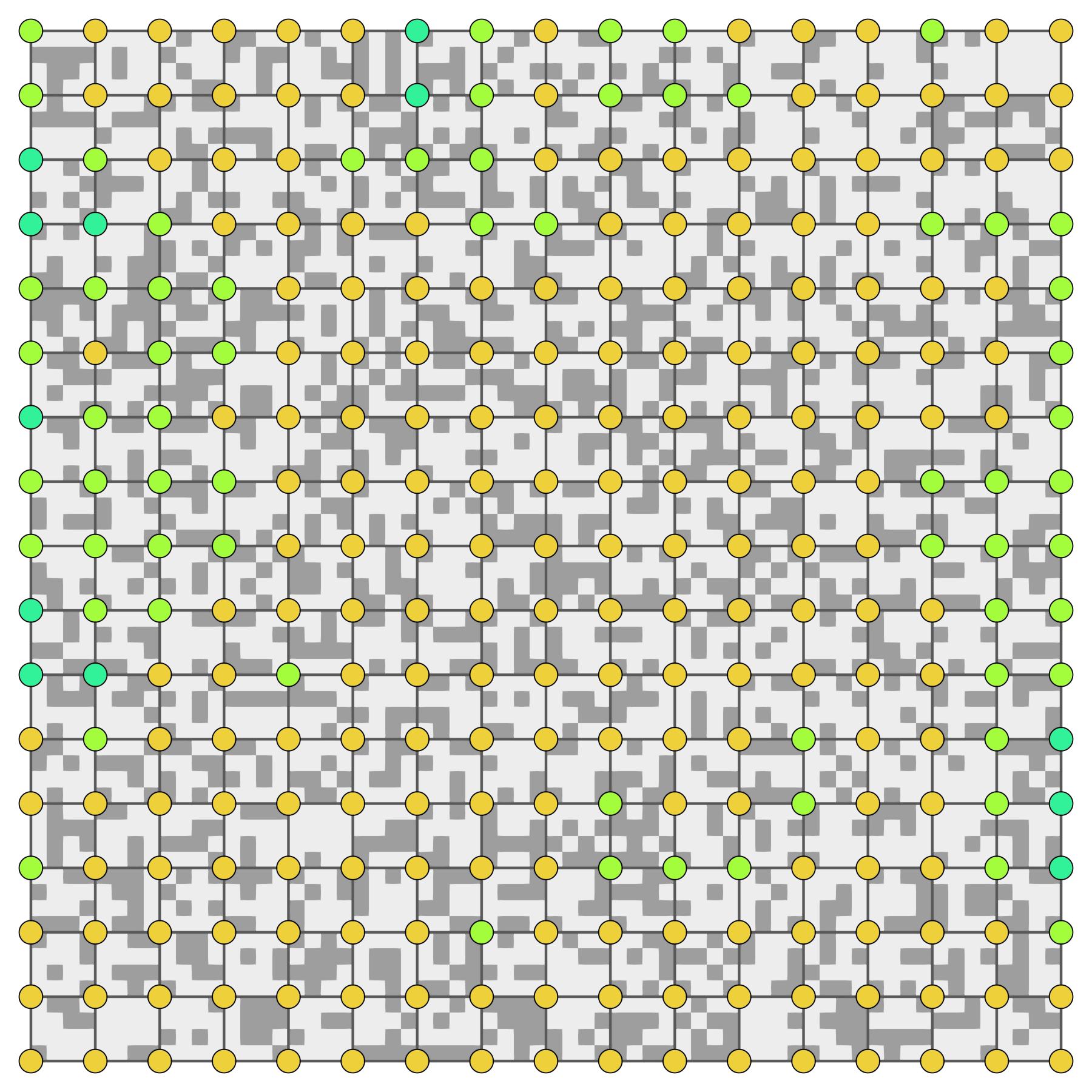}\\[2mm]
\curvefig{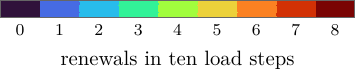}
\caption{Unit square, contrast 10, $\Nc=16$, $\ell=2$.
Top: microstructure with the stiff phase in dark gray and the coarse mesh for the five feature sizes.
Bottom: number of renewals of each vertex patch in ten load steps.
For coarse features, the renewals concentrate at the phase interfaces, and patches in the interior of a phase are not renewed.
For fine features, every patch contains interfaces and the renewals are distributed uniformly.}
\label{fig:e1reanchor}
\end{figure}

Figure~\ref{fig:e1reanchor} shows where the anchors are renewed.
The mean number of renewals per patch in ten load steps grows from 1.8 for $\varepsilon/H=4$ to 4.7 for $\varepsilon/H=1/4$.
For coarse features, the renewals are located at the phase interfaces and in the gaps between stiff blocks, while 35 of the 289 patches are never renewed.
This behavior is a result of the definition of the indicator.
A patch which lies in the interior of one phase has no fine-scale fluctuation, hence its tangent plane is exact, independent of the strain.
The saving of the adaptive variant therefore depends on the microstructure and on the load.
It is largest if the nonlinearity or the heterogeneity is localized, and it is bounded by the tangent-plane variant from above.

\subsubsection{Sparsity of the Coarse Problem}
\label{sec:sparsity}

\begin{figure}[tbp]
\centering
\curvefigw{\textwidth}{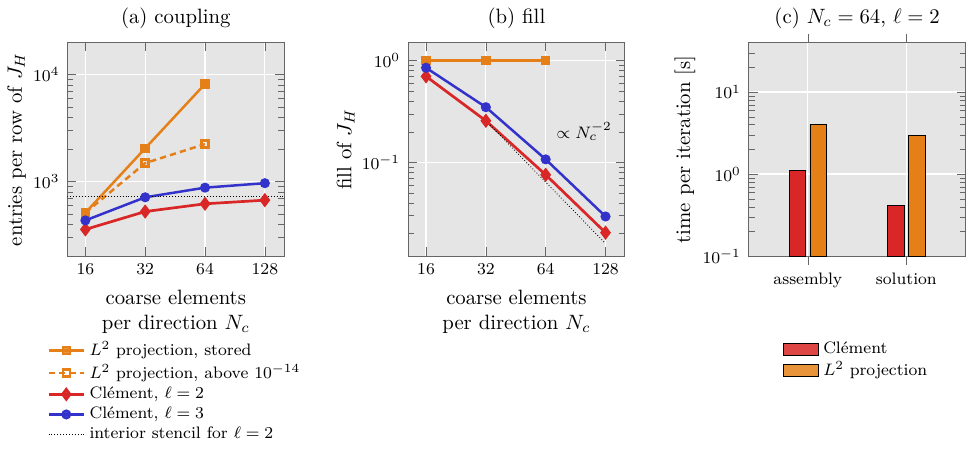}
\caption{Coarse matrix $J_H$ for the Cl\'ement-type operator and the $L^2$ projection.
(a) Stored entries per row, which approach the interior stencil for the Cl\'ement-type operator and grow with the number of coarse degrees of freedom for the $L^2$ projection.
(b) Fill of the matrix, which decays with $\Nc^{-2}$ for the Cl\'ement-type operator.
(c) Assembly and solution time per coarse iteration for $\Nc=64$ and $\ell=2$ with 48 threads.}
\label{fig:e1sparsity}
\end{figure}

\begin{figure}[tbp]
\centering
\curvefig{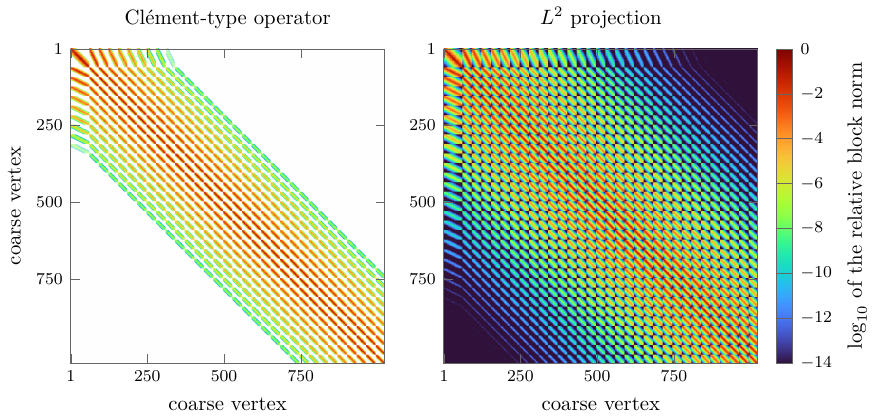}
\caption{Magnitude of the vertex blocks of $J_H$ relative to the largest block for $\Nc=32$ and $\ell=2$.
The Cl\'ement-type operator yields a banded structure with 26\,\% of the blocks, while the $L^2$ projection fills all blocks, 75\,\% of them above $10^{-14}$, with entries which decay exponentially but do not vanish.}
\label{fig:e1spy}
\end{figure}

Figure~\ref{fig:e1sparsity} and Figure~\ref{fig:e1spy} quantify the effect of the Cl\'ement-type operator on the coarse problem.
With the $L^2$ projection, $J_H$ is stored as a dense matrix.
Its entries decay with the distance of the coarse vertices, however, at $\Nc=64$ there are still 2242 entries per row above $10^{-14}$ times the largest entry.
With the Cl\'ement-type operator, the number of stored entries per row approaches the interior stencil of 722 entries for $\ell=2$, and the fill decreases from 70\,\% at $\Nc=16$ over 26 and 7.6\,\% to 2.0\,\% at $\Nc=128$.
For $\Nc=64$ and $\ell=2$, the memory of $J_H$ is reduced from 571 to 84\,MB and that of the projected patch tangents from 610 to 77\,MB.
The assembly time per coarse iteration is reduced from 4.0 to 1.11\,s and the solution time from 2.9 to 0.41\,s.
At the same time the error of the Cl\'ement-type operator is the smaller one, see Figure~\ref{fig:e1lconv}.
The computation with $\Nc=128$, i.e.,~32\,766 coarse degrees of freedom on a fine mesh of $256^2$ elements, stores a coarse matrix of 357\,MB with the Cl\'ement-type operator.
With the $L^2$ projection, the dense coarse matrix alone would require 8.6\,GB, and this computation was not carried out.
The sparse coarse problem is thus regained without a loss of accuracy, and the advantage grows with the number of coarse degrees of freedom.
It is noteworthy, that for small coarse meshes the band covers most of the matrix, such that the gain is only structural there.

\subsection{Three-Dimensional Cook's Membrane}
\label{sec:cook}

\begin{figure}[tbp]
\centering
\sketchfig{0.5\textwidth}{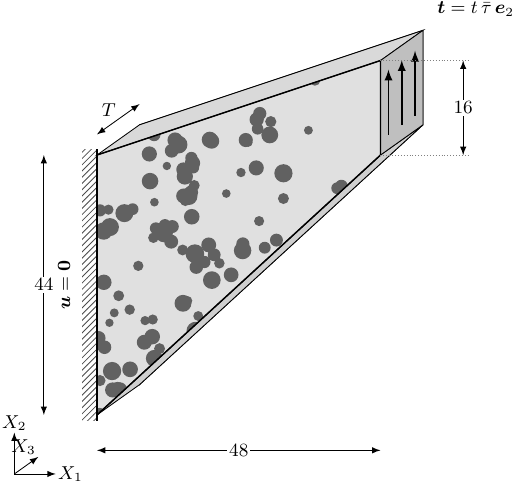}
\caption{Three-dimensional Cook's membrane with thickness $T=8.0$, clamped at the left face and loaded by a shear traction of fixed direction at the right face.
The stiff spherical inclusions are distributed randomly with the number of inclusions per volume decreasing toward the loaded face.
This example allows to compare the proposed method with a DNS that requires an acceptable effort.
The real advantages of the proposed approach become apparent when there is a more finely distributed heterogeneity requiring a much finer mesh such that the DNS becomes infeasible.}
\label{fig:e2bvp}
\end{figure}

The second example is a three-dimensional version of the membrane of \citet{Coo:1974:itf}, see Figure~\ref{fig:e2bvp}.
The tapered panel is clamped at the left face ($X_1=0.0$) and loaded at the right face ($X_1=48.0$) with the traction $\bt = t\,\bar\tau\,\be_2$; $\bar\tau=0.1$ by increasing $t$ from 0.0 to 1.0 in ten load steps.
The soft matrix with $E=1.0$ contains 76 stiff spherical inclusions with $E=10.0$, which do not overlap and whose radii between $1.5$ and $2.3$ follow a log-normal distribution.
The inclusions occupy 15\,\% of the volume, and their number density decreases linearly to a quarter from the clamped to the loaded face.
The microstructure is therefore neither periodic nor statistically homogeneous, and, with a thickness of $T=8.0$, only about two inclusions fit across the panel thickness.
Both phases have $\nu=0.3$ and are described by a polyconvex compressible Gent energy \cite{Gen:1996:ncr},
\eb
\label{eq:gent}
W(\bF) = -\frac{\mu\,J_m}{2}\,\ln\!\Big(1 - \frac{\tr[\bF^{T}\bF] - 3}{J_m}\Big) - \mu\,\ln J + \frac{\lambda}{4}\,\big(J^2 - 1 - 2\ln J\big) \, ,
\ee
with the locking parameter $J_m=1$, such that the stiffening is active in the range of the applied load.
As a second material, we consider a compressible Mooney--Rivlin energy of the type of \citet{CiaGey:1982:lce},
\eb
\label{eq:mooneyrivlin}
W(\bF) = c_1\,\big(\tr[\bF^{T}\bF] - 3\big) + c_2\,\big(\tr[(\cof\bF)^{T}\cof\bF] - 3\big) - 2\,(c_1 + 2c_2)\,\ln J + \frac{\kappa}{4}\,\big(J^2 - 1 - 2\ln J\big) \, ,
\ee
with $c_1 = c_2 = \mu/4$ and $\kappa = \lambda - \mu$, such that it has the same linearized properties in the reference configuration, i.e. small-strain parameters $\mu$ and $\lambda$, as~\eqref{eq:gent} and it is stress free in the reference configuration.
It is polyconvex, since it is a sum of convex functions of $\bF$, $\cof\bF$, and $J$ for $\kappa\geq 0$, which holds for $\nu=0.3$.
The coarse mesh consists of $16\times 16\times 4$ hexahedra with 4335 degrees of freedom and 1445 vertex patches, and the fine mesh of $64\times 64\times 16$ hexahedra with 215\,475 degrees of freedom.
We use $\ell=2$.
In addition to the baseline with fine-scale integration, we report a coarse finite element solution with the volume average of the elastic moduli in each coarse element.

\subsubsection{Rotation of the Anchors}

\begin{figure}[tbp]
\centering
\curvefigw{\textwidth}{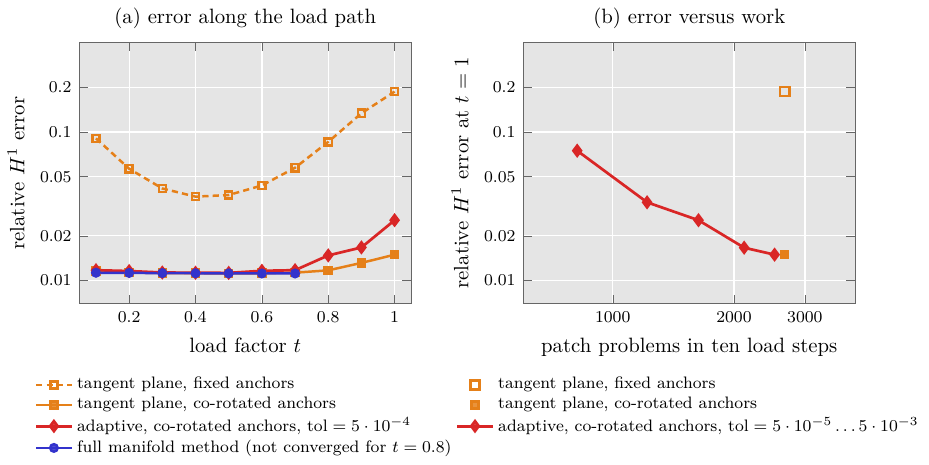}
\caption{Cook's membrane on a coarse mesh of $8\times 8\times 2$ elements, Gent material.
(a) Relative $H^1$ error along the load path.
With fixed anchors, the error of the tangent-plane variant grows to 19\,\%, while the co-rotated anchors keep it at the level of the full manifold method, whose coarse iteration does not converge in the eighth load step due to the different solver strategy.
(b) Error at the final load versus the number of patch problems.}
\label{fig:corot}
\end{figure}

We first study the influence of the co-rotated anchors of Section~\ref{sec:corotation} on a coarser discretization with $8\times 8\times 2$ coarse elements, where the full manifold method is affordable as a reference.
Figure~\ref{fig:corot}(a) shows that the full manifold method has an error of 1.1\,\% in the first seven load steps.
Its coarse iteration, however, requires a growing number of iterations, namely 6 in the first and 27 in the seventh load step, and does not converge within 30 iterations in the eighth one, which results from the different solver strategy.
With fixed anchors, the error of the tangent-plane variant is at least 3.7\,\% and grows to 19\,\% at the final load.
This is due to the objectivity defect of the tangent plane, since the tip of the membrane rotates considerably.
With co-rotated anchors, the tangent-plane variant has an error of 1.1 to 1.5\,\% along the whole load path with 2673 patch problems and five to six coarse iterations per load step, compared to 25\,515 patch problems of the full manifold method up to its failure.
The defect which is introduced by the co-rotation of the patches at the loaded face is thus negligible compared to the tangent-plane error of a fixed anchor.
The adaptive variant with $\tol=5\cdot 10^{-4}$ deviates by at most 4\,\% from the tangent-plane variant up to $t=0.7$ and reaches an error of 2.5\,\% at the final load with 1633 patch problems.
Figure~\ref{fig:corot}(b) shows that the error at the final load decreases monotonically with the tolerance, and that the error of the tangent-plane variant is recovered for $\tol=5\cdot 10^{-5}$ with 2523 patch problems.

\subsubsection{Results on the Target Discretization}

\begin{figure}[tbp]
\centering
\curvefigw{\textwidth}{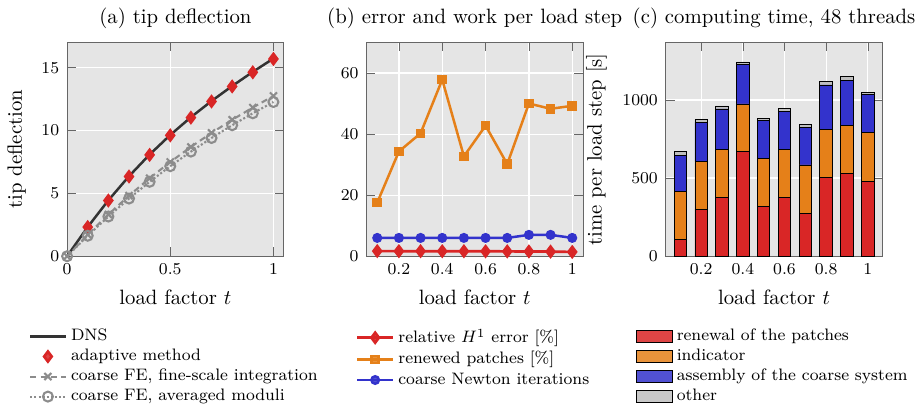}
\caption{Cook's membrane, Gent material, coarse mesh $16\times 16\times 4$, $\ell=2$.
(a) Tip deflection versus load factor for the DNS, the adaptive method, and the two coarse finite element baselines.
(b) Relative $H^1$ error, fraction of renewed patches, and number of coarse Newton iterations per load step.
(c) Split of the computing time per load step with 48 threads.}
\label{fig:e2target}
\end{figure}

Figure~\ref{fig:e2target}(a) shows the tip deflection versus the load factor.
The tip deflection is the displacement component $u_2$ in the load direction, averaged over the thickness at the mid-height $(X_1,X_2)=(48,52)$ of the loaded face.
The adaptive method follows the DNS along the whole load path and deviates by $-0.23$\,\% at the final load, where the deflection is $15.694$ compared to $15.730$.
The coarse finite element baselines are too stiff by 18.9\,\% with fine-scale integration and by 22.0\,\% with averaged moduli.
The relative $H^1$ error of the adaptive method decreases from 1.68\,\% in the first to 1.40\,\% in the last load step, the relative $L^2$ error is between 0.24 and 0.34\,\%, and the error in the stress between 11.7 and 13.1\,\%.
For the Mooney--Rivlin material, the corresponding numbers are 1.50 to 1.57\,\% in the $H^1$ seminorm, 8.9 to 9.1\,\% in the stress, and $-0.22$\,\% in the tip deflection, with baselines which are too stiff by 20.0 and 23.1\,\%.
All load steps of both computations converged with six to seven and five to six coarse iterations per load step, respectively.

\begin{figure}[tbp]
\centering
\setlength{\rowhA}{0.265\textwidth}
\fieldfig{height=\rowhA}{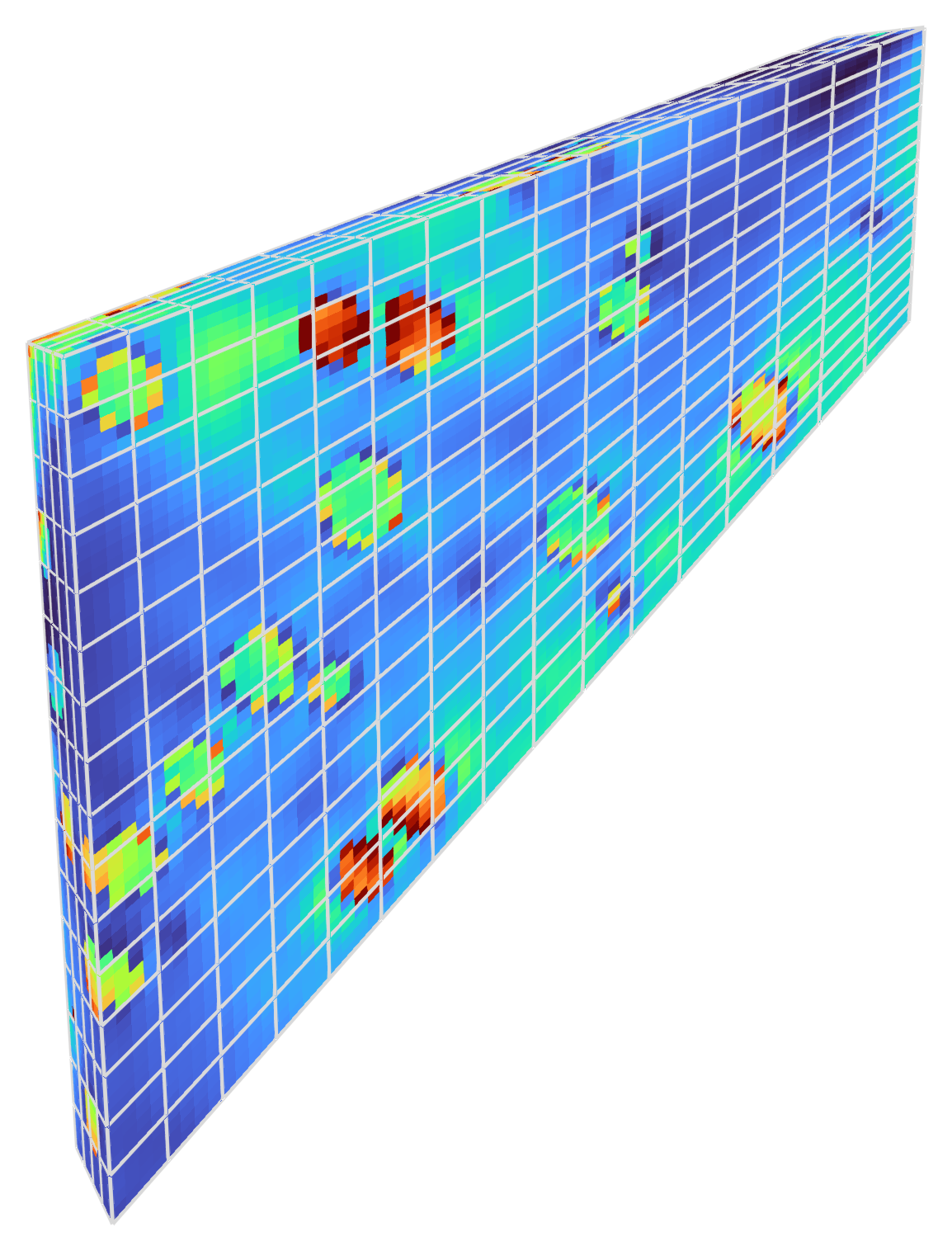}\hfill
\fieldfig{height=\rowhA}{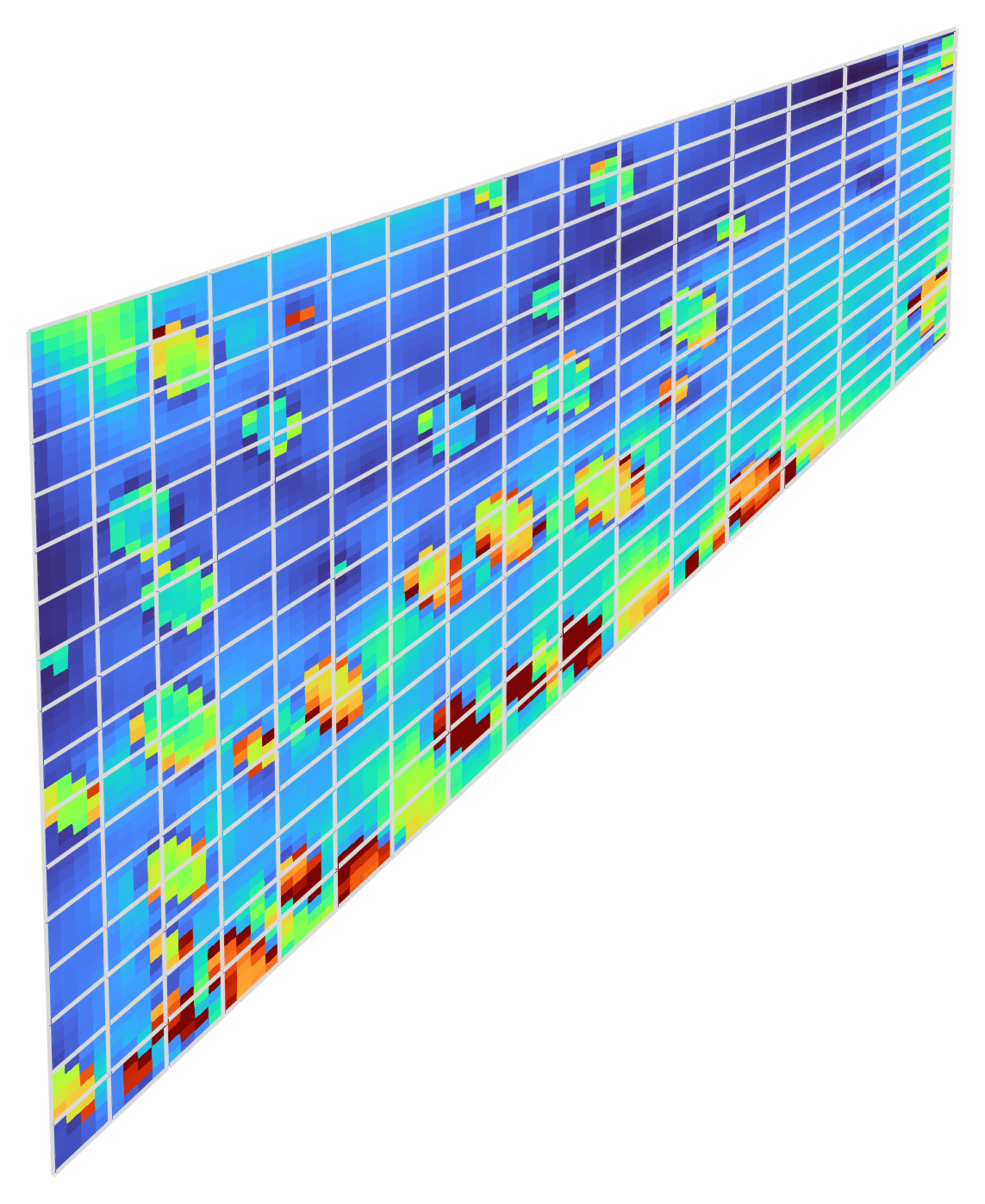}\hfill
\fieldfig{height=\rowhA}{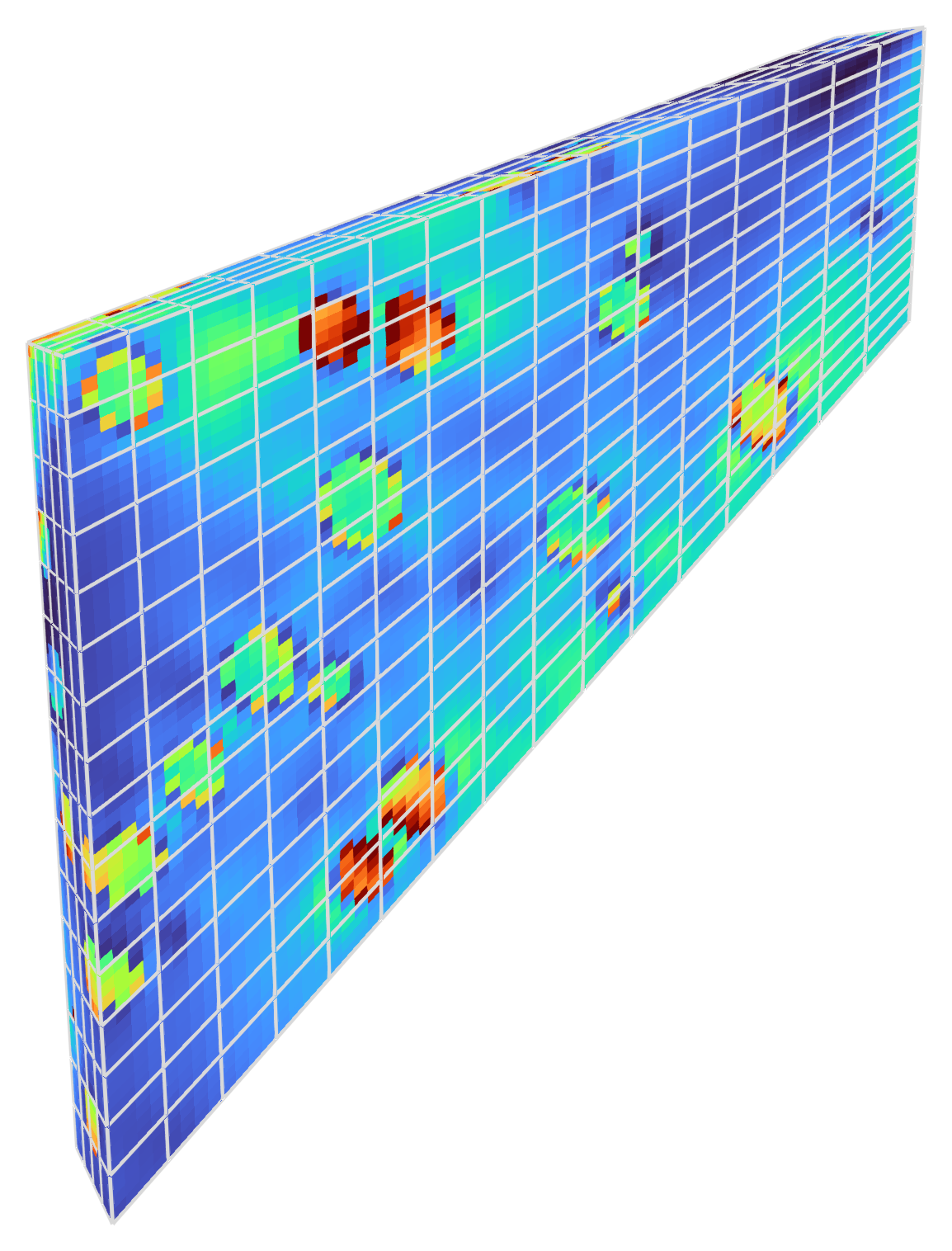}\hfill
\fieldfig{height=\rowhA}{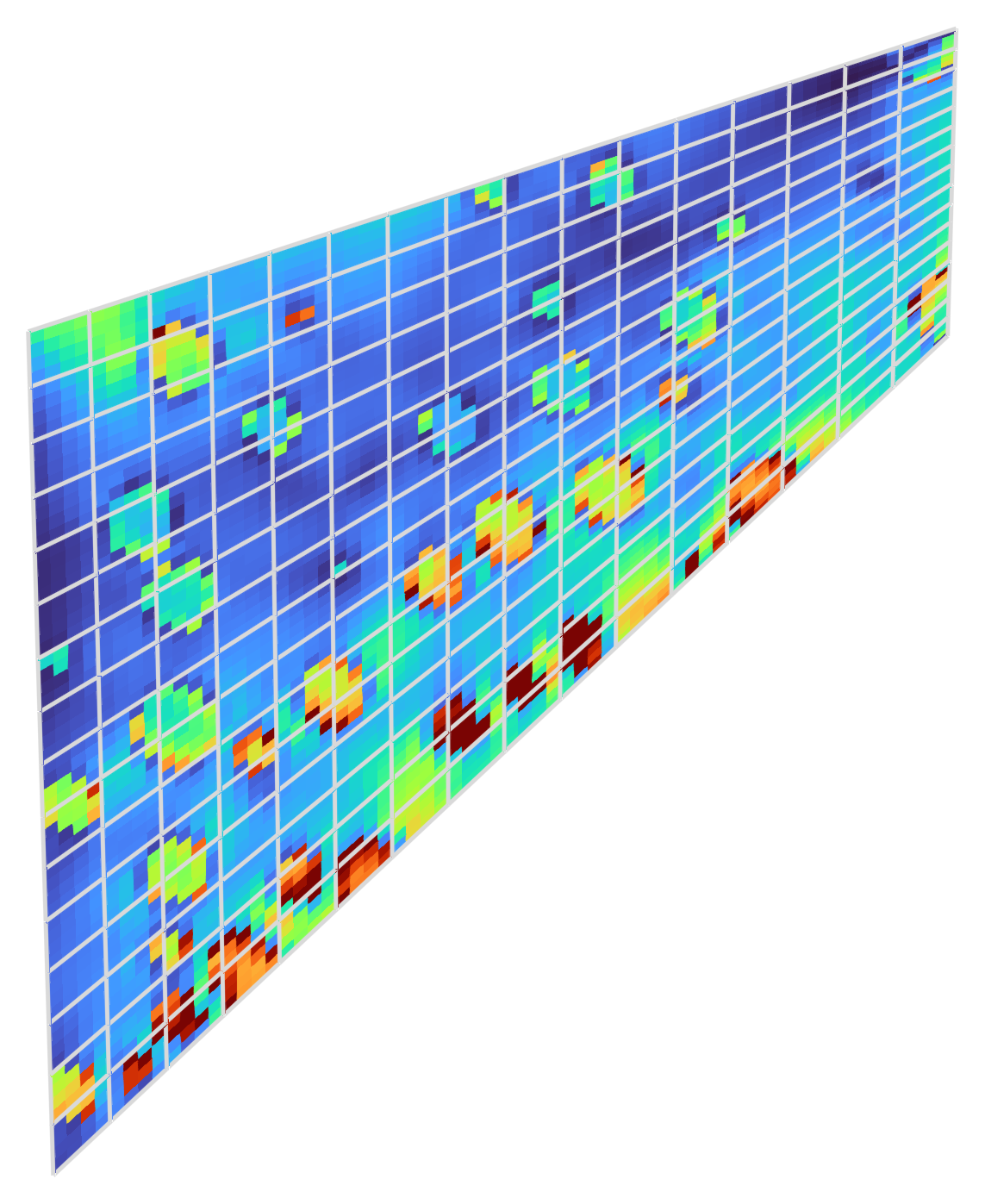}\hfill
\raisebox{0.1\rowhA}{\curvefig{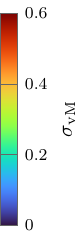}}
\caption{Cook's membrane, Gent material, final load: von Mises stress of the adaptive method on the surface and in the mid-plane (left pair) and of the DNS (right pair), with the coarse mesh in gray.
The stress in and around the inclusions is reproduced by the reconstruction, although the inclusions are not resolved by the coarse mesh.}
\label{fig:e2vm}
\end{figure}

The von Mises stress in Figure~\ref{fig:e2vm} illustrates that the reconstruction contains the complete fine-scale field.
The stress peaks in the stiff inclusions and the unloaded regions between them agree well with the DNS, even though each coarse element contains $4^3$ fine elements and an inclusion extends over several coarse elements.

\begin{figure}[tbp]
\centering
\setlength{\rowhA}{0.5\textwidth}
\fieldfig{height=\rowhA}{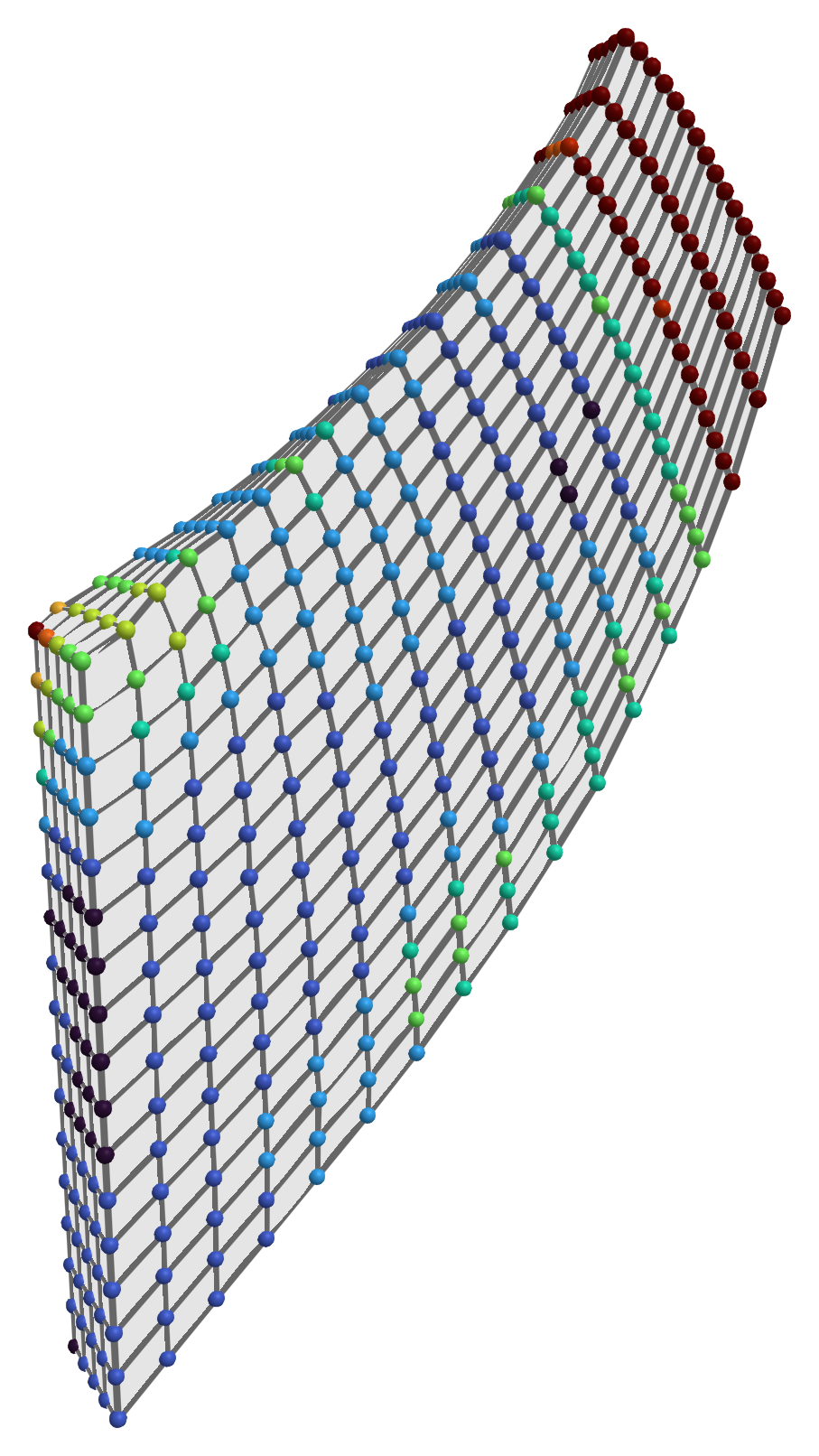}\hspace{5mm}
\fieldfig{height=\rowhA}{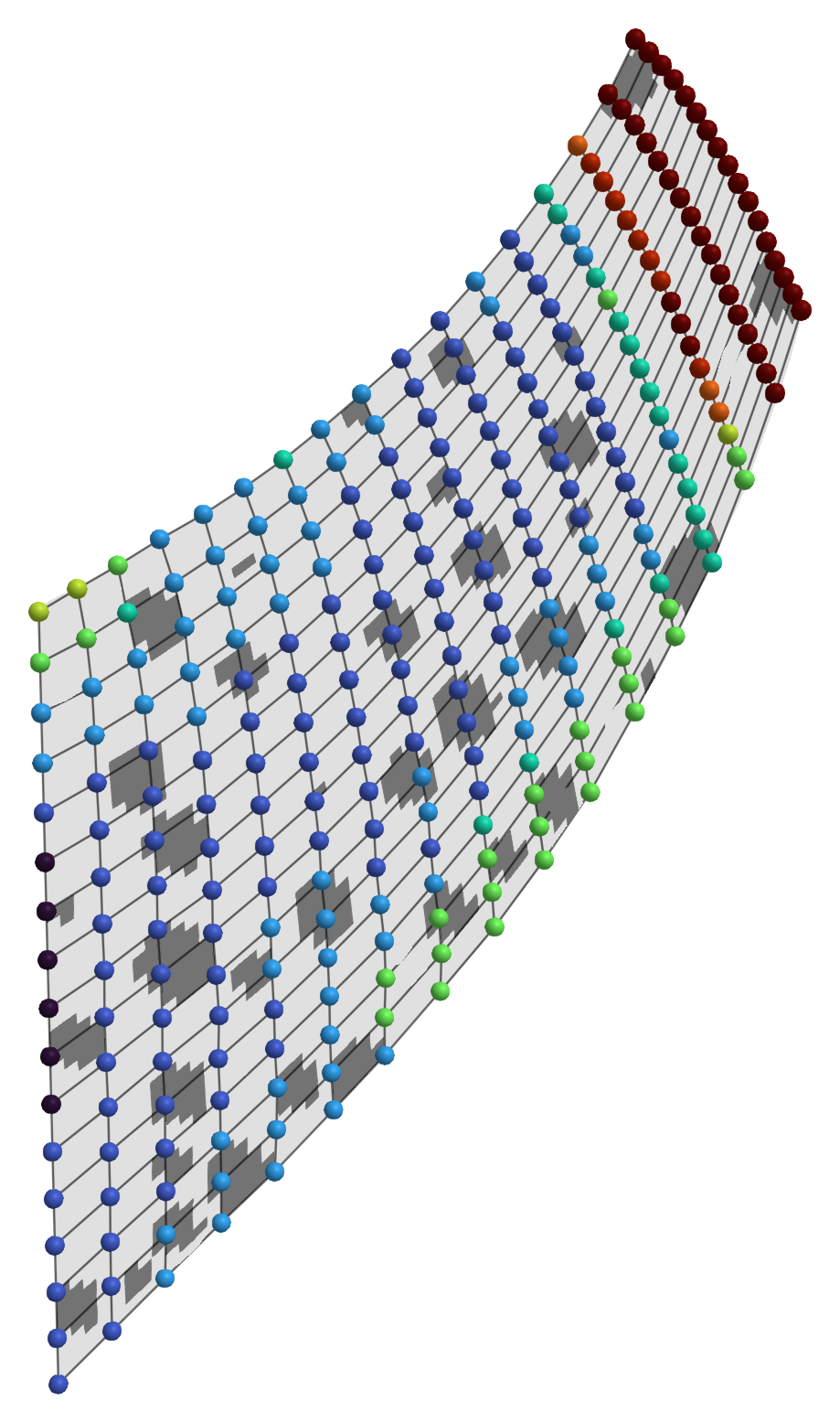}\hspace{5mm}
\raisebox{0.15\rowhA}{\curvefig{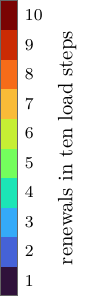}}
\caption{Cook's membrane, Gent material: number of renewals of each vertex patch in ten load steps on the surface of the coarse mesh (left) and in the mid-plane together with the inclusions (right), shown in the deformed configuration at the final load without magnification.
The patches at the loaded face are renewed in almost every load step.}
\label{fig:e2reanchor}
\end{figure}

Between 18 and 58\,\% of the patches are renewed per load step, see Figure~\ref{fig:e2target}(b), which amounts to 7273 patch problems compared to 15\,895 for the tangent-plane variant.
The saving is smaller than in the first example, which can be explained by
Figure~\ref{fig:e2reanchor}.
The 340 patches at the loaded face are renewed 8.35 times on average, compared to 2.7 times for the remaining patches, and cause 49\,\% of all renewals.
This is not driven by the strain.
The traction enters the patch problems~\eqref{eq:patchproblem}, but its increment is not part of the tangent plane~\eqref{eq:tangentplane}.
On the coarser discretization, a tolerance of $1.5\cdot 10^{-4}$ is required for an error within 12\,\% of the tangent-plane variant in every load step, and the adaptive variant then saves only 21\,\% of the patch problems, see Figure~\ref{fig:corot}(b).
A structural problem in which the whole body deforms nonlinearly thus leaves less room for adaptivity than a problem with localized nonlinearity.

\subsubsection{Computing Time and Memory}

All times were measured with 48 threads on one node of the RUB Elysium cluster with two processors of the type AMD EPYC 9254.
The adaptive method required 10\,261\,s for the ten load steps and a peak memory of 60.5\,GB.
The DNS with a sparse Cholesky factorization required 354\,s and 17.9\,GB, and with a conjugate gradient method preconditioned by algebraic multigrid 1199\,s and 6.8\,GB.
The split in Figure~\ref{fig:e2target}(c) shows that the time is distributed over the renewal of the patches with 41\,\%, the indicator with 32\,\%, and the assembly of the coarse system with 26\,\%.
In this computation, the coarse system is assembled in every iteration.
With the iterative coarse solver of Section~\ref{sec:coarsesolver}, the time of the coarse assembly is reduced from 2533 to 471\,s and the total time to 8270\,s.
On a single node and on this problem size, the method is therefore slower than the DNS.
This is mainly a result of the patch size relative to the domain.
With $\ell=2$ and a coarse mesh of $16\times 16\times 4$ elements, a patch covers up to $6\times 6\times 4$ coarse elements, i.e.,~14\,\% of the body, and each fine element is contained in many overlapping patches.\\
Note that the patch problems are independent of each other and of the size of the body resulting in costs, that grow linearly with the number of fine-scale degrees of freedom, and giving access to straightforward parallelization, while the cost of the direct solver of the DNS grows superlinearly.
This is exploited in the following section, where the patch problems of a larger problem are distributed over several nodes.

\subsection{Scaling with the Problem Size}
\label{sec:scaling}

In order to assess the method on a larger problem, the fine and the coarse mesh of the Cook's membrane of Section~\ref{sec:cook} are refined by a factor of $2$ in each direction.
The coarse mesh then consists of $32\times 32\times 8$ hexahedra with 29\,403 degrees of freedom and 9801 vertex patches, and the fine mesh of $128\times 128\times 32$ hexahedra with 1\,647\,459 degrees of freedom, i.e.,~7.6 times as many as in Section~\ref{sec:cook}.
The radii of the inclusions are scaled by $1/2$, such that the inclusions are resolved by the same number of fine elements and occupy again 15\,\% of the volume with 597 spheres.
The Gent material, the load, $\ell=2$, and $\tol=5\cdot 10^{-4}$ are the same as before.

Since the patch problems are independent of each other, the renewal and the indicator sweeps are distributed over several nodes by MPI.
Each process holds the anchors of its patches and solves its share with six threads, while one process assembles and solves the coarse problem and evaluates the fine-scale residual.
All runs were carried out on nodes with two processors of the type AMD EPYC 9254 and 48 cores, as in Section~\ref{sec:cook}, with eight processes per node.
The result does not depend on the number of processes up to round-off, i.e.,~the fine-scale displacements of all runs differ by less than $10^{-13}$ at a maximum of 16.5, and the same patches are renewed in every load step.

\begin{figure}[tbp]
\centering
\curvefigw{\textwidth}{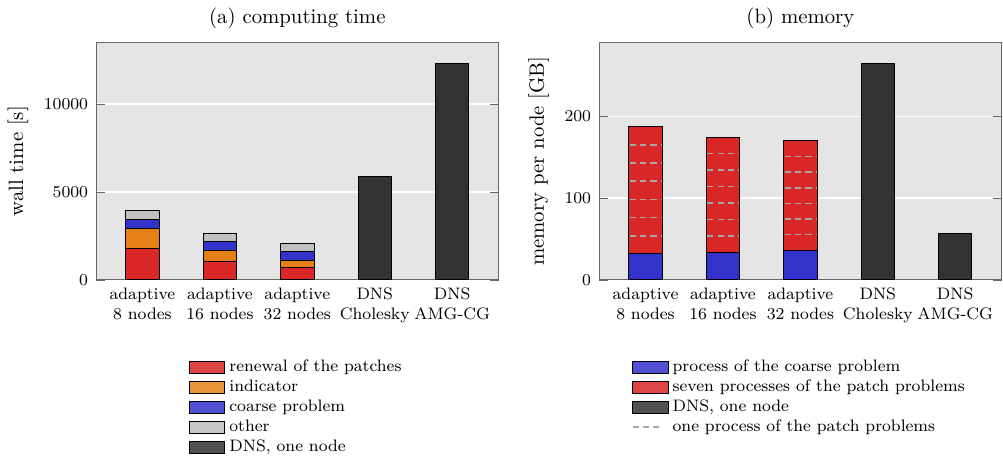}
\caption{Cook's membrane with $32\times 32\times 8$ coarse elements and 1\,647\,459 fine-scale degrees of freedom.
(a) Wall time of the initial patch solution and the ten load steps of the adaptive method on 8, 16, and 32 nodes with eight processes each, split into its parts, and of the DNS, which was computed on one node of the same type.
(b) Peak memory per node, for the adaptive method on the node which holds the process of the coarse problem, where the seven processes of the patch problems enter with their mean and are separated by the dashed lines.}
\label{fig:scaling}
\end{figure}

The load steps converge with five to six coarse iterations, and with seven and eight iterations in the last two load steps.
Between 9 and 38\,\% of the patches are renewed per load step, which amounts to 36\,115 patch problems including the initial ones, compared to 107\,811 for the tangent-plane variant.
The tip deflection at the final load is $15.752$ compared to $15.782$ of the DNS, i.e.,~it deviates by $-0.19$\,\%, which is in the range of the $-0.23$\,\% of Section~\ref{sec:cook}.

Figure~\ref{fig:scaling} summarizes the computing times.
On eight nodes with 64 processes, the method requires 3943\,s, and on 32 nodes with 256 processes 2070\,s, in addition to a setup of 23\,s which does not depend on the number of processes.
With 64 processes, 45\,\% of the time is spent in the renewal of the patches, 29\,\% in the indicator, and 13\,\% in the assembly and the solution of the coarse problem.
The parallel efficiency decreases to 74\,\% with 128 and to 48\,\% with 256 processes for two reasons.
First, the coarse problem and the fine-scale residual are not distributed and require between 80 and 120\,s per load step for all numbers of processes, which is almost half of a load step with 256 processes.
Second, only the renewed patches are solved in the renewal sweep, i.e.,~900 to 3751 patches, such that with 256 processes only a few patches of different size are assigned to each process, and a sweep cannot be shorter than its largest patch problem.
The first renewal sweep with 900 patches, for instance, requires 30, 26, and 25\,s with 64, 128, and 256 processes, respectively.
Accordingly, the fraction of the renewal sweeps in which the processes solve patch problems decreases from 72\,\% with 64 to 55\,\% with 256 processes.

The DNS with the sparse Cholesky factorization requires 5904\,s and 265\,GB on one node, and the conjugate gradient method preconditioned by algebraic multigrid 12\,311\,s and 57\,GB.
On this problem size, the adaptive method outperforms the DNS in terms of the time to solution as soon as its patch problems are distributed over several nodes.
With eight nodes, it requires 3943\,s compared to 5904\,s of the Cholesky DNS, and with 32 nodes 2070\,s, i.e.,~it is 2.9 times faster than the Cholesky DNS and 5.9 times faster than the DNS with algebraic multigrid.
In terms of node hours, the DNS remains the cheaper computation, with 1.6 node hours compared to 8.8 to 18.4 node hours of the adaptive method.
The shorter time to solution results from the combination of the adaptive renewal, which reduces the number of patch problems to 33\,\% of those of the tangent-plane variant, and the parallelization of the remaining patch problems, which are independent of each other.
The factorization of the DNS, in contrast, is carried out on a single node, and compared to the problem of Section~\ref{sec:cook}, on the same node, its time increases by a factor of 16.7 and its memory by a factor of 14.8, while the number of degrees of freedom increases by a factor of 7.6.
The patch problems of the method, on the other hand, keep their size when the body grows.
The process which solves the coarse problem requires 32 to 36\,GB and each of the other processes 18 to 24\,GB, i.e.,~about 180\,GB per node, whereas the Cholesky DNS requires 265\,GB on its single node, which a further refinement would exceed.
Hence, the advantage of the method can be expected to grow with the problem size.

%% file: sec_07.tex
\section{Conclusion}
\label{sec:conclusion}

In this work, we presented a manifold Localized Orthogonal Decomposition for finite-strain hyperelasticity of heterogeneous materials.
First, the tangent-space multiscale manifold method was formulated for polyconvex energies, where the fine-scale displacement is a nonlinear reconstruction of a coarse finite element state from nonlinear problems on vertex patches.
The method without localization reproduces the fine-scale solution, is objective, and its Gauss--Newton matrix is the Schur complement of the fine-scale tangent.
After this, the reconstruction was replaced by its tangent plane at anchor states, which are rotated with the coarse deformation, and an error indicator was introduced which renews the anchor of each patch individually.
Furthermore, the $L^2$ projection of the original method was replaced by a Cl\'ement-type quasi-interpolation with the same kernel.
The method was then tested for a unit square with random and graded pixel microstructures and for a three-dimensional Cook's membrane with spherical inclusions.
The error decays exponentially with the number of patch layers for stiffness contrasts of 10 and 100, and no deterioration was observed for graded microstructures or for feature sizes close to the coarse mesh size, where neither scale separation nor periodicity holds.
The adaptive variant reached the accuracy of the full manifold method with 9 to 16\,\% of its nonlinear patch problems in two dimensions and converged in cases where the full method failed.
The Cl\'ement-type quasi-interpolation regained a sparse coarse system, whose fill decays with the coarse mesh size, at an accuracy which was never below that of the $L^2$ projection.\\
On a single node and for the numerical experiments considered here, the method turned out to be slower than a DNS with a sparse direct solver, and the saving of the adaptive variant was found smaller if the whole body deforms nonlinearly.
However, remember that the considered examples still include a limited intensity of heterogeneity, which was chosen on purpose to allow for the reference calculations using DNS.
In problems, where the fine-scale degrees of freedom needed to resolve a more intense heterogeneity grow, the real advantages of the method become apparent.
This is due to the fact that the costs of the DNS would then grow superlinearly while,  in the proposed adaptive manifold LOD approach, the
patch problems are independent of each other and keep their size when the body or the heterogeneity grows.
Distributed over several nodes, the adaptive variant therefore outperformed the DNS already for a moderate problem with 1.6 million fine-scale degrees of freedom, with a time to solution which was 2.9 times shorter than that of a sparse Cholesky factorization and 5.9 times shorter than that of an algebraic multigrid solver, and with less memory per node than the Cholesky DNS.
The method is thus particularly suited for problems whose size exceeds what a DNS can handle on a single node.

%% file: sec_appendix.tex
\appendix
\numberwithin{equation}{section}

\section{Closed Form of the Coarse Matrix of the Ideal Reconstruction}
\label{app:schur}

This appendix derives the closed form~\eqref{eq:schur} of the matrix~\eqref{eq:gaussnewton} of the ideal reconstruction with the blocks $K_{HH}$, $K_{H\mathrm{f}}$, $K_{\mathrm{f}H}$, and $K_{\mathrm{ff}}$ of the fine-scale tangent introduced in Section~\ref{sec:coarse}.
Let $D\buf$ also denote the matrix of the derivative of the correction, whose columns are the fine-scale responses to the coarse basis functions of $V_{H,0}$.
In this notation, the tangent problem~\eqref{eq:idealtangent} reads
\eb
\label{eq:blocktangent}
K_{\mathrm{f}H} + K_{\mathrm{ff}}\,D\buf = \bzero \, , \qquad\text{i.e.}\qquad D\buf = -K_{\mathrm{ff}}^{-1}\,K_{\mathrm{f}H} \, .
\ee
Both arguments of~\eqref{eq:gaussnewton}, $D\Mrec(\bu_H)[\delta\bu_H]$ and $D\Mrec(\bu_H)[\Delta\bu_H]$, are the sum of a coarse and a fine-scale function, e.g.,~$D\Mrec(\bu_H)[\Delta\bu_H] = \Delta\bu_H + D\buf(\bu_H)[\Delta\bu_H]$.
Since the tangent is bilinear, \eqref{eq:gaussnewton} splits into four terms,
\ebn
K\big(\delta\bu_H,\Delta\bu_H\big) + K\big(\delta\bu_H,D\buf[\Delta\bu_H]\big) + K\big(D\buf[\delta\bu_H],\Delta\bu_H\big) + K\big(D\buf[\delta\bu_H],D\buf[\Delta\bu_H]\big) \, ,
\een
where the state $\Mrec(\bu_H)$ is omitted.
Each term is one block of the tangent, in which a coarse argument enters unchanged and a fine-scale argument contributes the matrix $D\buf$, transposed from the left for the test function $\delta\bu_H$ in the first argument and from the right for the trial function $\Delta\bu_H$ in the second one.
In this order, the four terms yield
\eb
\label{eq:schurderivation}
\begin{aligned}
J_H &= K_{HH} + K_{H\mathrm{f}}\,D\buf + D\buf^{T}K_{\mathrm{f}H} + D\buf^{T}K_{\mathrm{ff}}\,D\buf \\
    &= K_{HH} + K_{H\mathrm{f}}\,D\buf + D\buf^{T}\big(K_{\mathrm{f}H} + K_{\mathrm{ff}}\,D\buf\big) \\
    &= K_{HH} - K_{H\mathrm{f}}\,K_{\mathrm{ff}}^{-1}\,K_{\mathrm{f}H} \, .
\end{aligned}
\ee
The two terms with a fine-scale test function cancel by the first form of~\eqref{eq:blocktangent}, which is the orthogonality of the tangent directions to $\Vf$ in~\eqref{eq:tangentspace}, and the second form of~\eqref{eq:blocktangent} is inserted into the remaining term.

\section{Derivatives of the Co-Rotated Patch Correction}
\label{app:corotation}

This appendix derives the first and the second derivative of the co-rotated patch correction~\eqref{eq:corotated} with respect to the coarse state, which enter the derivative~\eqref{eq:corotatedderivative} of the reconstruction and the coarse matrix~\eqref{eq:corotatedhessian} in Section~\ref{sec:corotation}.
We first derive the variation of the rotation of one patch.
The best-fit rotation of Section~\ref{sec:corotation} is the solution of the least-squares problem
\eb
\label{eq:bestfit}
\bQ_i = \operatorname*{arg\,min}_{\bQ\in SO(d)}\; \sum_{p} \big| (\bx_{p}-\bc) - \bQ\,(\bx_{p}^{a}-\bc^{a}) \big|^2 \, ,
\ee
where the sum runs over the coarse vertices of the patch $\patch$ and $SO(d)$ denotes the rotations.
Since a rotation preserves the length of a vector, expanding the square shows that only the mixed term depends on $\bQ$,
\ebn
\sum_{p} \big| (\bx_{p}-\bc) - \bQ\,(\bx_{p}^{a}-\bc^{a}) \big|^2
= \sum_{p} |\bx_{p}-\bc|^2 + \sum_{p} |\bx_{p}^{a}-\bc^{a}|^2 - 2\sum_{p} (\bx_{p}-\bc)\cdot\bQ\,(\bx_{p}^{a}-\bc^{a}) \, .
\een
The admissible variations of a rotation at fixed positions are $\bW\bQ$ with an arbitrary skew-symmetric matrix $\bW$.
With $\ba\cdot(\bW\bb) = \bW:(\ba\otimes\bb)$, the variation of the mixed term at $\bQ = \bQ_i$ in this direction is
\ebn
-2\sum_{p} (\bx_{p}-\bc)\cdot\bW\,\bQ_i\,(\bx_{p}^{a}-\bc^{a}) = -2\,\bW : \bS_i
\een
with the matrix
\eb
\label{eq:fitcondition}
\bS_i = \sum_{p} (\bx_{p}-\bc)\otimes\bQ_i(\bx_{p}^{a}-\bc^{a}) \, ,
\ee
i.e.,~the correlation of the centered current positions with the rotated centered anchor positions.
At the minimum this variation vanishes for every skew-symmetric $\bW$, which is the case if and only if $\bS_i$ is symmetric.
This symmetry is the optimality condition from which the variation of the rotation with respect to the coarse state is obtained.
A variation $\delta\bu_H$ of the coarse state moves the coarse vertices of the current state by $\delta\bx_{p} = \delta\bu_H(\bz_p)$, whereas the anchor positions remain fixed, and thereby changes the best-fit rotation.
Since the varied matrix has to remain a rotation, the variation of $\bQ_i\bQ_i^{T} = \bone$ has to vanish, i.e.
\ebn
\delta\bQ_i\,\bQ_i^{T} + \bQ_i\,\delta\bQ_i^{T} = \mathbf{0} \, .
\een
With $\delta\BOmega_i \defeq \delta\bQ_i\,\bQ_i^{T}$, the second term is $\delta\BOmega_i^{T}$, such that $\delta\BOmega_i$ is skew-symmetric, and multiplication by $\bQ_i$ from the right yields $\delta\bQ_i = \delta\BOmega_i\,\bQ_i$.
The skew-symmetric matrix $\delta\BOmega_i$ is the infinitesimal rotation which is superimposed on $\bQ_i$, and it is the unknown, with three independent components in three dimensions and one in two dimensions.
The matrix~\eqref{eq:fitcondition} is symmetric for every coarse state, hence its variation with respect to the coarse state is symmetric as well.
Each summand of~\eqref{eq:fitcondition} is a dyadic product of two factors, both of which depend on the coarse state: the left factor $\bx_{p}-\bc$ through the current positions, and the right factor $\bQ_i(\bx_{p}^{a}-\bc^{a})$ through the rotation, whereas the anchor positions are fixed.
Their variations are
\ebn
\delta(\bx_{p}-\bc) = \delta\bu_H(\bz_p) - \delta\bc
\qquad\text{and}\qquad
\delta\big[\bQ_i(\bx_{p}^{a}-\bc^{a})\big] = \delta\BOmega_i\,\bQ_i(\bx_{p}^{a}-\bc^{a}) \, ,
\een
where $\delta\bc$ is the variation of the centroid, i.e.,~the mean of $\delta\bu_H(\bz_p)$ over the coarse vertices of the patch.
By the product rule, the variation of $\bS_i$ is the sum of two terms, in each of which one of the two factors is varied,
\ebn
\delta\bS_i = \sum_{p} \delta(\bx_{p}-\bc)\otimes\bQ_i(\bx_{p}^{a}-\bc^{a})
+ \sum_{p} (\bx_{p}-\bc)\otimes\delta\big[\bQ_i(\bx_{p}^{a}-\bc^{a})\big] \, .
\een
In the first term, the variation of the centroid is the same for all vertices and can be taken out of the sum, and the remaining sum vanishes, since the anchor positions are centered,
\ebn
\sum_{p} \big(\delta\bu_H(\bz_p) - \delta\bc\big)\otimes\bQ_i(\bx_{p}^{a}-\bc^{a})
= \bD_i - \delta\bc\otimes\bQ_i\underbrace{\sum_{p}(\bx_{p}^{a}-\bc^{a})}_{=\,\mathbf{0}} = \bD_i
\een
with the abbreviation
\eb
\label{eq:rotationD}
\bD_i \defeq \sum_{p} \delta\bu_H(\bz_p)\otimes\bQ_i(\bx_{p}^{a}-\bc^{a}) \, .
\ee
In the second term, the infinitesimal rotation is taken out of the dyadic product to the right by $\ba\otimes(\bB\bb) = (\ba\otimes\bb)\,\bB^{T}$, and the remaining sum is $\bS_i$ by~\eqref{eq:fitcondition},
\ebn
\sum_{p} (\bx_{p}-\bc)\otimes\delta\BOmega_i\,\bQ_i(\bx_{p}^{a}-\bc^{a})
= \Big[\sum_{p}(\bx_{p}-\bc)\otimes\bQ_i(\bx_{p}^{a}-\bc^{a})\Big]\,\delta\BOmega_i^{T} = \bS_i\,\delta\BOmega_i^{T} = -\bS_i\,\delta\BOmega_i \, ,
\een
where the last step uses that $\delta\BOmega_i$ is skew-symmetric.
Together, the variation of~\eqref{eq:fitcondition} is
\ebn
\delta\bS_i = \bD_i - \bS_i\,\delta\BOmega_i \, .
\een
Transposing with $\bS_i^{T} = \bS_i$ gives $\delta\bS_i^{T} = \bD_i^{T} + \delta\BOmega_i\,\bS_i$, and the condition $\delta\bS_i = \delta\bS_i^{T}$ yields
\eb
\label{eq:rotationvariation}
\delta\BOmega_i\,\bS_i + \bS_i\,\delta\BOmega_i = \bD_i - \bD_i^{T} \, .
\ee
This is a linear system for the $d\,(d-1)/2$ independent entries of $\delta\BOmega_i$, i.e.,~one unknown in two and three unknowns in three dimensions.
It is uniquely solvable if $\bS_i$ is positive definite, which holds for nondegenerate patches sufficiently close to a rigid motion of their anchor configuration. 
Hence, $\delta\BOmega_i$ is a linear function of the displacement variations at the coarse vertices of the patch.

The derivative of the co-rotated patch correction now follows from the second form of~\eqref{eq:corotated}, in which the coarse state enters at three places, namely the leading rotation $\bQ_i$, the rotation $\bQ_i^{T}$ in the argument of the patch tangent, and the current positions $\bx-\bc$.
Their variations are $\delta\bQ_i = \delta\BOmega_i\,\bQ_i$, hence $\delta\bQ_i^{T} = -\bQ_i^{T}\,\delta\BOmega_i$, and $\delta(\bx_{p}-\bc) = \delta\bu_H(\bz_p) - \delta\bc$, whereas the anchor data $\bufi^{a}$, $\bT_i$, and $\bx^{a}-\bc^{a}$ are fixed.
The product rule yields one term for each of the three places,
\ebn
\delta\bufi^{\bQ} = \delta\BOmega_i\,\bQ_i\,\Big[ \bufi^{a} + \bT_i\,\big( \bQ_i^{T}(\bx-\bc) - (\bx^{a}-\bc^{a}) \big) \Big]
- \bQ_i\bT_i\,\bQ_i^{T}\,\delta\BOmega_i\,(\bx-\bc)
+ \bQ_i\bT_i\,\bQ_i^{T}\,(\delta\bu_H - \delta\bc) \, .
\een
In the first term, the factor behind $\delta\BOmega_i$ is the co-rotated patch correction~\eqref{eq:corotated} itself.
In the last term, the variation of the centroid drops out, since the patch problem~\eqref{eq:patchproblem} depends on the coarse state only through its gradient, such that $\bT_i$ vanishes for a constant coarse field.
This results in the derivative~\eqref{eq:corotatedtangent}.

For the second term of the coarse matrix~\eqref{eq:corotatedhessian}, the second derivative of the reconstruction is required.
Since the coarse part of $\calT^{\bQ}$ is linear in $\bu_H$, its second derivative is the blend of the second derivatives of the co-rotated patch corrections~\eqref{eq:corotated}, and the second term of~\eqref{eq:corotatedhessian} reads
\eb
\label{eq:rotationcurvature}
R\big(\calT^{\bQ};\, D^2\calT^{\bQ}[\delta\bu_H,\bv_H]\big) = R\Big(\calT^{\bQ};\, (\mathrm{id} - \calP)\, I_h\Big( \sum_{\bz_i\in\NH} \varphi_i\,D^2\bufi^{\bQ}[\delta\bu_H,\bv_H] \Big)\Big) \, .
\ee
In order to state the second derivative of a patch correction, let $\bar\delta$ denote the variation in the direction $\bv_H$, such that $\bar\delta\bQ_i = \bar\delta\BOmega_i\,\bQ_i$, where $\bar\delta\BOmega_i$ solves~\eqref{eq:rotationvariation} with $\bv_H$ in place of $\delta\bu_H$ in~\eqref{eq:rotationD}, and the corresponding matrix is denoted by $\bar\bD_i$.
We abbreviate the rotated patch tangent by $\bT_i^{\bQ} = \bQ_i\bT_i\bQ_i^{T}$, which annihilates translations as $\bT_i$, such that the variations of the centroid drop out as in~\eqref{eq:corotatedtangent}.
The variation of~\eqref{eq:corotatedtangent} in the direction $\bv_H$ then yields
\eb
\label{eq:corotatedsecond}
\begin{aligned}
D^2\bufi^{\bQ}[\delta\bu_H,\bv_H] &= \BGamma_i\,\bufi^{\bQ} + \bT_i^{\bQ}\,\BGamma_i^{T}(\bx-\bc)
- \bT_i^{\bQ}\big(\delta\BOmega_i\,\bv_H + \bar\delta\BOmega_i\,\delta\bu_H\big) \\
&\quad + \delta\BOmega_i\,\bT_i^{\bQ}\big(\bv_H - \bar\delta\BOmega_i(\bx-\bc)\big)
+ \bar\delta\BOmega_i\,\bT_i^{\bQ}\big(\delta\bu_H - \delta\BOmega_i(\bx-\bc)\big) \, ,
\end{aligned}
\ee
where $\BGamma_i = (\bar\delta\,\delta\bQ_i)\,\bQ_i^{T}$ is the second variation of the rotation in the directions $\delta\bu_H$ and $\bv_H$.
The first two terms stem from the second variation of the two rotations in~\eqref{eq:corotated}, the third one from the variation of the positions in the argument of the patch tangent, and the last two from the products of the first variations.
The expression is symmetric in $\delta\bu_H$ and $\bv_H$, as required for a second derivative, since the second variation of the rotation is symmetric in both directions and the remaining terms are interchanged by swapping them.
The second variation of the rotation follows from the second variations of the two conditions of the fit.
The variation of $\delta\bQ_i\,\bQ_i^{T} + \bQ_i\,\delta\bQ_i^{T} = \mathbf{0}$ in the direction $\bv_H$ yields its symmetric part, and the variation of the symmetry of $\delta\bS_i$ yields its skew-symmetric part $\BXi_i$, i.e.
\eb
\label{eq:rotationsecond}
\begin{aligned}
\BGamma_i &= \tfrac{1}{2}\big(\delta\BOmega_i\,\bar\delta\BOmega_i + \bar\delta\BOmega_i\,\delta\BOmega_i\big) + \BXi_i \, , \\
\BXi_i\,\bS_i + \bS_i\,\BXi_i &= \bS_i\bY_i - \bY_i\bS_i - \big(\bD_i\,\bar\delta\BOmega_i + \bar\delta\BOmega_i\,\bD_i^{T} + \bar\bD_i\,\delta\BOmega_i + \delta\BOmega_i\,\bar\bD_i^{T}\big) \, ,
\end{aligned}
\ee
where $\bY_i$ denotes the symmetric part in the first line.
The second line is the system~\eqref{eq:rotationvariation} with a different right-hand side, hence the second variation of the rotation requires no further factorization.

\section{Coarse Mass Matrix}
\label{app:massmatrix}

This appendix shows that the weighted averages~\eqref{eq:averages} are a linear system with the coarse mass matrix, and that this matrix is the product of the constraint matrix~\eqref{eq:constraintmatrix} and the matrix~\eqref{eq:prolongation} of Section~\ref{sec:clement}.
With $\bu_H = \sum_{p',k'} u_{(p',k')}\,\varphi_{p'}\,\be_{k'}$ and $\bu_h = \sum_j u_j\,\bN_j$, the component $k$ of~\eqref{eq:averages} reads
\ebn
\sum_{p',k'} \underbrace{\int_{\B} \varphi_{p}\,\be_k\cdot\varphi_{p'}\,\be_{k'} \diff V}_{(M_H)_{(p,k)\,(p',k')}}\, u_{(p',k')} = \sum_j \underbrace{\int_{\B} \varphi_{p}\,\be_k\cdot\bN_j \diff V}_{C_{(p,k)\,j}}\, u_j \, ,
\een
i.e.,~$\bM_H\,\bu_H = \bC\,\bu_h$ with the coarse mass matrix $\bM_H$ on the left-hand side.
Inserting the representation $\varphi_{p'}\,\be_{k'} = \sum_j \Pi_{j\,(p',k')}\,\bN_j$ into its entries shows that it follows from the constraint matrix,
\ebn
(M_H)_{(p,k)\,(p',k')} = \sum_j \int_{\B} \varphi_{p}\,\be_k\cdot\bN_j \diff V\;\Pi_{j\,(p',k')} = \sum_j C_{(p,k)\,j}\,\Pi_{j\,(p',k')} \, ,
\een
i.e.,~$\bM_H = \bC\,\BPi$, without an integration on the coarse mesh.

%% file: manuscript_manifold_lod.bbl
\begin{thebibliography}{53}
\providecommand{\natexlab}[1]{#1}
\providecommand{\url}[1]{\texttt{#1}}
\expandafter\ifx\csname urlstyle\endcsname\relax
  \providecommand{\doi}[1]{doi: #1}\else
  \providecommand{\doi}{doi: \begingroup \urlstyle{rm}\Url}\fi

\bibitem[Abdulle et~al.(2012)Abdulle, E, Engquist, and
  {Vanden-Eijnden}]{AbdEEngVan:2012:hmm}
A.~Abdulle, W.~E, B.~Engquist, and E.~{Vanden-Eijnden}.
\newblock The heterogeneous multiscale method.
\newblock \emph{Acta Numerica}, 21:\penalty0 1--87, 2012.
\newblock ISSN 0962-4929, 1474-0508.
\newblock \doi{10.1017/S0962492912000025}.

\bibitem[Altmann et~al.(2021)Altmann, Henning, and
  Peterseim]{AltHenPet:2021:nhs}
R.~Altmann, P.~Henning, and D.~Peterseim.
\newblock Numerical homogenization beyond scale separation.
\newblock \emph{Acta Numerica}, 30:\penalty0 1--86, 2021.
\newblock ISSN 0962-4929, 1474-0508.
\newblock \doi{10.1017/S0962492921000015}.

\bibitem[Ball(1976)]{Bal:1976:cce}
J.~M. Ball.
\newblock Convexity conditions and existence theorems in nonlinear elasticity.
\newblock \emph{Archive for Rational Mechanics and Analysis}, 63\penalty0
  (4):\penalty0 337--403, 1976.
\newblock ISSN 0003-9527, 1432-0673.
\newblock \doi{10.1007/BF00279992}.

\bibitem[Balzani et~al.(2010)Balzani, Schr{\"o}der, and
  Brands]{BalSchBra:2010:fso}
D.~Balzani, J.~Schr{\"o}der, and D.~Brands.
\newblock Fe2-simulation of microheterogeneous steels based on statistically
  similar rves.
\newblock In K.~Hackl, editor, \emph{{IUTAM Symposium on Variational Concepts
  with Applications to the Mechanics of Materials}}, pages 15--28, 2010.
\newblock \doi{10.1007/978-90-481-9195-6_2}.

\bibitem[Belponer et~al.(2025)Belponer, Garay, Munch, and
  Peterseim]{BelGarMunPet:2025:sod}
C.~Belponer, J.~C. Garay, P.~Munch, and D.~Peterseim.
\newblock Super-localized orthogonal decomposition method for heterogeneous
  linear elasticity.
\newblock \emph{Computational Methods in Applied Mathematics}, 25\penalty0
  (3):\penalty0 561--579, 2025.
\newblock ISSN 1609-4840, 1609-9389.
\newblock \doi{10.1515/cmam-2025-0005}.

\bibitem[Carlsson et~al.(2021)Carlsson, Ekre, and
  Contributors]{CarEkrCon:2021:f}
K.~Carlsson, F.~Ekre, and Contributors.
\newblock Ferrite.jl.
\newblock https://github.com/Ferrite-FEM/Ferrite.jl, 2021.

\bibitem[Carstensen and Verf{\"u}rth(1999)]{CarVer:1999:erd}
C.~Carstensen and R.~Verf{\"u}rth.
\newblock Edge residuals dominate a posteriori error estimates for low order
  finite element methods.
\newblock \emph{SIAM Journal on Numerical Analysis}, 36\penalty0 (5):\penalty0
  1571--1587, 1999.
\newblock ISSN 0036-1429, 1095-7170.
\newblock \doi{10.1137/S003614299732334X}.

\bibitem[Chung et~al.(2018)Chung, Efendiev, and Leung]{ChuEfeLeu:2018:cem}
E.~T. Chung, Y.~Efendiev, and W.~T. Leung.
\newblock Constraint energy minimizing generalized multiscale finite element
  method.
\newblock \emph{Computer Methods in Applied Mechanics and Engineering},
  339:\penalty0 298--319, 2018.
\newblock ISSN 0045-7825, 1879-2138.
\newblock \doi{10.1016/j.cma.2018.04.010}.

\bibitem[Ciarlet and Geymonat(1982)]{CiaGey:1982:lce}
P.~G. Ciarlet and G.~Geymonat.
\newblock Sur les lois de comportement en \'elasticit\'e non lin\'eaire
  compressible.
\newblock \emph{Comptes Rendus de l'Acad\'emie des Sciences, S\'erie II},
  295:\penalty0 423--426, 1982.

\bibitem[Cl{\'e}ment(1975)]{Cle:1975:afe}
P.~Cl{\'e}ment.
\newblock Approximation by finite element functions using local regularization.
\newblock \emph{RAIRO Analyse Num\'erique}, 9\penalty0 (R-2):\penalty0 77--84,
  1975.
\newblock \doi{10.1051/m2an/197509r200771}.

\bibitem[Cook(1974)]{Coo:1974:itf}
R.~D. Cook.
\newblock Improved two-dimensional finite element.
\newblock \emph{Journal of the Structural Division}, 100\penalty0 (9):\penalty0
  1851--1863, 1974.
\newblock \doi{10.1061/jsdeag.0003877}.

\bibitem[E and Engquist(2003)]{EEng:2003:hmm}
W.~E and B.~Engquist.
\newblock The heterogeneous multiscale methods.
\newblock \emph{Communications in Mathematical Sciences}, 1\penalty0
  (1):\penalty0 87--132, 2003.
\newblock \doi{10.4310/cms.2003.v1.n1.a8}.

\bibitem[Efendiev and Hou(2009)]{EfeHou:2009:mfe}
Y.~Efendiev and T.~Y. Hou.
\newblock \emph{Multiscale Finite Element Methods}, volume~4 of \emph{Surveys
  and {{Tutorials}} in the {{Applied Mathematical Sciences}}}.
\newblock Springer, New York, 2009.
\newblock ISBN 978-0-387-09495-3.
\newblock Theory and applications.

\bibitem[Efendiev et~al.(2013)Efendiev, Galvis, and Hou]{EfeGalHou:2013:gmf}
Y.~Efendiev, J.~Galvis, and T.~Y. Hou.
\newblock Generalized multiscale finite element methods ({{GMsFEM}}).
\newblock \emph{Journal of Computational Physics}, 251:\penalty0 116--135,
  2013.
\newblock \doi{10.1016/j.jcp.2013.04.045}.

\bibitem[Eidel and Fischer(2018)]{EidFis:2018:hmf}
B.~Eidel and A.~Fischer.
\newblock The heterogeneous multiscale finite element method for the
  homogenization of linear elastic solids and a comparison with the
  {{FE}}{\textsuperscript{2}} method.
\newblock \emph{Computer Methods in Applied Mechanics and Engineering},
  329:\penalty0 332--368, 2018.
\newblock ISSN 0045-7825.
\newblock \doi{10.1016/j.cma.2017.10.001}.

\bibitem[Engwer et~al.(2019)Engwer, Henning, M{\aa}lqvist, and
  Peterseim]{EngHenMalPet:2019:eil}
C.~Engwer, P.~Henning, A.~M{\aa}lqvist, and D.~Peterseim.
\newblock Efficient implementation of the localized orthogonal decomposition
  method.
\newblock \emph{Computer Methods in Applied Mechanics and Engineering},
  350:\penalty0 123--153, 2019.
\newblock \doi{10.1016/j.cma.2019.02.040}.

\bibitem[Fangye et~al.(2020)Fangye, Miska, and Balzani]{FanMisBal:2020:asv}
Y.~Fangye, N.~Miska, and D.~Balzani.
\newblock Automated simulation of voxel-based microstructures based on enhanced
  finite cell approach.
\newblock \emph{Archive of Applied Mechanics}, 90:\penalty0 2255--2273, 2020.
\newblock \doi{10.1007/s00419-020-01719-x}.

\bibitem[Feyel and Chaboche(2000)]{FeyCha:2000:fma}
F.~Feyel and J.-L. Chaboche.
\newblock {{FE}}{\textsuperscript{2}} multiscale approach for modelling the
  elastoviscoplastic behaviour of long fibre {{SiC}}/{{Ti}} composite
  materials.
\newblock \emph{Computer Methods in Applied Mechanics and Engineering},
  183\penalty0 (3--4):\penalty0 309--330, 2000.
\newblock \doi{10.1016/S0045-7825(99)00224-8}.

\bibitem[Fish and Shek(1999)]{FisShe:1999:fdp}
J.~Fish and K.~Shek.
\newblock Finite deformation plasticity for composite structures: computational
  models and adaptive strategies.
\newblock \emph{Computer Methods in Applied Mathematics and Engineering},
  172:\penalty0 145--174, 1999.
\newblock \doi{https://doi.org/10.1016/S0045-7825(98)00228-X}.

\bibitem[Geers et~al.(2010)Geers, Kouznetsova, and
  Brekelmans]{GeeKouBre:2010:mch}
M.~G.~D. Geers, V.~G. Kouznetsova, and W.~A.~M. Brekelmans.
\newblock Multi-scale computational homogenization: {{Trends}} and challenges.
\newblock \emph{Journal of Computational and Applied Mathematics}, 234\penalty0
  (7):\penalty0 2175--2182, 2010.
\newblock \doi{10.1016/j.cam.2009.08.077}.

\bibitem[Gent(1996)]{Gen:1996:ncr}
A.~N. Gent.
\newblock A new constitutive relation for rubber.
\newblock \emph{Rubber Chemistry and Technology}, 69\penalty0 (1):\penalty0
  59--61, 1996.
\newblock \doi{10.5254/1.3538357}.

\bibitem[Gierden et~al.(2022)Gierden, Kochmann, Waimann, Svendsen, and
  Reese]{GieKocWaiSveRee:2022:rft}
C.~Gierden, J.~Kochmann, J.~Waimann, B.~Svendsen, and S.~Reese.
\newblock A {{Review}} of {{FE-FFT-Based Two-Scale Methods}} for
  {{Computational Modeling}} of {{Microstructure Evolution}} and {{Macroscopic
  Material Behavior}}.
\newblock \emph{Archives of Computational Methods in Engineering}, 29\penalty0
  (6):\penalty0 4115--4135, 2022.
\newblock ISSN 1886-1784.
\newblock \doi{10.1007/s11831-022-09735-6}.

\bibitem[Heinlein et~al.(2015)Heinlein, Hetmaniuk, Klawonn, and
  Rheinbach]{HeiHetKlaRhe:2015:acms}
A.~Heinlein, U.~Hetmaniuk, A.~Klawonn, and O.~Rheinbach.
\newblock The approximate component mode synthesis special finite element
  method in two dimensions: parallel implementation and numerical results.
\newblock \emph{J. Comput. Appl. Math.}, 289:\penalty0 116--133, 2015.
\newblock ISSN 0377-0427,1879-1778.
\newblock \doi{10.1016/j.cam.2015.02.053}.
\newblock URL \url{https://doi.org/10.1016/j.cam.2015.02.053}.

\bibitem[Henning and Persson(2016)]{HenPer:2016:mml}
P.~Henning and A.~Persson.
\newblock A multiscale method for linear elasticity reducing {{Poisson}}
  locking.
\newblock \emph{Computer Methods in Applied Mechanics and Engineering},
  310:\penalty0 156--171, 2016.
\newblock \doi{10.1016/j.cma.2016.06.034}.

\bibitem[Henning and Peterseim(2013)]{HenPet:2013:omf}
P.~Henning and D.~Peterseim.
\newblock Oversampling for the multiscale finite element method.
\newblock \emph{Multiscale Modeling \& Simulation}, 11\penalty0 (4):\penalty0
  1149--1175, 2013.
\newblock \doi{10.1137/120900332}.

\bibitem[Henning et~al.(2014)Henning, M{\aa}lqvist, and
  Peterseim]{HenMalPet:2014:lod}
P.~Henning, A.~M{\aa}lqvist, and D.~Peterseim.
\newblock A localized orthogonal decomposition method for semi-linear elliptic
  problems.
\newblock \emph{ESAIM: Mathematical Modelling and Numerical Analysis},
  48\penalty0 (5):\penalty0 1331--1349, 2014.
\newblock \doi{10.1051/m2an/2013141}.

\bibitem[Hetmaniuk and Klawonn(2014)]{HetKla:2014:acms}
U.~Hetmaniuk and A.~Klawonn.
\newblock Error estimates for a two-dimensional special finite element method
  based on component mode synthesis.
\newblock \emph{Electron. Trans. Numer. Anal.}, 41:\penalty0 109--132, 2014.
\newblock ISSN 1068-9613.

\bibitem[Hetmaniuk and Lehoucq(2010)]{HetLeh:2010:acms}
U.~L. Hetmaniuk and R.~B. Lehoucq.
\newblock A special finite element method based on component mode synthesis.
\newblock \emph{M2AN Math. Model. Numer. Anal.}, 44\penalty0 (3):\penalty0
  401--420, 2010.
\newblock ISSN 0764-583X,1290-3841.
\newblock \doi{10.1051/m2an/2010007}.
\newblock URL \url{https://doi.org/10.1051/m2an/2010007}.

\bibitem[Hou and Wu(1997)]{HouWu:1997:mfe}
T.~Y. Hou and X.-H. Wu.
\newblock A multiscale finite element method for elliptic problems in composite
  materials and porous media.
\newblock \emph{Journal of Computational Physics}, 134\penalty0 (1):\penalty0
  169--189, 1997.
\newblock ISSN 0021-9991.
\newblock \doi{10.1006/jcph.1997.5682}.

\bibitem[Hughes et~al.(1998)Hughes, Feij{\'o}o, Mazzei, and
  Quincy]{HugFeiMazQui:1998:vmm}
T.~J.~R. Hughes, G.~R. Feij{\'o}o, L.~Mazzei, and J.-B. Quincy.
\newblock The variational multiscale method---a paradigm for computational
  mechanics.
\newblock \emph{Computer Methods in Applied Mechanics and Engineering},
  166\penalty0 (1--2):\penalty0 3--24, 1998.
\newblock ISSN 0045-7825.
\newblock \doi{10.1016/S0045-7825(98)00079-6}.

\bibitem[Kabsch(1976)]{Kab:1976:sbr}
W.~Kabsch.
\newblock A solution for the best rotation to relate two sets of vectors.
\newblock \emph{Acta Crystallographica Section A}, 32\penalty0 (5):\penalty0
  922--923, 1976.
\newblock \doi{10.1107/S0567739476001873}.

\bibitem[Khrais and Verf{\"u}rth(2026)]{KhrVer:2026:llo}
M.~Khrais and B.~Verf{\"u}rth.
\newblock Linearized localized orthogonal decomposition for quasilinear
  nonmonotone elliptic {{PDE}}.
\newblock \emph{Computer Methods in Applied Mechanics and Engineering},
  448:\penalty0 Paper No. 118426, 17, 2026.
\newblock ISSN 0045-7825, 1879-2138.
\newblock \doi{10.1016/j.cma.2025.118426}.

\bibitem[Klawonn et~al.(2015)Klawonn, Lanser, and
  Rheinbach]{KlaLanRhe:2015:tes}
A.~Klawonn, M.~Lanser, and O.~Rheinbach.
\newblock Toward extremely scalable nonlinear domain decomposition methods for
  elliptic partial differential equations.
\newblock \emph{SIAM Journal of Scientific Computing}, 37\penalty0
  (6):\penalty0 C667--C696, 2015.
\newblock \doi{10.1137/140997907}.

\bibitem[Kouznetsova et~al.(2001)Kouznetsova, Brekelmans, and
  Baaijens]{KouBreBaa:2001:aat}
V.~Kouznetsova, W.~Brekelmans, and F.~Baaijens.
\newblock An approach to micro-macro modeling of heterogeneous materials.
\newblock \emph{Computational Mechanics}, 27:\penalty0 37--48, 2001.
\newblock \doi{10.1007/s004660000212}.

\bibitem[Kouznetsova et~al.(2002)Kouznetsova, Geers, and
  Brekelmans]{KouGeeBre:2002:mcm}
V.~Kouznetsova, M.~Geers, and W.~Brekelmans.
\newblock Multi-scale constitutive modelling of heterogeneous materials with a
  gradient-enhanced computational homogenization scheme.
\newblock \emph{International Journal for Numerical Methods in Engineering},
  54\penalty0 (8):\penalty0 1235--1260, 2002.
\newblock \doi{https://doi.org/10.1002/nme.541}.

\bibitem[Larson and Persson(2026{\natexlab{a}})]{LarPer:2026:eln}
M.~G. Larson and A.~Persson.
\newblock Energy and localization of nonlinear multiscale manifold methods.
\newblock arXiv:2611.36640, 2026{\natexlab{a}}.

\bibitem[Larson and Persson(2026{\natexlab{b}})]{LarPer:2026:tmm}
M.~G. Larson and A.~Persson.
\newblock Tangent-space multiscale manifold methods for nonlinear elliptic
  problems.
\newblock arXiv:2607.12082, 2026{\natexlab{b}}.

\bibitem[Ma(2026)]{Ma:2026:ufm}
C.~Ma.
\newblock A unified framework for multiscale spectral generalized {{FEMs}} and
  low-rank approximations to multiscale {{PDEs}}.
\newblock \emph{Foundations of Computational Mathematics}, 26\penalty0
  (3):\penalty0 1699--1758, 2026.
\newblock ISSN 1615-3375, 1615-3383.
\newblock \doi{10.1007/s10208-025-09711-z}.

\bibitem[Ma et~al.(2022)Ma, Scheichl, and Dodwell]{MaSchDod:2022:nda}
C.~Ma, R.~Scheichl, and T.~Dodwell.
\newblock Novel design and analysis of generalized finite element methods based
  on locally optimal spectral approximations.
\newblock \emph{SIAM Journal on Numerical Analysis}, 60\penalty0 (1):\penalty0
  244--273, 2022.
\newblock ISSN 0036-1429, 1095-7170.
\newblock \doi{10.1137/21M1406179}.

\bibitem[M{\aa}lqvist and Peterseim(2014)]{MalPet:2014:lem}
A.~M{\aa}lqvist and D.~Peterseim.
\newblock Localization of elliptic multiscale problems.
\newblock \emph{Mathematics of Computation}, 83\penalty0 (290):\penalty0
  2583--2603, 2014.
\newblock \doi{10.1090/S0025-5718-2014-02868-8}.

\bibitem[M{\aa}lqvist and Peterseim(2020)]{MalPet:2020:nhl}
A.~M{\aa}lqvist and D.~Peterseim.
\newblock \emph{Numerical Homogenization by Localized Orthogonal
  Decomposition}, volume~5 of \emph{{{SIAM Spotlights}}}.
\newblock {Society for Industrial and Applied Mathematics (SIAM)},
  Philadelphia, PA, 2020.
\newblock ISBN 978-1-61197-644-1.
\newblock \doi{10.1137/1.9781611976458}.

\bibitem[Miehe et~al.(1999)Miehe, Schr{\"o}der, and
  Schotte]{MieSchSch:1999:cha}
C.~Miehe, J.~Schr{\"o}der, and J.~Schotte.
\newblock Computational homogenization analysis in finite plasticity.
  {{Simulation}} of texture development in polycrystalline materials.
\newblock \emph{Computer Methods in Applied Mechanics and Engineering},
  171\penalty0 (3--4):\penalty0 387--418, 1999.
\newblock \doi{10.1016/S0045-7825(98)00218-7}.

\bibitem[Miska and Balzani(2019)]{MisBal:2019:qum}
N.~Miska and D.~Balzani.
\newblock Quantification of uncertain macroscopic material properties resulting
  from variations of microstructure morphology based on statistically similar
  volume elements - application to dual-phase steels.
\newblock \emph{Computational Mechanics}, 64:\penalty0 1621--1637, 2019.
\newblock \doi{10.1007/s00466-019-01738-8}.

\bibitem[Pham et~al.(2013)Pham, Kouznetsova, and Geers]{PhaKouGee:2013:tch}
K.~Pham, V.~Kouznetsova, and M.~Geers.
\newblock Transient computational homogenization for heterogeneous materials
  under dynamic excitation.
\newblock \emph{Journal of the Mechanics and Physics of Solids}, 61\penalty0
  (11):\penalty0 2125--2146, 2013.
\newblock ISSN 0022-5096.
\newblock \doi{https://doi.org/10.1016/j.jmps.2013.07.005}.

\bibitem[Sasagawa et~al.(2018)Sasagawa, Tanaka, Omote, and
  Balzani]{SasTanOmoBal:2018:cos}
T.~Sasagawa, M.~Tanaka, R.~Omote, and D.~Balzani.
\newblock Construction of statistically similar representative volume elements
  for discontinuous fiber composites.
\newblock \emph{Composite Structures}, 203:\penalty0 193--203, 2018.
\newblock ISSN 0263-8223.
\newblock \doi{https://doi.org/10.1016/j.compstruct.2018.06.014}.

\bibitem[Schneider(2021)]{Sch:2021:rnf}
M.~Schneider.
\newblock A review of nonlinear {{FFT}}-based computational homogenization
  methods.
\newblock \emph{Acta Mechanica}, 232\penalty0 (6):\penalty0 2051--2100, 2021.
\newblock ISSN 1619-6937.
\newblock \doi{10.1007/s00707-021-02962-1}.

\bibitem[Schr{\"o}der(2014)]{Sch:2014:nth}
J.~Schr{\"o}der.
\newblock A numerical two-scale homogenization scheme: The
  {{FE}}{\textsuperscript{2}}-method.
\newblock In J.~Schr{\"o}der and K.~Hackl, editors, \emph{Plasticity and
  Beyond}, volume 550 of \emph{{{CISM International Centre}} for {{Mechanical
  Sciences}}}, pages 1--64. Springer, Vienna, 2014.
\newblock \doi{10.1007/978-3-7091-1625-8_1}.

\bibitem[Shanthraj et~al.(2015)Shanthraj, Eisenlohr, Diehl, and
  Roters]{ShaEisDieRot:2015:nrs}
P.~Shanthraj, P.~Eisenlohr, M.~Diehl, and F.~Roters.
\newblock Numerically robust spectral methods for crystal plasticity
  simulations of heterogeneous materials.
\newblock \emph{International Journal of Plasticity}, 66:\penalty0 31--45,
  2015.
\newblock ISSN 0749-6419.
\newblock \doi{10.1016/j.ijplas.2014.02.006}.

\bibitem[Smetana and Taddei(2023)]{SmeTad:2023:lmr}
K.~Smetana and T.~Taddei.
\newblock Localized model reduction for nonlinear elliptic partial differential
  equations: Localized training, partition of unity, and adaptive enrichment.
\newblock \emph{SIAM Journal on Scientific Computing}, 45\penalty0
  (3):\penalty0 A1300--A1331, 2023.
\newblock ISSN 1064-8275, 1095-7197.
\newblock \doi{10.1137/22M148402X}.

\bibitem[Tamsen and Balzani(2021)]{TamBal:2021:agi}
E.~Tamsen and D.~Balzani.
\newblock A general, implicit, large-strain {FE}${}^2$ framework for the
  simulation of dynamic problems on two scales.
\newblock \emph{Computational Mechanics}, 67:\penalty0 1375--1394, 2021.
\newblock \doi{10.1007/s00466-021-01993-8}.

\bibitem[Terada et~al.(2000)Terada, Hori, Kyoya, and
  Kikuchi]{TerHorKyoKik:2000:sot}
K.~Terada, M.~Hori, T.~Kyoya, and N.~Kikuchi.
\newblock Simulation of the multi-scale convergence in computational
  homogenization approaches.
\newblock \emph{International Journal of Solids and Structures}, 37\penalty0
  (16):\penalty0 2285--2311, 2000.
\newblock \doi{https://doi.org/10.1016/S0020-7683(98)00341-2}.

\bibitem[Toselli and Widlund(2005)]{TosWid:2005:ddm}
A.~Toselli and O.~Widlund.
\newblock \emph{Domain decomposition methods–algorithms and theory},
  volume~34 of \emph{Springer Series in Computational Mathematics}.
\newblock Springer, Berlin, 2005.

\bibitem[Verf{\"u}rth(2022)]{Ver:2022:nhn}
B.~Verf{\"u}rth.
\newblock Numerical homogenization for nonlinear strongly monotone problems.
\newblock \emph{IMA Journal of Numerical Analysis}, 42\penalty0 (2):\penalty0
  1313--1338, 2022.
\newblock \doi{10.1093/imanum/drab004}.

\end{thebibliography}
